\documentclass[acmtog,nonacm,screen]{acmart}
\usepackage[ruled]{algorithm2e}
\SetAlFnt{\small}
\SetAlCapFnt{\small}
\SetAlCapNameFnt{\small}
\SetKw{Return}{return}
\newcommand{\Prob}{\mathbb{P}}
\newcommand{\E}{\mathbb{E}}
\newcommand{\Var}{\operatorname{Var}}
\newcommand{\ind}{\mathbf{1}}
\newcommand{\matern}{Mat\'ern}

\usepackage{placeins}
\usepackage[nameinlink]{cleveref}
\crefname{equation}{Eq.}{Eqs.}
\Crefname{equation}{Equation}{Equations}
\creflabelformat{equation}{(#2#1#3)}
\crefname{figure}{Fig.}{Figs.}
\Crefname{figure}{Figure}{Figures}
\crefname{section}{Sec.}{Secs.}
\Crefname{section}{Section}{Sections}
\crefname{subsection}{Sec.}{Secs.}
\Crefname{subsection}{Section}{Sections}
\crefname{appendix}{Appendix}{Appendices}
\Crefname{appendix}{Appendix}{Appendices}
\crefname{subappendix}{Appendix}{Appendices}
\Crefname{subappendix}{Appendix}{Appendices}
\crefname{table}{Table}{Tables}
\Crefname{table}{Table}{Tables}
\crefname{algocf}{Alg.}{Algs.}
\Crefname{algocf}{Algorithm}{Algorithms}
\crefname{algorithm}{Alg.}{Algs.}
\Crefname{algorithm}{Algorithm}{Algorithms}
\begin{document}
\title[Unbiased Direct Transmittance Estimation for Gaussian Process Implicit Surfaces]{Unbiased Direct Transmittance Estimation \texorpdfstring{\\}{}for Gaussian Process Implicit Surfaces}
\author{Dario Seyb}
\email{dario.seyb@gmail.com}
\begin{abstract}
Gaussian process implicit surfaces (GPISes) model uncertain geometry and can represent anything from hard surfaces to participating media. Rendering them requires transmittance, the probability that a ray passes through without hitting the surface, which is an expectation over all realizations of the field. Most existing methods evaluate this expectation at finitely many points along the ray. They either sample realizations at these points, which amounts to a track-length estimator, or compute the probability that the field is positive at all of them. Both are biased, because the field can cross zero and return between two consecutive points. Recent work instead derives an extinction coefficient so that classical unbiased transmittance estimators apply, but this coefficient is itself an approximation and again introduces bias. We present an estimator whose expectation is the transmittance of the continuous ray, for zero-mean fields with a finite expected number of zero crossings. We use the closed-form probability that a ray is clear at its endpoints and midpoint as a control variate, and remove its bias with a single-term randomized debiasing estimator whose terms we choose using the expected number of zero crossings. On short segments, this estimator has far lower variance than a binary test, although each sample can cost several times more. On long segments, the binary test has lower variance. For shadow rays that leave a GPIS hit, we integrate a single Gaussian variable in closed form, which is unbiased for a prescribed launch distribution. We demonstrate our estimators on layered plumes, colored filters and shadows.
\end{abstract}
\begin{teaserfigure}
\centering\includegraphics[width=\textwidth]{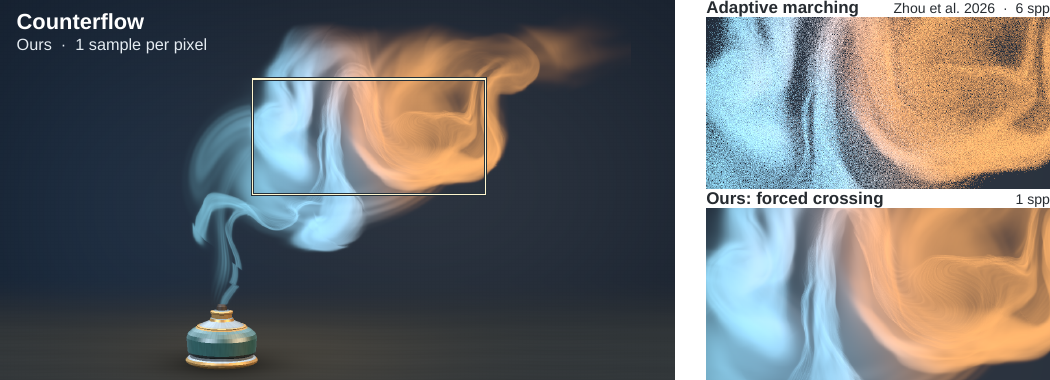}
\caption{We estimate the transmittance of Gaussian process implicit surfaces directly, instead of sampling a free flight to the first surface. In \emph{Counterflow}, a blue fold passes in front of an amber plume, and both plumes fill 24 depth layers whose sheets are the zero sets of independent Gaussian fields. A ray that hits a sheet returns its prescribed radiance, while a ray that clears a layer sees what lies behind it. Each adaptive free flight \citep{zhou2026} therefore picks a single sheet color or the dark background, and at the CPU time of one of our samples, six of them remain noisy (top right). Our estimator instead weights the layers by their transmittance and resolves the folds (bottom right). All crops share one exposure.}
\Description{The full camera frame shows a cool blue plume crossing a warm amber plume over a nozzle in a dark studio. A box encloses the overlap. Two enlargements of that box show dense speckle for adaptive marching and the colored folds for our method.}
\label{fig:teaser}
\end{teaserfigure}
\maketitle

\section{Introduction}
\begin{figure}[tb]
 \centering\includegraphics[width=\columnwidth]{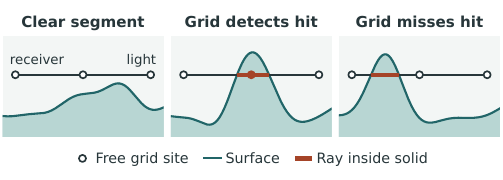}
 \caption{We show three realizations of a Gaussian heightfield $H$ between a fixed light and receiver. The surface is the zero set of $F(x,y)=y-H(x)$, so transmittance is the probability that the segment stays above the profile. The middle and right profiles both block the light, but a test at the three marked sites detects only the middle one. The obstruction between sites is what our correction estimates.}
 \Description{Three profiles share a ray toward a light. The first leaves it clear. The midpoint detects the second obstruction. The third obstruction lies between samples.}
 \label{fig:segment-clearance}
\end{figure}

Gaussian process implicit surfaces (GPISes) \citep{williams2006} describe uncertain geometry as the zero set of a random field. By varying its mean and covariance, they represent hard surfaces, participating media and the volumetric sheets in between \citep{seyb2024}. Rendering them is thus a volume rendering problem whose central quantity is transmittance: the probability, over all realizations of the field, that a ray traverses a segment without meeting the surface. Transmittance weights what lies behind stochastic geometry (\cref{fig:teaser}) and decides the visibility of lights in next-event estimation. For example, a point near the edge of a shadow cast by an uncertain surface receives light in proportion to the probability that the whole segment to the light stays clear (\cref{fig:segment-clearance}).

Computing transmittance is difficult because a Gaussian process gives the joint distribution of the field only at finitely many points, whereas visibility depends on infinitely many. A ray that is clear at every sampled site can still pass through the surface between two of them, and closed forms for this \emph{persistence probability} are known in only a few cases \citep[see \cref{sec:supp-no-closed-form} and][]{bray2013persistence}. Most existing methods therefore work with finitely many points. Renderers sample one realization at points along the ray until it crosses zero \citep{seyb2024,zhou2026}, which amounts to a track-length estimator that returns zero or one. Surface reconstruction instead integrates the joint signs at grid points \citep{sellan2023}. In both cases, a crossing between points goes unnoticed, so the estimate is biased. Caching one realization on a voxel grid \citep{aguerre2026} moves this bias into the resolution of the cache. Volume renderers have unbiased estimators for exponential transmittance \citep{novak2014,kettunen2021}, and recent work derives a local extinction coefficient for GPISes so that these estimators apply \citep{cui2026,huang2026}. GPIS transmittance, however, is in general non-exponential \citep{bitterli2018framework,seyb2024} and not multiplicative \citep{huang2026}, since a ray that has stayed clear carries information about the field ahead. The extinction coefficient is therefore itself an approximation, which again leads to bias.

In this paper, we estimate GPIS transmittance directly, with an expectation that equals the transmittance of the continuous ray rather than of a grid. Our main estimator applies to \emph{centered} fields, whose mean is zero, with a finite expected number of zero crossings. The probability that a ray clears the endpoints and midpoint of a segment has a closed form (\cref{sec:visibility}). It exceeds transmittance only by the probability that the field is positive at all three sites but negative somewhere between them, so we use it as a control variate \citep{novak2014,kettunen2021} and estimate only this residual. Following the debiasing framework of \citet{misso2022}, we expand this residual into an infinite series, with one term per interval of an ever finer bisection, and estimate it from a single random term. This estimator is unbiased only if every term can be chosen with a known probability, and its variance is finite only if these probabilities are not too small relative to the terms. Our key observation is that each term has a closed-form bound, and that Rice's formula for the expected number of zero crossings gives the sum of all bounds in closed form. Choosing terms in proportion to their bounds therefore meets both requirements (\cref{sec:sampling}). The ingredients are established: single-term debiasing \citep{rhee2015,misso2022}, detection probabilities of dyadic midpoints \citep{mischaikow2007}, and counting each event only at its first detection \citep{karp1989}. Our contribution is to combine them with Rice's formula, which sums the weights of infinitely many cells in closed form, so that a single sampled cell suffices.

Each sample then either returns the control variate or subtracts the sum of all bounds from it, so its variance is at most a quarter of this sum squared. For smooth stationary fields, the sum shrinks as $L^3$ in the segment length $L$, so on short segments the variance falls as $O(L^6)$, compared with $O(L)$ for a binary test.

Shadow rays that start on a GPIS hit need a different approach. The three-site probability assumes that the field is positive at the ray origin, but at a hit it is exactly zero, and whether the ray enters free space depends on the slope with which the field leaves the surface. We therefore integrate a single Gaussian scalar in closed form, such as this outgoing slope, whose increase lifts the field along the whole ray. A telescoping series \citep{misso2022} then removes the remaining grid bias (\cref{sec:conditional}). This is unbiased for a prescribed launch distribution, such as the memory models of \citet{seyb2024}. A hit found by a camera ray, however, also carries information about the segment before it, which we account for only on a heightfield.

On short segments, direct estimation removes most of the variance of binary visibility. This currently comes at a cost, however. In our plume scene, a sample takes about six times as long as an adaptive free flight, and beyond a normalized length of about 12 its variance exceeds that of a binary test (\cref{sec:results}). Our derivation also yields a deterministic lower bound, exact unless a ray crosses the surface three or more times, that suffices on short segments but not on longer shadow rays.

\section{Related work}
\paragraph{Sampling and integrating free flights.}
\citet{seyb2024} progressively sample a GPIS along a ray to locate the next scattering vertex. Sparse convolutions \citep{xu2025} make each field draw cheaper, and caching one such realization per sample renders the \emph{Global} model on the GPU \citep{aguerre2026}. Adaptive ray marching \citep{zhou2026} reduces the number of sites needed to find the surface, and bounds on stratified impulses \citep{chen2026} accelerate the march further. One can also integrate the distribution of the first hit \citep{durbin1985,lindgren2019,lindgren2022}. \citet{seyb2024} compute a homogeneous GPIS transmittance curve in this way, which we use as a lookup-table baseline where rays share it. Unlike these methods, we never evaluate the first-passage density. For next-event estimation, \citet{xu2025} derive the conditional distribution of normals at a GPIS hit and \citet{shi2026} sample its product with the light, but both leave the shadow segment to a march.

\paragraph{Integrating a local crossing rate.}
\citet{miller2024} prove under which conditions random opaque solids admit exponential transport. For GPISes, \citet[Eqs.~18--19]{cui2026} derive a local extinction coefficient from the rate of crossing into solid at a point in free space. A ray arriving from the receiver, however, has cleared the entire segment before that point, and they find that realization-based transmittances lie below their prediction. Their realization-free model runs in a standard volume renderer and extends to trained radiance fields, which our estimators do not. We isolate the effect of this history in \cref{sec:hetero} by fixing length and integrated local extinction while varying correlations along the ray.

\paragraph{Missed crossings between field samples.}
\citet{pfaffelmoser2011} use correlations between neighboring samples to estimate where an uncertain isosurface first becomes visible. \citet[Eq.~26]{sellan2023} evaluate the continuous clearance query on a grid using the joint distribution of all sampled signs. Realizations that enter the solid and return between sites are precisely the error we subtract. \citet{mischaikow2007,mischaikow2010} look for a midpoint whose sign differs from both endpoints of its interval, recursing over dyadic subintervals. Summing these detection probabilities bounds the chance that the grid's sign pattern gives the wrong topology. This sum is only a bound, since several midpoints can detect crossings on the same realization. To count each blocked ray once, we borrow a rule from randomized counting \citep{karp1989} and assign it to its first detection, which turns the bound into an unbiased estimator. Outside graphics, the probability that a Gaussian field exceeds a high level is a classical rare-event problem \citep{adler2012,li2015}. That work controls the discretization error of probabilities that tend to zero, whereas we need moderate probabilities on every ray and remove the error in expectation.

\paragraph{Masking and shadowing.}
\citet{bourlier2002} study visibility over a finite distance from a random height profile, given the height and slope at departure. \citet[Sec.~5.2]{cui2026} recover Smith's height-conditional masking function on a GPIS heightfield for a distant light. We instead condition on what the memory model retains at a hit.

\section{Background and notation}
\label{sec:background}
Following \citet{seyb2024}, a GPIS is the zero set of a Gaussian random field $F\sim\mathcal{GP}(\mu,k)$ on $\mathbb R^3$. We call $F>0$ free space.

\paragraph{Rays and transmittance.}
For a ray $\mathbf x+t\boldsymbol\omega$ chosen independently of the field, the restriction $X(t)=F(\mathbf x+t\boldsymbol\omega)$ is a one-dimensional Gaussian process with mean $\mu(t)$, covariance $k(s,t)$ and correlation $\rho(s,t)$. A ray that starts in free space and one that starts on the surface need different definitions of transmittance,
\begin{equation}
\begin{aligned}
 T_{\rm free}(L)&=\Prob[X(t)>0\ \text{for all }t\in[0,L]\mid X(0)>0],\\
 T_{\rm surf}(L\mid\mathcal I)&=\Prob[X(t)>0\ \text{for all }t\in(0,L]\mid\mathcal I],
\end{aligned}
\label{eq:transmittance}
\end{equation}
where $\mathcal I$ denotes the information retained at a surface hit, which includes $X(0)=0$. We write $T$ when the launch is clear from context. The binary track-length estimator \citep{novak2018volume} has variance $T(1-T)$. For stationary rays we write $r(h)$ for the correlation at separation $h$. On \matern{} rays with inverse length scale $\beta$, we quote all lengths in normalized units $u=\beta s$.

\paragraph{Launch conditions and memory.}
A ray that starts in free space is conditioned on $X(0)>0$, the free-space launch $\zeta_u$ of \citet[Sec.~5.3]{seyb2024}. At a surface hit, $\mathcal I$ depends on the renderer's memory model \citep[Sec.~4.1]{seyb2024}. Under \emph{Renewal}, a renderer retains only the location of the hit. Under \emph{Renewal+}, it also retains the surface orientation: either the unit normal alone or, as in the reference implementation of \citet{seyb2024}, the full sampled gradient. We treat both readings in \cref{sec:surface}.

\paragraph{Level crossings.}
For the number $N$ of zeros on $[0,L]$ of a centered stationary Gaussian ray with unit variance and derivative standard deviation $v=\sqrt{-r''(0)}>0$, Rice's formula gives $\E N=Lv/\pi$ \citep{azais2009}.

\Cref{tab:estimators} lists our estimators, and \cref{tab:notation} the notation of the next two sections. Forced crossing is the main contribution; the parity bound is its by-product, and the others integrate a single Gaussian scalar (\cref{sec:conditional}).

\begin{table}[tb]
 \caption{The estimators in this paper, the setting each applies to, and how each accounts for crossings between grid sites.}
 \label{tab:estimators}
 \centering\small
 \setlength{\tabcolsep}{3pt}
 \begin{tabular}{@{}p{.24\columnwidth}p{.29\columnwidth}p{.41\columnwidth}@{}}
  \toprule
  Estimator & Setting & Crossings between sites \\
  \midrule
  Forced crossing & Centered rays & Sample the first missed detection \\
  Parity bound & Centered rays & Lower bound, exact for $N\le2$ \\
  Midpoint control & Free-space rays & Ignored on a fixed grid, or random refinement \\
  Slope, curvature & Surface launch & Random refinement \\
  Shared offset & Field with a common Gaussian term & Random refinement \\
  \bottomrule
 \end{tabular}
\end{table}

\begin{table}[tb]
 \caption{Notation of \cref{sec:visibility,sec:sampling} for a ray $X(t)$ on $[0,L]$.}
 \label{tab:notation}
 \centering\small
 \setlength{\tabcolsep}{3pt}
 \begin{tabular}{@{}p{.16\columnwidth}p{.80\columnwidth}@{}}
  \toprule
  Symbol & Meaning \\
  \midrule
  $T$, $p$ & Transmittance; probability that $X(0)>0$ \\
  $U_G$, $U_0$ & Probability of clearing the grid $G$; of clearing $\{0,L/2,L\}$ \\
  $\theta(s,t)$ & $\arccos\rho(s,t)$; signs differ with probability $\theta(s,t)/\pi$ \\
  $N$, $D_G$ & Number of zeros; number of sign changes on $G$ \\
  $H_i$, $q_i$ & Alternating signs $+,-,+$ in cell $i$; its probability \\
  $A_i$ & All sites tested before the midpoint of cell $i$ are positive \\
  $M$, $B$ & Total weight $\sum_i q_i$; the correction $M/p$ \\
  $B_n$ & Correction left after $n$ uniform cells; $B=B_2$ \\
  $d$, $Z$ & Missed probability $U_0-T$; one transmittance sample \\
  \bottomrule
 \end{tabular}
\end{table}

\section{Visibility on a finite grid}
\label{sec:visibility}
Our estimator requires two quantities: the probability that a ray clears a coarse grid, and a distribution from which we can sample the obstructions this grid misses. We derive both from the probabilities that pairs of field values differ in sign. Consider a ray that starts in free space, so $T=T_{\rm free}(L)$ and we condition on $X(0)>0$, an event of probability $p=\Prob[X(0)>0]>0$. For a light at distance $L$ and a grid $G\subset[0,L]$ that contains both endpoints, we compare continuous visibility with clearance on the grid,
\begin{equation}
\begin{aligned}
 T&=\Prob[X(t)>0\ \text{for all }t\in[0,L]]/p,\\
 U_G &=\Prob[X(t)>0\ \text{for all }t\in G]/p .
\end{aligned}
\label{eq:target}
\end{equation}
The numerator of $U_G$ is a Gaussian \emph{orthant probability}, the chance that all sampled values are positive. Since every clear ray also clears the grid, $U_G-T$ is precisely the probability of a missed obstruction given free-space entry.

\paragraph{Three-site transmittance.}
Suppose the field has positive marginal variances and is \emph{centered} before conditioning on entry, so $\E X(t)=0$. Even for anisotropic or nonstationary covariance, sign symmetry then gives $p=1/2$ and makes $T$ the unconditional probability of missing every two-sided sheet.

Adding the midpoint $m=L/2$ catches some obstructions between the endpoints, and we can still integrate the signs on $G_0=\{0,m,L\}$ exactly. Two values differ in sign with probability $\theta(s,t)/\pi$, where $\theta(s,t)=\arccos\rho(s,t)$. Among three signs, either all agree or exactly two pairs disagree, so counting the disagreeing pairs in expectation gives
\begin{equation}
 U_0:=U_{\{0,m,L\}}
 =1-\frac{\theta(0,m)+\theta(m,L)+\theta(0,L)}{2\pi}.
 \label{eq:base}
\end{equation}
Intuitively, each angle measures how likely a pair of sites is to disagree in sign, and the ray clears all three sites exactly when no pair disagrees. The three-site test, however, cannot be unbiased on its own: two fields can agree in law at all three sites, yet one clears the segment with probability $1/2$ and the other never does (\cref{app:harmonic-grid}). We therefore use $U_0$ as a control variate with known expectation, as residual ratio tracking \citep{novak2014} and unbiased ray marching \citep{kettunen2021} use a control optical depth, and sample only the missed obstructions.

\paragraph{Detecting missed obstructions.}
As we bisect $G_0$, a ray that passed the grid can first fail only at a negative midpoint $m_i$ between positive endpoints $a_i,b_i$. Let $H_i$ denote this $+,-,+$ pattern in cell $i$ and $q_i$ its probability, regardless of earlier detections.

\begin{figure}[t]
 \raggedright{\sffamily\footnotesize (a) Which cell owns a blocked ray?}\\[2pt]
 \includegraphics[width=\columnwidth]{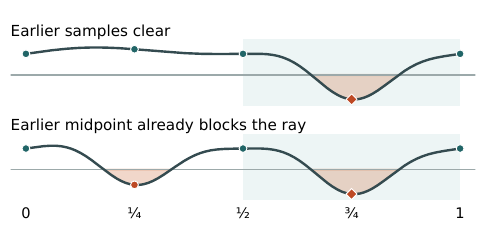}\\[5pt]
 {\sffamily\footnotesize (b) The two values one sample can return}\\[2pt]
 \includegraphics[width=\columnwidth]{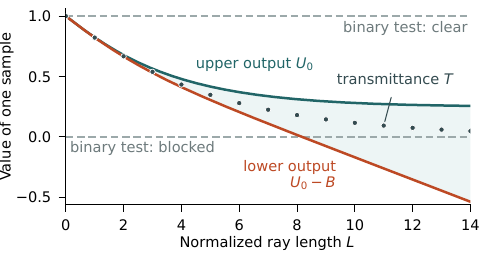}
\caption{(a) Both rays clear the starting grid and cross a sheet in the right-hand cell. Its midpoint at $3/4$ makes the first detection on the upper ray, whereas the lower ray already failed at $1/4$. Correcting only at the first negative midpoint counts each blocked ray once. (b) On a \matern{}~$5/2$ ray, a binary test returns zero or one, whereas our estimator returns one of two values that enclose transmittance (dots, from $2^{22}$ sampled paths). On short rays they nearly coincide, so the variance is small. The lower one becomes negative near $L=8.2$.}
 \Description{Top: two ray profiles dip below zero in the right half. The lower profile also dips below zero at the earlier left midpoint. Bottom: two curves start together at one and separate as the ray gets longer, with the sampled transmittance between them. Dashed lines at zero and one mark the outputs of a binary test.}
 \label{fig:ownership}
\end{figure}

Inserting $m_i$ adds two sign changes between neighbors if the signs alternate, and none otherwise. By symmetry, either alternating pattern has probability $q_i$, so the expected increment is $4q_i$. Computing the same increment from the three pairwise correlations gives
\begin{equation}
 q_i:=\Prob(H_i)=\frac{\theta(a_i,m_i)+\theta(m_i,b_i)-\theta(a_i,b_i)}{4\pi}.
 \label{eq:weight}
\end{equation}
To sum these weights, we assume continuous paths and a finite expected zero count. We also assume that almost surely all interior zeros are simple, since a tangency could escape every sign test, and that no fixed site is a zero. Under these assumptions a fine enough grid separates every crossing, so its sign-change count $D_G$ increases to the crossing count $N$, and summing the expected increments gives
\begin{equation}
 M:=\sum_i q_i=\tfrac14(\E N-\E D_{G_0}).
 \label{eq:normalizer}
\end{equation}
In other words, the total weight of all cells is a quarter of the expected number of crossings in excess of the starting grid's sign changes. Two cells, however, can detect the same blocked ray (\cref{fig:ownership}a), so $M/p$ only bounds the missed probability.

\section{Unbiased transmittance estimation}
\label{sec:sampling}
\subsection{Assigning each blocked ray to one cell}
We count each missed ray once by assigning it to its first negative midpoint in level order, moving left to right within a level. This midpoint belongs to cell $i$ precisely when $H_i$ occurs and all sites that precede it in this order are positive. We call these sites the \emph{prefix}. It consists of $G_0$, all coarser midpoints and the midpoints to the left on the same level, so it extends to both sides of the cell (\cref{fig:supp-prefix-order}). Writing $A_i$ for the latter event, the events $A_i\cap H_i$ partition the missed rays, which gives
\begin{equation}
 d:=U_0-T=\frac{1}{p}\sum_{i:q_i>0}q_i\,\Prob(A_i\mid H_i).
 \label{eq:ownership}
\end{equation}
Truncating this sum after $J$ levels would only recover $U_0-U_{G_J}$ and leave a bias. A telescoping series over levels \citep{misso2022} would remove it, but its terms $U_{G_{j+1}}-U_{G_j}$ are differences of orthant probabilities that must themselves be estimated. We instead apply a single-term estimator \citep{rhee2015,misso2022} to the series over cells, choosing each cell in proportion to its known bound $q_i$, much as importance sampling for rare failures \citep{au2001,owen2019} targets likely failure regions. Note that if $M=0$, the starting grid already detects every obstruction and $U_0$ is exact. Otherwise, we draw a cell $I=i$ with probability $q_i/M$ and its triple conditional on $H_i$. We call this a \emph{forced crossing}, although the alternating triple implies at least two crossings in the cell. Given it, we test the prefix under the conditional law and return
\begin{equation}
 B=M/p,\qquad Z=U_0-B\ind_{A_I}.
 \label{eq:estimator}
\end{equation}
We call $Z$ the \emph{forced-crossing estimator}. By \cref{eq:ownership}, we subtract $B$ with probability $d/B$, hence $d\le B$, and for any centered starting grid the bias of the grid test is at most $(\E N-\E D_G)/2$. Since $Z$ takes only two values, in exact arithmetic
\begin{equation}
 \E Z=T,\qquad \Var Z=d(B-d)\le B^2/4 .
 \label{eq:variance}
\end{equation}
Every sample thus returns one of two values fixed before sampling. The upper value is the probability of clearing the starting grid, the lower value subtracts the total weight of all candidate obstructions, and sampling only decides between them (\cref{fig:ownership}b). When $U_0-B\ge0$, both outputs lie in $[0,1]$, so $\E Z^2\le T$ and the variance is at most the track-length variance $T(1-T)$. Longer segments can produce a negative sample, which we keep to preserve the mean.

The same first-detection rule holds for a nonzero mean $\mu(t)$. Subtracting the mean, however, moves the surface to the threshold $-\mu(t)$ and can break the symmetry used in \cref{eq:weight}, so \cref{app:general} derives a sampler weighted by sign probabilities at the actual means.

\subsection{Choosing how far to refine}
For a centered stationary ray with unit variance, equal-width cells have equal weight, so we can draw the level first and the cell second. After $n$ uniform cells, \cref{eq:normalizer} gives the weight of all finer levels from two counts: Rice's formula gives $\E N=Lv/\pi$ (\cref{sec:background}), while the grid has $n\theta(L/n)/\pi$ expected sign changes, with $\theta(h)=\arccos r(h)$. Dividing the difference by $4p=2$ yields the remaining weight
\begin{equation}
 B_n=\frac{Lv-n\theta(L/n)}{2\pi}.
 \label{eq:tail}
\end{equation}
which equals $B$ of \cref{eq:estimator} for the three-site start, $n=2$. Upon reaching a level, we skip it with probability $B_{2n}/B_n$, the fraction of the weight that lies beyond it. Starting at $n=2$, we double $n$ on a skip and otherwise choose a cell uniformly (\cref{fig:sampling}).

\paragraph{A deterministic lower bound.}
\label{sec:parity}
The midpoint angles cancel in $U_0-B_2$, so the lower output of \cref{fig:sampling} is a deterministic lower bound on transmittance that we call the \emph{parity bound},
\begin{equation}
 T_{\rm lo}=U_0-B_2=1-\frac{Lv+\theta(L)}{2\pi}.
 \label{eq:parity}
\end{equation}
To see when this bound is tight, observe that the endpoint signs differ exactly when $N$ is odd. Thus $(N+\ind_{\{N\ {\rm odd}\}})/2$ bounds the hit indicator from above and equals it for $N=0,1,2$, so only rays with three or more crossings contribute to $T-T_{\rm lo}$, even though the starting grid may miss a pair. Since the endpoint angle gives $\Prob[N\ \text{odd}]=\theta(L)/\pi$, the bound equals $1-(\E N+\Prob[N\ \text{odd}])/2$. In other words, it is Markov's inequality for the number of entries into the solid, which is $\lceil N/2\rceil$ for a ray that starts in free space. Such first-moment bounds are standard for level crossings \citep{azais2009}; here, parity gives the bound in closed form. Its error is of order $L^{9/2}$ on short \matern{}~$5/2$ rays and $L^6$ on squared-exponential rays (\cref{app:parity-order}). It costs no sampling at all, and we evaluate it as an approximation in its own right in \cref{sec:deterministic}. For centered nonstationary rays, the same argument replaces $Lv$ by $\pi\E N$ and $\theta(L)$ by the endpoint angle.
\begin{algorithm}[t]
\caption{One transmittance sample on a centered stationary ray}
\label{fig:sampling}
Compute $U_0$ and $B_2$ using \cref{eq:base,eq:tail}\;
\lIf{$B_2=0$}{\Return $U_0$}
$n\gets2$\;
\While{$\mathrm{Uniform}(0,1)< B_{2n}/B_n$}{$n\gets2n$\;}
Choose a parent cell uniformly among the $n$ cells\;
Draw its left, middle and right values conditional on $+,-,+$\;
\ForEach{prefix site whose sign is unknown}{
 Draw its value given all values drawn so far\;
 \lIf{the value is negative}{\Return $U_0$}
}
\Return $U_0-B_2$\;
\end{algorithm}

\paragraph{Expected work and short-ray variance.}
The fine levels are expensive, so we need to know how often we reach them. Suppose $r(h)=1-v^2h^2/2+\kappa h^4/24+o(h^4)$. Expanding $\cos\theta(h)=r(h)$ gives
\begin{equation}
 vh-\theta(h)=\frac{\kappa-v^4}{24v}\,h^3+o(h^3).
 \label{eq:angle}
\end{equation}
At fixed $L$, \cref{eq:tail} then gives $B_n=O(n^{-2})$. For $B_2>0$, we reach a level of $n$ cells with probability $B_n/B_2$, and since $n$ doubles at each level, $O(n^\gamma)$ work per level has finite expectation for $\gamma<2$. 

On short rays, the same expansion gives $B_2=O(L^3)$ as $L\to 0$, hence $\Var Z=O(L^6)$ by \cref{eq:variance}. Meanwhile, $U_0-B_2\le T\le U_0$ gives track-length variance $T(1-T)\sim vL/\pi$, so the ratio $\Var Z/[T(1-T)]$ is $O(L^5)$. The squared-exponential kernel and \matern{} kernels with $\nu>2$ admit the required expansion \citep[Sec.~4.2]{rasmussen2006}. For \matern{}~$3/2$ the expected crossing count is finite but the fourth-order expansion fails, and for the exponential covariance (\matern{}~$1/2$) even the expected count is infinite.

\subsection{Drawing the conditional field}
\label{sec:implementation}
We now describe how to sample the field conditional on an alternating triple and test its prefix. Our stationary scenes use the \matern{}~$5/2$ kernel, whose correlation at normalized separation $u$ is
\begin{equation}
 r(u)=(1+|u|+u^2/3)\exp(-|u|).
 \label{eq:matern}
\end{equation}

At cell width $h$ the required signs have probability $q_i=O(h^3)$, so rejection sampling from the field would take $1/q_i$ trials on average. Instead, we write the triple as a linear map of three independent standard normals. Their direction is uniform on the sphere, where the signs cut out a spherical triangle (\cref{fig:conditional-triple}), much as in sampling a triangular light \citep{arvo1995}. We propose an azimuth, accept it in proportion to the width of its allowed interval of axial cosines divided by its proposal density, and draw the cosine uniformly on that interval. An independent $\chi_3$ radius and the linear map then recover the conditional values in at most six trials on average at every cell width (\cref{app:proof}).

For the prefix, the field value and its first two derivatives form a Markov state \citep{hartikainen2010}. Given the triple, we draw the endpoint states of the cell jointly, then step outward until a prefix site tests negative or all are positive, in $O(n)$ constant-cost transitions. For a segment of normalized length $0.5$, for example, our two possible outputs differ by less than $0.0003$ and bracket the numerical reference transmittance of about $0.909$. The lower output first becomes negative near $L=8.2$. Our implementations have no level cap. They factor conditional covariances after dividing out their power of the cell width, which keeps fine cells well conditioned. If a draw's level would exceed a 64-bit cell index, they abort instead of returning a value; no run aborted, and the deepest grid selected in our mixed-field trials had 4,096 cells.

\section{Conditional visibility}
\label{sec:conditional}
Several launch distributions and fields admit an alternative to forced crossing. Suppose we can decompose the field along a ray into a scalar random variable $C$ and an independent residual field $R$, such that increasing $C$ raises the field everywhere on the segment,
\begin{equation}
 X(t)=m(t)+a(t)\,C+R(t),\qquad a(t)>0,
 \label{eq:scalar}
\end{equation}
with $m$ known. Holding $R$ fixed then reduces visibility to a one-dimensional threshold test,
\begin{equation}
 \Prob[\text{clear}\mid R]=1-F_C\Bigl(\sup_{t}\frac{-m(t)-R(t)}{a(t)}\Bigr),
 \label{eq:threshold}
\end{equation}
where $F_C$ is the cumulative distribution function of $C$. We evaluate it in closed form for Gaussian and $\chi$-distributed scalars, much as barrier-option estimators integrate a Gaussian coordinate \citep{achtsis2013}. Whether such a decomposition exists depends on the field and on what is known at launch; it requires a coefficient $a$ of known sign along the ray. Sites with $a<0$ instead add upper bounds on $C$ (\cref{sec:supp-twisted}).

\paragraph{Removing grid bias.}
On a grid, the supremum in \cref{eq:threshold} can underestimate the threshold and pass too much light. Let $Q_j$ denote the grid clearance after $j$ bisections, evaluated on a single residual. To include crossings between sites, we use the single-term telescoping estimator \citep{rhee2015} that \citet{misso2022} apply to ray-marched transmittance: we draw a level $K\ge1$ with probability $p_K$ and return
\begin{equation}
 Q_0-(Q_{K-1}-Q_K)/p_K,
 \label{eq:telescope}
\end{equation}
which subtracts every refinement difference in expectation. \Cref{app:surface,sec:supp-midpoint,sec:supp-dragon-shadow} prove finite variance and expected work for our instances.

\paragraph{Midpoint control.}
On a free-space ray, the field itself supplies a scalar. On a fixed grid, we write the standardized field as $X_i=R_i+r_iC$ at each site $i$, where $C$ is the midpoint value and $r_i>0$ its correlation with $X_i$. We integrate the tail of \cref{eq:threshold}, divide by the positive-entry probability, and use three-site clearance on the same residuals as a control variate. This \emph{midpoint control} is cheaper than forced crossing but unbiased only for the grid, unless we randomize its refinement with \cref{eq:telescope}.

\paragraph{A shared offset.}
A field of the form $F(\mathbf x)=d(\mathbf x)+a(\mathbf x)A+G(\mathbf x)$, with a standard normal $A$ shared by all sites and independent of the field $G$, directly has the form of \cref{eq:scalar} along every ray. This lets us perturb a scanned shape with a nonstationary field (\cref{sec:spatial}), whose signed-distance mean $d$ breaks the symmetry that our centered forced-crossing sampler relies on.

\begin{figure}[tb]
 \centering\includegraphics[width=\columnwidth]{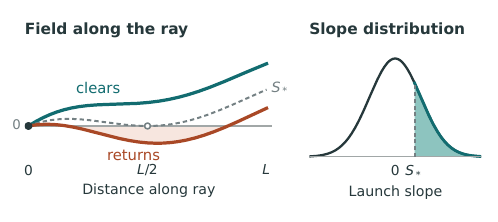}
 \caption{Holding the residual $R$ fixed lets us vary the launch slope. Both solid profiles start outward, but only the steeper one clears the segment, and at the critical slope $S_*$ the dashed profile just touches the surface again. The shaded tail above $S_*$ therefore gives visibility for this $R$ under Renewal.}
 \Description{Several ray profiles start at zero. The shallow profile crosses into the solid. A second panel shades the probability above the slope needed to stay in free space.}
 \label{fig:surface-slope}
\end{figure}

\subsection{Visibility from a surface}
\label{sec:surface}
At a surface hit, the shading point lies on the very surface that may block the light. A ray toward a sampled light \citep{shi2026} starts at $X(0)=0$, so we need $T_{\rm surf}$ of \cref{eq:transmittance}. Under \emph{Renewal} we retain only the zero, which leaves the launch slope $S=X'(0)$ to determine which side a transverse ray enters. For the centered \matern{} ray of \cref{eq:matern}, the Slepian representation \citep{lindgren2019} separates $S$ from an independent Gaussian field $R$,
\begin{equation}
 X(t)=a(t)S+R(t),\qquad a(t)=t(1+t)e^{-t},
 \label{eq:surface-slope}
\end{equation}
in normalized distance, with $R(0)=R'(0)=0$. Since $a(t)>0$ for $t>0$, this is \cref{eq:scalar} with $C=S$ for $t>0$, and visibility is the probability that $S$ exceeds the maximum of $-R(t)/a(t)$, including its limiting value zero at launch (\cref{fig:surface-slope,fig:supp-surface-launch}). Near launch, the division by the vanishing coefficient needs finer grid spacing.

Under \emph{Renewal+}, the slope distribution depends on which reading of the memory model the renderer implements (\cref{sec:background}). If only the unit normal $\mathbf n$ is retained, then at a prescribed zero of this isotropic field $S=(\mathbf n\cdot\boldsymbol\omega)\|\nabla F\|$, and we integrate over the scaled $\chi_3$ gradient length instead. If the renderer retains the sampled gradient, as the implementation of \citet{seyb2024} does, $S$ is fixed at its projection onto $\boldsymbol\omega$, as it is at tangency ($\mathbf n\cdot\boldsymbol\omega=0$). Visibility vanishes for $S<0$, and for a known $S\ge0$ we integrate the curvature $X''(0)$, whose coefficient $t^2e^{-t}/2$ is again positive.

Forced crossing also applies at a surface. The field $Y(t)=X(t)/t$ has the sign of $X(t)$ for $t>0$, yet extends continuously to $Y(0)=S$, so the alternating-triple test applies to a nonstationary field whose entry sign records the side of departure (\cref{app:surface}). All of these estimators are unbiased for a \emph{prescribed} zero with the stated law of $\mathcal I$. A crossing selected along an incoming ray changes this law, and the first crossing additionally implies a clear incoming segment; \cref{app:surface} discusses both.

\section{Evaluation}
\label{sec:results}
We measure how much variance direct estimation removes (\cref{sec:variance}), when deterministic approximations suffice (\cref{sec:deterministic}) and when they fail (\cref{sec:spatial}), and then turn to rays that leave a surface (\cref{sec:self-shadow}).

\begin{figure*}[t]
 \centering\includegraphics[width=\textwidth]{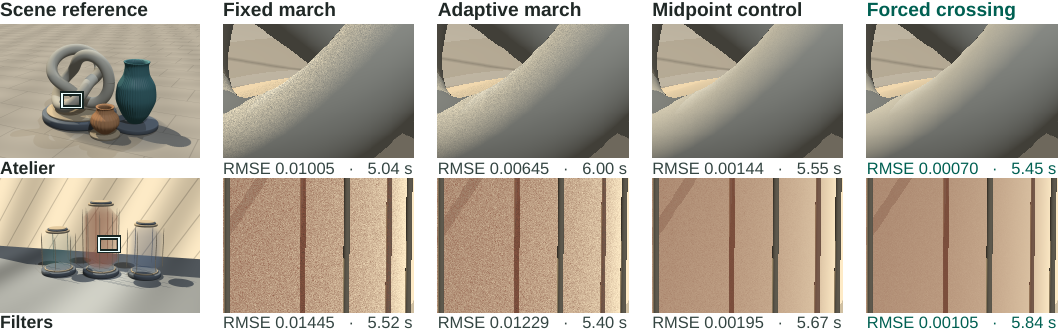}
 \caption{We compare the four estimators at about 5.5 CPU seconds per frame. A stationary field shadows the knot (\emph{Atelier}, top), and colored sheets tint the view through three vessels (\emph{Filters}, bottom). Both direct estimators outperform the marchers \citep{seyb2024,zhou2026}, and forced crossing roughly halves the full-image RGB RMSE of the midpoint control. Labels give RMSE and single-core time, and the $200\times140$ crops come from $2016\times1350$ frames.}
 \Description{Each row begins with an overview and a crop locator. Four enlarged crops compare fixed marching, adaptive marching, midpoint control, and forced crossing on the same part of the image.}
 \label{fig:noisy}
\end{figure*}

\paragraph{Baselines and measurements.}
As binary baselines, we compile the fixed-step marcher of \citet{seyb2024} unmodified and implement the adaptive rule of \citet[Alg.~1, Eq.~18]{zhou2026}, both with exact Gaussian transitions. We measure variance across independent frames at each pixel and linear RGB channel. Its average $V$ times the mean frame time $t$ on one Intel Xeon Platinum 8573C core measures the efficiency of unbiased estimators. Root-mean-square error (RMSE) against a reference also captures bias, so we use it whenever a method is biased. Figures show full-resolution renders, while quantitative comparisons use independent lower-resolution frames of the stated size. \Cref{sec:supp-main-values} lists exact values and confidence intervals.

\subsection{Variance reduction}
\label{sec:variance}
\begin{figure}[tb]
 \centering\includegraphics[width=.82\columnwidth]{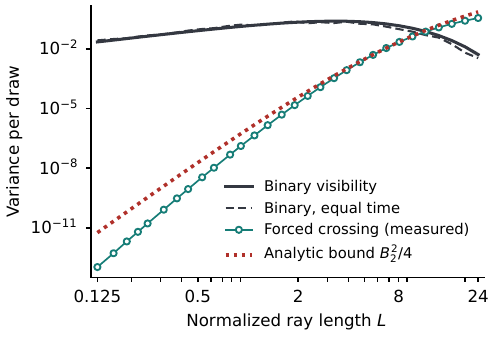}
 \caption{We compare the variance of forced crossing with binary visibility on \matern{}~$5/2$ segments. On short segments it is orders of magnitude lower, but by $L=13.94$ its variance per draw is $2.56$ times that of binary visibility. The plot compares 524,288 independent forced draws at each of 30 lengths with the analytic bound $B_2^2/4$, and evaluates $T(1-T)$ using an independent 1,048,576-path reference. The dashed line scales binary variance by the relative time of an adaptive free flight. Shading gives pointwise 99\% intervals for forcing and a simultaneous 99\% band for binary visibility.}
 \Description{Log--log plot of variance against segment length. Forced-crossing variance grows from near zero and overtakes binary visibility variance between lengths 11.625 and 13.9375. A dashed line, binary variance at equal time, lies close to the binary curve.}
 \label{fig:ray-variance}
\end{figure}

\Cref{fig:ray-variance} tests the prediction of \cref{sec:sampling} on isolated stationary rays. The measured variance of forced crossing stays below the analytic bound $B_2^2/4$ at every tested length, nearly reaching it at intermediate lengths. It lies orders of magnitude below binary variance on short segments, but it grows with length and exceeds binary variance near $L=12$. Timed together on one thread, a forced draw takes $0.8$ to $2.0$ times as long as an adaptive free flight \citep{zhou2026} at its cheapest step floor, so at equal time forced crossing is more efficient up to $L\approx11$.

\paragraph{Compositing two plumes.}
\label{sec:counterflow}
In \cref{fig:teaser}, each of 24 layers contains the zero sheets of an independent centered 3D \matern{}~$5/2$ field. Stretching depth by a spatially varying factor $a$ maps a segment of length $s$ to field length $as$. Under coaxial illumination, the first sheet in layer $j$ returns its prescribed radiance $E_j$, while a clear layer passes the mean radiance $L_{j+1}$ behind it, so independence of the layers gives
\begin{equation}
 L_j=(1-T_j)E_j+T_j L_{j+1},\qquad L_{25}=L_{\rm studio}.
 \label{eq:plume-composition}
\end{equation}
Independent unbiased samples $Z_j$ in place of $T_j$ thus preserve the mean radiance. Half of the occupied segments at $320\times180$ have a normalized length below $0.045$, so a free flight still picks a sheet or the background, whereas the two outputs of our estimator nearly coincide. At comparable CPU time, one forced sample per pixel has nearly three orders of magnitude lower RMSE than six adaptive free flights (\cref{tab:counterflow-cost}). Our estimator is more expensive per sample, however: a $1536\times864$ forced frame takes $15.9$ CPU seconds, $6.2\times$ the $2.6$ seconds of adaptive marching. This exceeds the per-ray range above in part because a march that hits a sheet skips the layers behind it, which saves it $19.2\%$ of the occupied segments. The eight-cell midpoint control is cheaper per sample, but at matched time it has $54\times$ the $Vt$ of forced crossing. Making it unbiased for continuous transmittance by random refinement raises this ratio to $104\times$ at one sample per pixel.

\begin{table}[t]
  \caption{At comparable CPU cost on the two plumes, one forced sample per pixel gives lower variance and RMSE than three midpoint-control samples or six adaptive free flights. A pilot selects samples per pixel (spp) for a target of $0.66$ core seconds, including visibility and compositing. We report full-image variance $V$ and RMSE over 24 independent $320\times180$ frames per method.}
  \label{tab:counterflow-cost}
  \centering
  \small
  \setlength{\tabcolsep}{3pt}
  \begin{tabular}{@{}lrrrr@{}}
    \toprule
    Estimator & spp & CPU (s) & $V$ & RMSE \\
    \midrule
    Adaptive march & 6 & 0.795 & $5.71\times10^{-3}$ & 0.07555 \\
    Midpoint (8 cells) & 3 & 0.759 & $2.77\times10^{-7}$ & 0.000527 \\
    Forced crossing & 1 & 0.628 & $6.24\times10^{-9}$ & 0.0000790 \\
    \bottomrule
  \end{tabular}
\end{table}

\paragraph{Shadows and colored filters.}
\label{sec:filters}
Direct estimation helps most where a free flight must pick between very different outcomes. In \cref{fig:noisy}, a field in an ellipsoid shadows the knot, and three colored vessels tint the view behind them. At one sample per affected pixel, adaptive marching has $118\times$ the variance of forced crossing on the knot and $231\times$ in the vessels (32 frames at $448\times300$). At matched time, the midpoint control comes closer, but still has $3.5\times$ and $3.4\times$ the $Vt$ of forced crossing, respectively. With an area light (\cref{fig:supp-knot-area}), however, every draw also samples a light position, and the cheaper midpoint control can afford more of them and reaches a lower matched-time RMSE. Relative to the midpoint control, forced crossing also reduces variance per draw by $17\times$ inside a jade dragon, $31.5\times$ through tufts over a woven swatch \citep{sadeghi2013}, and $5.9\times$ across the leaflets of a tree (\cref{fig:supp-foliage}).

\begin{figure*}[t]
\centering\includegraphics[width=\textwidth]{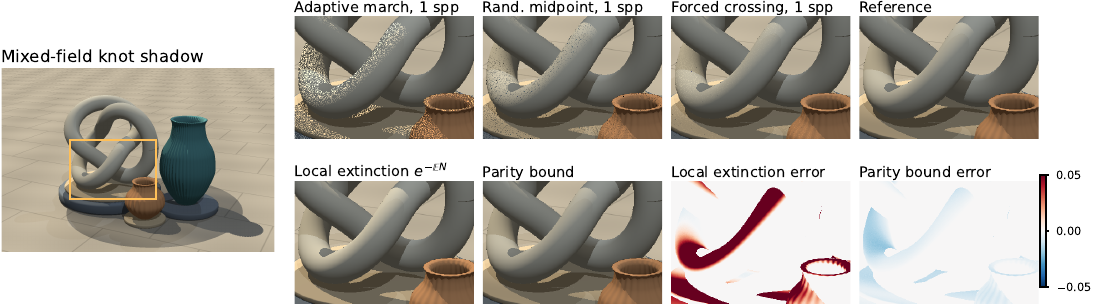}
\caption{We show that expected crossing count alone does not determine a shadow. Two mixed Gaussian fields shadow the knot, and all active shadow rays share one length and expected crossing count. Local extinction $e^{-\E N}$ therefore shades them alike and lightens the shadow (crop RGB RMSE $0.036$ against a 4,096-sample forced reference). The parity bound reaches $0.0041$ and stays within $0.022$ in linear luminance, while one forced sample has only noise ($0.0089$). Error maps show signed luminance error, clipped to $\pm0.05$; red is excess light. The $1024\times688$ overview uses 32 forced samples per pixel.}
\Description{The full knot locates a shadow crop. The top row shows one-sample crops for the adaptive marcher, randomized midpoint and forced crossing next to the reference. The bottom row shows local extinction, the parity bound and their signed error maps.}
\label{fig:mixed-continuous}
\end{figure*}

\subsection{Deterministic approximations}
\label{sec:deterministic}
Two cheap alternatives avoid sampling altogether: the parity bound of \cref{eq:parity}, and a table of transmittance against length where stationary rays share one curve.

On the plumes, both win. The parity bound takes only $0.015$\,s per frame and gives an RGB RMSE of $3.9\times10^{-5}$ against the independent reference. A single forced sample has about twice that error, and four samples match it. A 65-knot table built with forced crossing is cheaper still. It takes $0.006$\,s to construct and $0.010$\,s per frame, and twelve independent tables give a pooled RMSE of $5.0\times10^{-6}$. Its knot errors, however, persist across frames. Such short segments rarely cross the surface three or more times, which is the only case the parity bound gets wrong.

On the knot and vessels, the parity bound fails. It has an RGB RMSE of $3.8\times10^{-3}$ on both scenes at $448\times300$, since many shadow segments span several correlation lengths, where realizations with three or more crossings become more likely. Forced crossing reaches $1.4\times10^{-3}$ and $2.1\times10^{-3}$ at a budget of $0.12$ CPU seconds per frame. A first-passage table \citep{seyb2024} remains cheaper for repeated queries through the ellipsoid, and recovers its $3.6$\,s build cost after eleven frames. Local extinction \citep{cui2026} overestimates transmittance at the positive lengths tested, with RGB RMSE from $4.0$ to $5.3\times10^{-3}$ on all three stationary scenes (\cref{sec:supp-prior-models}). On long stationary rays the ratio of its prediction to the true transmittance grows exponentially, since its decay rate lies below a lower bound on the true one (\cref{app:exponent}).

\paragraph{Bias of fixed-step marching.}
To separate missed crossings from implementation choices, we repeat the fixed-step experiment with an additional test at the far endpoint. At step $0.25$, the released marcher of \citet{seyb2024} passes about 11 extra percentage points of background light on plume rays (\cref{fig:bias-counterflow}). Most of this excess comes from the far endpoint, which its loop never tests and which most plume segments fall short of. Testing the endpoint as well lowers the excess below $0.2$ points (\cref{sec:supp-prior-bias}), so on these short segments the crossings missed between sites matter far less than the untested final step. Below step $0.25$, halving the step roughly halves this bias but nearly doubles the cost, and refining the grid of joint-sign integration \citep{sellan2023} also buys lower bias with higher cost (\cref{fig:supp-bias-cost}). Three sites alone give an RGB RMSE of $5.6\times10^{-4}$, and one forced sample lowers this to $7.95\times10^{-5}$ (24 frames).

\subsection{Spatially varying fields}
\label{sec:spatial}
Spatially varying fields break the shared curve that tables rely on.

\paragraph{Equal crossing counts.}
\label{sec:hetero}
Under local extinction \citep{cui2026}, the expected crossing count would play the role of rescaled length for varying covariance. We test this by mixing two independent centered \matern{}~$5/2$ fields as $F(\mathbf x)=G_1(\mathbf x)\cos\alpha(\mathbf x)+G_2(\mathbf x)\sin\alpha(\mathbf x)$, which alters the correlations between sites but not the pointwise variance. On two rays of length $\pi$ we take $\alpha(t)=1.25\sin(t+\phi)$, with $\phi=0$ (ray A) or $\pi/2$ (ray B), and inverse correlation scale $0.68$. Both rays have the same expected crossing count, which by sign symmetry equals the integrated local extinction \citep[Eq.~19]{cui2026}, yet ray A transmits nearly twice the light of ray B (\cref{tab:equal-crossings}).

\begin{table}[tb]
 \caption{Two rays with equal length and expected crossing count. The continuous transmittances are 99\% intervals that include sampling and missed-crossing error.}
 \label{tab:equal-crossings}
 \centering\small
 \begin{tabular}{@{}lrr@{}}
  \toprule
  & Ray A & Ray B \\
  \midrule
  Expected crossings $\E N$ & $0.914$ & $0.914$ \\
  Endpoint correlation & $0.550$ & $-0.441$ \\
  $\Prob[N\ \text{odd}]$ & $0.31$ & $0.65$ \\
  Local extinction, $\exp(-\E N)$ & $0.401$ & $0.401$ \\
  Parity bound & $0.385$ & $0.220$ \\
  Continuous $T$ & $[0.401,0.405]$ & $[0.224,0.228]$ \\
  \bottomrule
 \end{tabular}
\end{table}

The parity bound explains why. A blocked ray with one crossing contributes one to $\E N$, whereas one with two crossings contributes two but is blocked only once. Since the endpoint signs differ exactly when $N$ is odd, the endpoint correlation fixes $\Prob[N\ \text{odd}]$, and the crossings of ray A more often come in pairs. The same expected count is thus concentrated in fewer realizations, more of them stay clear, and the bound $1-(\E N+\Prob[N\ \text{odd}])/2$ is higher. Whether a ray is blocked therefore depends on how its crossings are arranged, not only on how many there are.

To render this effect, we put the mixed fields in a cylinder that shadows the knot, so that all 1,403 active shadow segments share the same length and expected crossing count (\cref{fig:mixed-continuous}). The parity bound costs almost nothing and correlates with the reference at $0.9995$ across the shadow rays, but its full-image RGB RMSE of $2.3\times10^{-3}$ at $128\times86$ is $1.6\times$ that of eleven forced samples.

\begin{figure}[tb]
 \centering\includegraphics[width=\columnwidth]{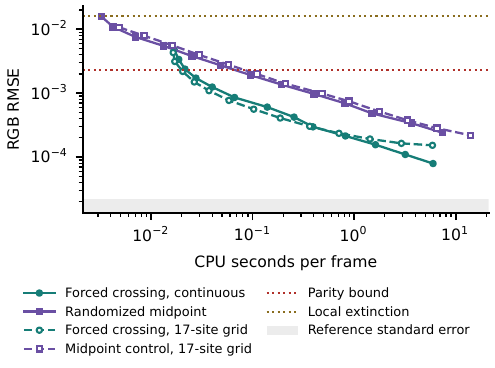}
 \caption{We plot RGB RMSE against CPU time for the mixed-field knot shadow at $128\times86$, using six independent frames per budget. Forced crossing on a fixed 17-site grid levels off at its grid bias, and continuous forced crossing overtakes it above $0.44$ CPU seconds per frame. Dotted lines mark the deterministic approximations. The independent 65-site reference has the shaded standard error and a grid error below $1.3\times10^{-5}$.}
 \Description{Log-log plot of RMSE against CPU seconds. Continuous forced crossing decreases steadily; the 17-site forced variant starts slightly lower but flattens. Midpoint methods lie higher. Two horizontal dotted lines mark local extinction and the parity bound.}
 \label{fig:convergence}
\end{figure}

\Cref{fig:convergence} compares the estimators over a range of budgets, against a finer independent reference than in our other mixed-field measurements. Forced crossing falls below the parity bound by eight samples per pixel. Restricting it to a fixed 17-site grid makes each sample slightly cheaper and less variable, so the truncated estimator has lower RMSE at small budgets (at eleven samples, $1.34$ versus $1.47\times10^{-3}$). Its RMS bias of $1.5\times10^{-4}$, however, does not decrease with more samples, and at equal time continuous forced crossing overtakes it between 256 and 512 samples per pixel. Unbiased randomized midpoint integration matches forced crossing only at the smallest budget, and midpoint control on the 17-site grid stays above it throughout. In a matched-time benchmark, randomized midpoint samples have $5.3\times$ the $Vt$ of forced crossing. On a 17-site grid, joint-sign integration following \citet{sellan2023} has $7.7\times$ the variance of forced crossing at comparable cost.

\paragraph{A perturbed scan.}
To perturb the Asian Dragon scan (XYZ RGB and the Stanford Computer Graphics Laboratory), we take its signed distance $d$ as the mean, following Fig.~19 of \citet{seyb2024}. The surface (\cref{sec:supp-glossy}) is then the zero set of $F(\mathbf{x})=d(\mathbf{x})+a(\mathbf{x})\bigl[\sqrt{0.4}\,A+\sqrt{0.6}\,G(\mathbf{x})\bigr]$, which has the shared-offset form of \cref{sec:conditional}. We draw $K$ in \cref{eq:telescope} with $p_K=0.65(0.35)^{K-1}$. Over 40 one-sample $528\times162$ images, the $0.5$-step marcher has $3.9\times$ the variance of this continuous shadow estimator (\cref{fig:supp-spatial-dragon}). Accounting for time narrows this gap. At $264\times81$, its $Vt$ is $1.79\times$ ours, and a step-$1$ marcher matches us at $0.97\times$, although both marchers are biased. Integrating the offset on the $0.5$-step grid without refinement is the most efficient method we tested, and removing its discretization bias by random refinement raises $Vt$ by $1.57\times$. The fixed grids retain this bias: the $0.5$-step marcher passes an extra $1.8\times10^{-4}$ of the direct light relative to a four-times-finer grid, a lower bound on its bias.

\subsection{Self-shadowing from a GPIS hit}
\label{sec:self-shadow}
\begin{figure*}[t]
\centering\includegraphics[width=\textwidth]{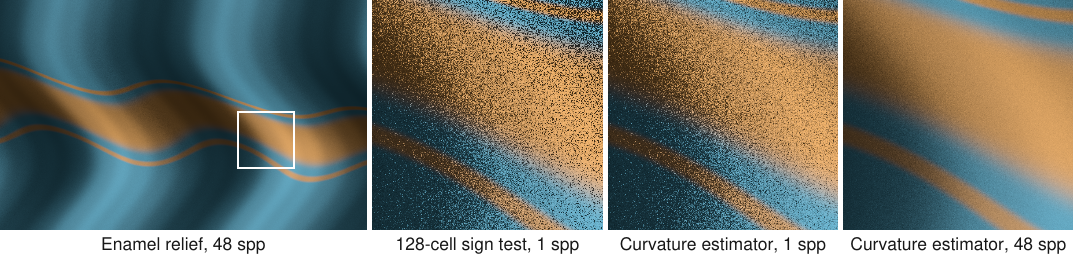}
\caption{We render self-shadowing on a Mat\'ern $5/2$ heightfield, where each shading point lies on the surface that may block its light. Both one-sample crops use the same vertical camera hits, whose normals fix the outgoing slopes. Integrating over the remaining uncertainty in curvature reduces full-image RGB variance by $1.36\times$ and variance times CPU cost by $3.31\times$ relative to testing 128 cells for a return to the surface. The overview and rightmost crop average 48 independent samples per pixel.}
\Description{The reference view locates the teal and amber ridges. Two crops compare binary and conditional one-sample direct lighting, followed by the matching reference crop.}
\label{fig:surface-shadow}
\end{figure*}

On isolated \matern{} rays leaving a prescribed zero, the estimators of \cref{sec:surface} reduce variance relative to binary sampling by factors between $9.6\times$ and about $9{,}000\times$ at lengths one and two, depending on the estimator and the retained observations (\cref{app:surface}). At length six, forced crossing still reduces it by $18.7\times$, but slope integration has $2.7\times$ the binary variance. We then let the camera select the hit (\cref{fig:surface-shadow}). A vertical ray meets the heightfield $F(x,y,z)=z-H(x,y)$ once, so its height accounts for the clear approach, and since $\partial_z F=1$, its normal fixes the slope toward the light. At the same camera hits, integrating the curvature reduces mean RGB variance by $1.36\times$ relative to a 128-cell sign test (64 independent $192\times120$ frames). It also reduces the typical one-sample frame time from 54.9 to 22.5\,ms. A 16-cell test has lower $Vt$, but passes $3.1\times10^{-4}$ more mean radiance.

\section{Limitations and future work}
\label{sec:limitations}
\paragraph{Short versus long segments.}
Forced crossing excels on short segments, but its variance exceeds binary variance beyond $L\approx12$, or $L\approx11$ at equal time (\cref{fig:ray-variance}). Long segments can also produce negative samples, and clamping them biases radiance. In our renders, stationary forced crossing produced none, while $0.05\%$ of single samples on the mixed field and $0.2\%$ of one-sample dragon shadow pixels were negative. A length-dependent starting grid guarantees at most binary variance per sample for stationary \matern{}~$5/2$ free-space starts, but not at equal cost: at $L=24$ it needs 1,024 cells (\cref{app:proof}).

\paragraph{Repeated versus unique queries.}
When stationary rays share a transmittance curve, a table built once with forced crossing is cheaper than online estimation (\cref{sec:deterministic}), although its errors persist across frames. In spatially varying fields, rays of equal length and expected crossing count can transmit different amounts of light (\cref{sec:hetero}), so no table indexed by these two quantities suffices.

\paragraph{Supported covariances.}
Our sampler requires a finite expected crossing count, which excludes the exponential kernel. The squared-exponential kernel satisfies our short-ray variance bound, but lacks the finite-dimensional Markov representation \citep{hartikainen2010} that keeps our prefix test cheap. For it, \cref{app:se-pair} gives a different unbiased estimator, with variance $O(L^{20})$ on short rays. For a varying mean, \cref{app:general} gives an unbiased sampler, but its variance exceeded binary variance on our harmonic test.

\paragraph{Information along the path.}
Our launch laws cover \emph{Renewal} and \emph{Renewal+}. \emph{Global-$n$} and \emph{Global} \citep{seyb2024}, however, retain earlier observations along the path. Unlike on the heightfield of \cref{fig:surface-shadow}, the same hit and normal are compatible with different incoming paths, which matters on steep fields: on one with standard deviation $0.6$ times its length scale, \citet{aguerre2026} find the renderer of \citet{seyb2024} 10--15\% darker than the \emph{Global} model, because reflected rays forget the surface they leave. Sampling a shadow segment jointly with the earlier one could account for it.

\paragraph{Parallel execution.}
At $L=0.5$, a draw averages 3.1 state transitions, while the longest of 32 independent draws averages 22.1. GPU lanes in lockstep would wait for the longest; we timed only CPUs.

\section{Conclusion}
\label{sec:conclusion}
In this paper, we have shown how to estimate the transmittance of a continuous GPIS ray without bias. For centered fields and short segments, a closed-form test at the endpoints and midpoint captures most of the answer. Rice's formula bounds the remaining residual in closed form, so single-term debiasing corrects it with one sampled cell. Both possible outputs then nearly coincide, and as segments shorten the variance falls far faster than that of a sampled free flight. Each sample can cost more, however, and on long segments a binary test remains the better choice. For rays that leave a surface, integrating a single Gaussian scalar is unbiased under a prescribed launch distribution. Extending these guarantees to visibility conditioned on the complete incoming path remains open. We hope that estimating visibility, rather than sampling it, will make GPISes more practical to render.

\paragraph{Use of AI} This work was carried out with extensive help from AI models, as an experiment in using them to close the gaps that open when graphics borrows mathematics from other fields. OpenAI Codex (GPT-6) assisted with derivations, code, experiments, figures and writing, GPT-6.3 (OpenAI) produced the Lean proof for the \matern{}~$5/2$ kernel (\cref{app:matern-elem}), and Claude (Anthropic) assisted with writing, supporting experiments, reproduction scripts and checking the formal proofs. Results marked as machine-checked in \cref{app:persistence} were verified by the Lean kernel. The ancillary files include the formal proofs. The images are renderer output, and plots use the stated functions and measurements.

\bibliographystyle{ACM-Reference-Format}
\bibliography{references}


\begin{thebibliography}{55}


\ifx \showCODEN    \undefined \def \showCODEN     #1{\unskip}     \fi
\ifx \showISBNx    \undefined \def \showISBNx     #1{\unskip}     \fi
\ifx \showISBNxiii \undefined \def \showISBNxiii  #1{\unskip}     \fi
\ifx \showISSN     \undefined \def \showISSN      #1{\unskip}     \fi
\ifx \showLCCN     \undefined \def \showLCCN      #1{\unskip}     \fi
\ifx \shownote     \undefined \def \shownote      #1{#1}          \fi
\ifx \showarticletitle \undefined \def \showarticletitle #1{#1}   \fi
\ifx \showURL      \undefined \def \showURL       {\relax}        \fi
\providecommand\bibfield[2]{#2}
\providecommand\bibinfo[2]{#2}
\providecommand\natexlab[1]{#1}
\providecommand\showeprint[2][]{arXiv:#2}
\makeatletter
\@ifundefined{NAT@parse@date}{}{\let\NAT@parse@date@orig\NAT@parse@date}
\@ifundefined{NAT@parse@date}{}{\def\NAT@parse@date#1#2#3#4#5#6@@{\NAT@parse@date@orig#1#2#3#4#5#6@@\def\NAT@tempyear{0000}\def\NAT@tempexlab{{?}}\ifx\NAT@year\NAT@tempyear\ifx\NAT@exlab\NAT@tempexlab\def\NAT@date{[n.\,d.]}\else\edef\NAT@date{[n.\,d.]\NAT@exlab}\fi\fi}}
\makeatother

\bibitem[Achtsis et~al\mbox{.}(2013)]%
        {achtsis2013}
\bibfield{author}{\bibinfo{person}{Nico Achtsis}, \bibinfo{person}{Ronald
  Cools}, {and} \bibinfo{person}{Dirk Nuyens}.}
  \bibinfo{year}{2013}\natexlab{}.
\newblock \showarticletitle{Conditional Sampling for Barrier Option Pricing
  under the {LT} Method}.
\newblock \bibinfo{journal}{\emph{SIAM Journal on Financial Mathematics}}
  \bibinfo{volume}{4}, \bibinfo{number}{1} (\bibinfo{year}{2013}),
  \bibinfo{pages}{327--352}.
\newblock
\href{https://doi.org/10.1137/110855909}{doi:\nolinkurl{10.1137/110855909}}


\bibitem[Adler et~al\mbox{.}(2012)]%
        {adler2012}
\bibfield{author}{\bibinfo{person}{Robert~J. Adler}, \bibinfo{person}{Jose~H.
  Blanchet}, {and} \bibinfo{person}{Jingchen Liu}.}
  \bibinfo{year}{2012}\natexlab{}.
\newblock \showarticletitle{Efficient {Monte Carlo} for high excursions of
  {Gaussian} random fields}.
\newblock \bibinfo{journal}{\emph{The Annals of Applied Probability}}
  \bibinfo{volume}{22}, \bibinfo{number}{3} (\bibinfo{year}{2012}),
  \bibinfo{pages}{1167--1214}.
\newblock
\href{https://doi.org/10.1214/11-AAP792}{doi:\nolinkurl{10.1214/11-AAP792}}


\bibitem[Aguerre(2026)]%
        {aguerre2026}
\bibfield{author}{\bibinfo{person}{Jose Aguerre}.}
  \bibinfo{year}{2026}\natexlab{}.
\newblock \bibinfo{title}{{ReCache-GPIS}: Realization Caching for Fast {GPU}
  Path Tracing of Stochastic Geometry}.
\newblock \bibinfo{howpublished}{arXiv:2612.25430 [cs.GR]}.
\newblock
\href{https://doi.org/10.48550/arXiv.2612.25430}{doi:\nolinkurl{10.48550/arXiv.2612.25430}}


\bibitem[Arvo(1995)]%
        {arvo1995}
\bibfield{author}{\bibinfo{person}{James Arvo}.}
  \bibinfo{year}{1995}\natexlab{}.
\newblock \showarticletitle{Stratified sampling of spherical triangles}. In
  \bibinfo{booktitle}{\emph{Proceedings of the 22nd Annual Conference on
  Computer Graphics and Interactive Techniques}}.
  \bibinfo{publisher}{Association for Computing Machinery},
  \bibinfo{address}{New York, NY, USA}, \bibinfo{pages}{437--438}.
\newblock
\href{https://doi.org/10.1145/218380.218500}{doi:\nolinkurl{10.1145/218380.218500}}


\bibitem[Au and Beck(2001)]%
        {au2001}
\bibfield{author}{\bibinfo{person}{Siu-Kui Au} {and} \bibinfo{person}{James~L.
  Beck}.} \bibinfo{year}{2001}\natexlab{}.
\newblock \showarticletitle{First excursion probabilities for linear systems by
  very efficient importance sampling}.
\newblock \bibinfo{journal}{\emph{Probabilistic Engineering Mechanics}}
  \bibinfo{volume}{16}, \bibinfo{number}{3} (\bibinfo{year}{2001}),
  \bibinfo{pages}{193--207}.
\newblock
\href{https://doi.org/10.1016/S0266-8920(01)00002-9}{doi:\nolinkurl{10.1016/S0266-8920(01)00002-9}}


\bibitem[Aza{\"{i}}s and Wschebor(2009)]%
        {azais2009}
\bibfield{author}{\bibinfo{person}{Jean-Marc Aza{\"{i}}s} {and}
  \bibinfo{person}{Mario Wschebor}.} \bibinfo{year}{2009}\natexlab{}.
\newblock \bibinfo{booktitle}{\emph{Level Sets and Extrema of Random Processes
  and Fields}}.
\newblock \bibinfo{publisher}{John Wiley \& Sons}, \bibinfo{address}{Hoboken,
  NJ, USA}.
\newblock
\href{https://doi.org/10.1002/9780470434642}{doi:\nolinkurl{10.1002/9780470434642}}


\bibitem[Bitterli et~al\mbox{.}(2018)]%
        {bitterli2018framework}
\bibfield{author}{\bibinfo{person}{Benedikt Bitterli}, \bibinfo{person}{Srinath
  Ravichandran}, \bibinfo{person}{Thomas M{\"u}ller}, \bibinfo{person}{Magnus
  Wrenninge}, \bibinfo{person}{Jan Nov{\'a}k}, \bibinfo{person}{Steve
  Marschner}, {and} \bibinfo{person}{Wojciech Jarosz}.}
  \bibinfo{year}{2018}\natexlab{}.
\newblock \showarticletitle{A Radiative Transfer Framework for Non-Exponential
  Media}.
\newblock \bibinfo{journal}{\emph{ACM Transactions on Graphics}}
  \bibinfo{volume}{37}, \bibinfo{number}{6}, Article \bibinfo{articleno}{225}
  (\bibinfo{year}{2018}), \bibinfo{numpages}{17}~pages.
\newblock
\href{https://doi.org/10.1145/3272127.3275103}{doi:\nolinkurl{10.1145/3272127.3275103}}


\bibitem[Bourlier et~al\mbox{.}(2002)]%
        {bourlier2002}
\bibfield{author}{\bibinfo{person}{C. Bourlier}, \bibinfo{person}{G. Berginc},
  {and} \bibinfo{person}{J. Saillard}.} \bibinfo{year}{2002}\natexlab{}.
\newblock \showarticletitle{Monostatic and bistatic statistical shadowing
  functions from a one-dimensional stationary randomly rough surface according
  to the observation length: {I}. Single scattering}.
\newblock \bibinfo{journal}{\emph{Waves in Random Media}} \bibinfo{volume}{12},
  \bibinfo{number}{2} (\bibinfo{year}{2002}), \bibinfo{pages}{145--173}.
\newblock
\href{https://doi.org/10.1088/0959-7174/12/2/301}{doi:\nolinkurl{10.1088/0959-7174/12/2/301}}


\bibitem[Bray et~al\mbox{.}(2013)]%
        {bray2013persistence}
\bibfield{author}{\bibinfo{person}{Alan~J. Bray}, \bibinfo{person}{Satya~N.
  Majumdar}, {and} \bibinfo{person}{Gr{\'e}gory Schehr}.}
  \bibinfo{year}{2013}\natexlab{}.
\newblock \showarticletitle{Persistence and First-Passage Properties in
  Non-equilibrium Systems}.
\newblock \bibinfo{journal}{\emph{Advances in Physics}} \bibinfo{volume}{62},
  \bibinfo{number}{3} (\bibinfo{year}{2013}), \bibinfo{pages}{225--361}.
\newblock
\href{https://doi.org/10.1080/00018732.2013.803819}{doi:\nolinkurl{10.1080/00018732.2013.803819}}


\bibitem[Chen et~al\mbox{.}(2026)]%
        {chen2026}
\bibfield{author}{\bibinfo{person}{Junjie Chen}, \bibinfo{person}{Zhimin Fan},
  \bibinfo{person}{Ling-Qi Yan}, \bibinfo{person}{Junqiu Zhu},
  \bibinfo{person}{Yanwen Guo}, \bibinfo{person}{Kun Zhou}, {and}
  \bibinfo{person}{Jie Guo}.} \bibinfo{year}{2026}\natexlab{}.
\newblock \showarticletitle{Bounding Stratified {Bernoulli} Impulses for Ray
  Marching {Gaussian} Process Implicit Surfaces}.
\newblock \bibinfo{journal}{\emph{ACM Transactions on Graphics}}
  \bibinfo{volume}{45}, \bibinfo{number}{4} (\bibinfo{year}{2026}),
  \bibinfo{numpages}{15}~pages.
\newblock
\href{https://doi.org/10.1145/3811311}{doi:\nolinkurl{10.1145/3811311}}


\bibitem[Childs(1967)]%
        {childs1967}
\bibfield{author}{\bibinfo{person}{Donald~R. Childs}.}
  \bibinfo{year}{1967}\natexlab{}.
\newblock \showarticletitle{Reduction of the multivariate normal integral to
  characteristic form}.
\newblock \bibinfo{journal}{\emph{Biometrika}} \bibinfo{volume}{54},
  \bibinfo{number}{1--2} (\bibinfo{year}{1967}), \bibinfo{pages}{293--300}.
\newblock
\href{https://doi.org/10.1093/biomet/54.1-2.293}{doi:\nolinkurl{10.1093/biomet/54.1-2.293}}


\bibitem[Cui et~al\mbox{.}(2026)]%
        {cui2026}
\bibfield{author}{\bibinfo{person}{Jack Cui}, \bibinfo{person}{Kehan Xu},
  \bibinfo{person}{Eugene d'Eon}, {and} \bibinfo{person}{Wojciech Jarosz}.}
  \bibinfo{year}{2026}\natexlab{}.
\newblock \bibinfo{title}{{Gaussian} Process Implicit Surfaces as Participating
  Media: Realization-Free Rendering from Level-Crossing Statistics}.
\newblock \bibinfo{howpublished}{arXiv:2609.14695 [cs.GR]}.
\newblock
\href{https://doi.org/10.48550/arXiv.2609.14695}{doi:\nolinkurl{10.48550/arXiv.2609.14695}}


\bibitem[de~Moura and Ullrich(2021)]%
        {demoura2021}
\bibfield{author}{\bibinfo{person}{Leonardo de Moura} {and}
  \bibinfo{person}{Sebastian Ullrich}.} \bibinfo{year}{2021}\natexlab{}.
\newblock \showarticletitle{The {Lean} 4 Theorem Prover and Programming
  Language}. In \bibinfo{booktitle}{\emph{Automated Deduction -- CADE 28}}
  \emph{(\bibinfo{series}{Lecture Notes in Computer Science},
  Vol.~\bibinfo{volume}{12699})}. \bibinfo{publisher}{Springer},
  \bibinfo{pages}{625--635}.
\newblock
\href{https://doi.org/10.1007/978-3-030-79876-5_37}{doi:\nolinkurl{10.1007/978-3-030-79876-5_37}}


\bibitem[Durbin(1985)]%
        {durbin1985}
\bibfield{author}{\bibinfo{person}{J. Durbin}.}
  \bibinfo{year}{1985}\natexlab{}.
\newblock \showarticletitle{The First-Passage Density of a Continuous
  {Gaussian} Process to a General Boundary}.
\newblock \bibinfo{journal}{\emph{Journal of Applied Probability}}
  \bibinfo{volume}{22}, \bibinfo{number}{1} (\bibinfo{year}{1985}),
  \bibinfo{pages}{99--122}.
\newblock
\href{https://doi.org/10.2307/3213751}{doi:\nolinkurl{10.2307/3213751}}


\bibitem[Feldheim et~al\mbox{.}(2021)]%
        {feldheim2021}
\bibfield{author}{\bibinfo{person}{Naomi Feldheim}, \bibinfo{person}{Ohad
  Feldheim}, {and} \bibinfo{person}{Shahaf Nitzan}.}
  \bibinfo{year}{2021}\natexlab{}.
\newblock \showarticletitle{Persistence of {Gaussian} stationary processes: A
  spectral perspective}.
\newblock \bibinfo{journal}{\emph{The Annals of Probability}}
  \bibinfo{volume}{49}, \bibinfo{number}{3} (\bibinfo{year}{2021}),
  \bibinfo{pages}{1067--1096}.
\newblock
\href{https://doi.org/10.1214/20-AOP1470}{doi:\nolinkurl{10.1214/20-AOP1470}}


\bibitem[FitzGerald et~al\mbox{.}(2022)]%
        {fitzgerald2022}
\bibfield{author}{\bibinfo{person}{Will FitzGerald}, \bibinfo{person}{Roger
  Tribe}, {and} \bibinfo{person}{Oleg Zaboronski}.}
  \bibinfo{year}{2022}\natexlab{}.
\newblock \showarticletitle{Asymptotic Expansions for a Class of {Fredholm}
  {Pfaffians} and Interacting Particle Systems}.
\newblock \bibinfo{journal}{\emph{The Annals of Probability}}
  \bibinfo{volume}{50}, \bibinfo{number}{6} (\bibinfo{year}{2022}),
  \bibinfo{pages}{2409--2474}.
\newblock
\href{https://doi.org/10.1214/22-AOP1586}{doi:\nolinkurl{10.1214/22-AOP1586}}


\bibitem[Genz and Bretz(2009)]%
        {genz2009}
\bibfield{author}{\bibinfo{person}{Alan Genz} {and} \bibinfo{person}{Frank
  Bretz}.} \bibinfo{year}{2009}\natexlab{}.
\newblock \bibinfo{booktitle}{\emph{Computation of Multivariate Normal and $t$
  Probabilities}}.
\newblock \bibinfo{publisher}{Springer}, \bibinfo{address}{Berlin, Germany}.
\newblock
\href{https://doi.org/10.1007/978-3-642-01689-9}{doi:\nolinkurl{10.1007/978-3-642-01689-9}}


\bibitem[Hartikainen and S{\"{a}}rkk{\"{a}}(2010)]%
        {hartikainen2010}
\bibfield{author}{\bibinfo{person}{Jouni Hartikainen} {and}
  \bibinfo{person}{Simo S{\"{a}}rkk{\"{a}}}.} \bibinfo{year}{2010}\natexlab{}.
\newblock \showarticletitle{Kalman filtering and smoothing solutions to
  temporal {Gaussian} process regression models}. In
  \bibinfo{booktitle}{\emph{2010 IEEE International Workshop on Machine
  Learning for Signal Processing}}. \bibinfo{publisher}{IEEE},
  \bibinfo{address}{Piscataway, NJ, USA}, \bibinfo{pages}{379--384}.
\newblock
\href{https://doi.org/10.1109/MLSP.2010.5589113}{doi:\nolinkurl{10.1109/MLSP.2010.5589113}}


\bibitem[Huang et~al\mbox{.}(2026)]%
        {huang2026}
\bibfield{author}{\bibinfo{person}{Minghao Huang}, \bibinfo{person}{Yuang Cui},
  \bibinfo{person}{Beibei Wang}, {and} \bibinfo{person}{Lingqi Yan}.}
  \bibinfo{year}{2026}\natexlab{}.
\newblock \showarticletitle{Macrofacet Theory for {Gaussian} Process
  Statistical Surfaces}.
\newblock \bibinfo{journal}{\emph{ACM Transactions on Graphics}}
  \bibinfo{volume}{45}, \bibinfo{number}{6}, Article \bibinfo{articleno}{259}
  (\bibinfo{year}{2026}), \bibinfo{numpages}{15}~pages.
\newblock
\href{https://doi.org/10.1145/3842571}{doi:\nolinkurl{10.1145/3842571}}


\bibitem[Karp et~al\mbox{.}(1989)]%
        {karp1989}
\bibfield{author}{\bibinfo{person}{Richard~M. Karp}, \bibinfo{person}{Michael
  Luby}, {and} \bibinfo{person}{Neal Madras}.} \bibinfo{year}{1989}\natexlab{}.
\newblock \showarticletitle{Monte-Carlo approximation algorithms for
  enumeration problems}.
\newblock \bibinfo{journal}{\emph{Journal of Algorithms}} \bibinfo{volume}{10},
  \bibinfo{number}{3} (\bibinfo{year}{1989}), \bibinfo{pages}{429--448}.
\newblock
\href{https://doi.org/10.1016/0196-6774(89)90038-2}{doi:\nolinkurl{10.1016/0196-6774(89)90038-2}}


\bibitem[Kettunen et~al\mbox{.}(2021)]%
        {kettunen2021}
\bibfield{author}{\bibinfo{person}{Markus Kettunen}, \bibinfo{person}{Eugene
  d'Eon}, \bibinfo{person}{Jacopo Pantaleoni}, {and} \bibinfo{person}{Jan
  Nov{\'{a}}k}.} \bibinfo{year}{2021}\natexlab{}.
\newblock \showarticletitle{An unbiased ray-marching transmittance estimator}.
\newblock \bibinfo{journal}{\emph{ACM Transactions on Graphics}}
  \bibinfo{volume}{40}, \bibinfo{number}{4}, Article \bibinfo{articleno}{137}
  (\bibinfo{year}{2021}), \bibinfo{numpages}{20}~pages.
\newblock
\href{https://doi.org/10.1145/3450626.3459937}{doi:\nolinkurl{10.1145/3450626.3459937}}


\bibitem[Li and Liu(2015)]%
        {li2015}
\bibfield{author}{\bibinfo{person}{Xiaoou Li} {and} \bibinfo{person}{Jingchen
  Liu}.} \bibinfo{year}{2015}\natexlab{}.
\newblock \showarticletitle{Rare-event simulation and efficient discretization
  for the supremum of {Gaussian} random fields}.
\newblock \bibinfo{journal}{\emph{Advances in Applied Probability}}
  \bibinfo{volume}{47}, \bibinfo{number}{3} (\bibinfo{year}{2015}),
  \bibinfo{pages}{787--816}.
\newblock
\href{https://doi.org/10.1239/aap/1444308882}{doi:\nolinkurl{10.1239/aap/1444308882}}


\bibitem[Lindgren(2019)]%
        {lindgren2019}
\bibfield{author}{\bibinfo{person}{Georg Lindgren}.}
  \bibinfo{year}{2019}\natexlab{}.
\newblock \showarticletitle{{Gaussian} Integrals and {Rice} Series in Crossing
  Distributions---to Compute the Distribution of Maxima and Other Features of
  {Gaussian} Processes}.
\newblock \bibinfo{journal}{\emph{Statist. Sci.}} \bibinfo{volume}{34},
  \bibinfo{number}{1} (\bibinfo{year}{2019}), \bibinfo{pages}{100--128}.
\newblock
\href{https://doi.org/10.1214/18-STS662}{doi:\nolinkurl{10.1214/18-STS662}}


\bibitem[Lindgren et~al\mbox{.}(2022)]%
        {lindgren2022}
\bibfield{author}{\bibinfo{person}{Georg Lindgren}, \bibinfo{person}{Krzysztof
  Podg{\'{o}}rski}, {and} \bibinfo{person}{Igor Rychlik}.}
  \bibinfo{year}{2022}\natexlab{}.
\newblock \showarticletitle{Effective persistency evaluation via exact
  excursion distributions for random processes and fields}.
\newblock \bibinfo{journal}{\emph{Journal of Physics Communications}}
  \bibinfo{volume}{6}, \bibinfo{number}{3} (\bibinfo{year}{2022}),
  \bibinfo{pages}{035007}.
\newblock
\href{https://doi.org/10.1088/2399-6528/ac5e24}{doi:\nolinkurl{10.1088/2399-6528/ac5e24}}


\bibitem[Longuet-Higgins(1962)]%
        {longuethiggins1962}
\bibfield{author}{\bibinfo{person}{M.~S. Longuet-Higgins}.}
  \bibinfo{year}{1962}\natexlab{}.
\newblock \showarticletitle{The distribution of intervals between zeros of a
  stationary random function}.
\newblock \bibinfo{journal}{\emph{Philosophical Transactions of the Royal
  Society of London, Series A}} \bibinfo{volume}{254}, \bibinfo{number}{1047}
  (\bibinfo{year}{1962}), \bibinfo{pages}{557--599}.
\newblock
\href{https://doi.org/10.1098/rsta.1962.0006}{doi:\nolinkurl{10.1098/rsta.1962.0006}}


\bibitem[Majumdar et~al\mbox{.}(1996)]%
        {majumdar1996}
\bibfield{author}{\bibinfo{person}{Satya~N. Majumdar},
  \bibinfo{person}{Cl{\'e}ment Sire}, \bibinfo{person}{Alan~J. Bray}, {and}
  \bibinfo{person}{Stephen~J. Cornell}.} \bibinfo{year}{1996}\natexlab{}.
\newblock \showarticletitle{Nontrivial Exponent for Simple Diffusion}.
\newblock \bibinfo{journal}{\emph{Physical Review Letters}}
  \bibinfo{volume}{77} (\bibinfo{year}{1996}), \bibinfo{pages}{2867}.
\newblock
\href{https://doi.org/10.1103/PhysRevLett.77.2867}{doi:\nolinkurl{10.1103/PhysRevLett.77.2867}}


\bibitem[Massart(1990)]%
        {massart1990}
\bibfield{author}{\bibinfo{person}{Pascal Massart}.}
  \bibinfo{year}{1990}\natexlab{}.
\newblock \showarticletitle{The tight constant in the
  {Dvoretzky--Kiefer--Wolfowitz} inequality}.
\newblock \bibinfo{journal}{\emph{The Annals of Probability}}
  \bibinfo{volume}{18}, \bibinfo{number}{3} (\bibinfo{year}{1990}),
  \bibinfo{pages}{1269--1283}.
\newblock
\href{https://doi.org/10.1214/aop/1176990746}{doi:\nolinkurl{10.1214/aop/1176990746}}


\bibitem[McKean(1963)]%
        {mckean1963}
\bibfield{author}{\bibinfo{person}{H.~P. McKean, Jr.}}
  \bibinfo{year}{1963}\natexlab{}.
\newblock \showarticletitle{A winding problem for a resonator driven by a white
  noise}.
\newblock \bibinfo{journal}{\emph{Journal of Mathematics of Kyoto University}}
  \bibinfo{volume}{2} (\bibinfo{year}{1963}), \bibinfo{pages}{227--235}.
\newblock
\href{https://doi.org/10.1215/kjm/1250524936}{doi:\nolinkurl{10.1215/kjm/1250524936}}


\bibitem[Miller et~al\mbox{.}(2024)]%
        {miller2024}
\bibfield{author}{\bibinfo{person}{Bailey Miller}, \bibinfo{person}{Hanyu
  Chen}, \bibinfo{person}{Alice Lai}, {and} \bibinfo{person}{Ioannis
  Gkioulekas}.} \bibinfo{year}{2024}\natexlab{}.
\newblock \showarticletitle{Objects as Volumes: A Stochastic Geometry View of
  Opaque Solids}. In \bibinfo{booktitle}{\emph{Proceedings of the IEEE/CVF
  Conference on Computer Vision and Pattern Recognition (CVPR)}}.
  \bibinfo{pages}{87--97}.
\newblock


\bibitem[Mischaikow and Wanner(2007)]%
        {mischaikow2007}
\bibfield{author}{\bibinfo{person}{Konstantin Mischaikow} {and}
  \bibinfo{person}{Thomas Wanner}.} \bibinfo{year}{2007}\natexlab{}.
\newblock \showarticletitle{Probabilistic validation of homology computations
  for nodal domains}.
\newblock \bibinfo{journal}{\emph{The Annals of Applied Probability}}
  \bibinfo{volume}{17}, \bibinfo{number}{3} (\bibinfo{year}{2007}),
  \bibinfo{pages}{980--1018}.
\newblock
\href{https://doi.org/10.1214/105051607000000050}{doi:\nolinkurl{10.1214/105051607000000050}}


\bibitem[Mischaikow and Wanner(2010)]%
        {mischaikow2010}
\bibfield{author}{\bibinfo{person}{Konstantin Mischaikow} {and}
  \bibinfo{person}{Thomas Wanner}.} \bibinfo{year}{2010}\natexlab{}.
\newblock \showarticletitle{Topology-guided sampling of nonhomogeneous random
  processes}.
\newblock \bibinfo{journal}{\emph{The Annals of Applied Probability}}
  \bibinfo{volume}{20}, \bibinfo{number}{3} (\bibinfo{year}{2010}),
  \bibinfo{pages}{1068--1097}.
\newblock
\href{https://doi.org/10.1214/09-AAP652}{doi:\nolinkurl{10.1214/09-AAP652}}


\bibitem[Misso et~al\mbox{.}(2022)]%
        {misso2022}
\bibfield{author}{\bibinfo{person}{Zackary Misso}, \bibinfo{person}{Benedikt
  Bitterli}, \bibinfo{person}{Iliyan Georgiev}, {and} \bibinfo{person}{Wojciech
  Jarosz}.} \bibinfo{year}{2022}\natexlab{}.
\newblock \showarticletitle{Unbiased and consistent rendering using biased
  estimators}.
\newblock \bibinfo{journal}{\emph{ACM Transactions on Graphics}}
  \bibinfo{volume}{41}, \bibinfo{number}{4}, Article \bibinfo{articleno}{48}
  (\bibinfo{year}{2022}), \bibinfo{numpages}{13}~pages.
\newblock
\href{https://doi.org/10.1145/3528223.3530160}{doi:\nolinkurl{10.1145/3528223.3530160}}


\bibitem[Murakami(2012)]%
        {murakami2012}
\bibfield{author}{\bibinfo{person}{Jun Murakami}.}
  \bibinfo{year}{2012}\natexlab{}.
\newblock \showarticletitle{Volume formulas for a spherical tetrahedron}.
\newblock \bibinfo{journal}{\emph{Proc. Amer. Math. Soc.}}
  \bibinfo{volume}{140} (\bibinfo{year}{2012}), \bibinfo{pages}{3289--3295}.
\newblock
\href{https://doi.org/10.1090/S0002-9939-2012-11182-7}{doi:\nolinkurl{10.1090/S0002-9939-2012-11182-7}}


\bibitem[Nov{\'a}k et~al\mbox{.}(2018)]%
        {novak2018volume}
\bibfield{author}{\bibinfo{person}{Jan Nov{\'a}k}, \bibinfo{person}{Iliyan
  Georgiev}, \bibinfo{person}{Johannes Hanika}, {and} \bibinfo{person}{Wojciech
  Jarosz}.} \bibinfo{year}{2018}\natexlab{}.
\newblock \showarticletitle{Monte Carlo Methods for Volumetric Light Transport
  Simulation}.
\newblock \bibinfo{journal}{\emph{Computer Graphics Forum}}
  \bibinfo{volume}{37}, \bibinfo{number}{2} (\bibinfo{year}{2018}),
  \bibinfo{pages}{551--576}.
\newblock
\href{https://doi.org/10.1111/cgf.13383}{doi:\nolinkurl{10.1111/cgf.13383}}


\bibitem[Nov{\'{a}}k et~al\mbox{.}(2014)]%
        {novak2014}
\bibfield{author}{\bibinfo{person}{Jan Nov{\'{a}}k}, \bibinfo{person}{Andrew
  Selle}, {and} \bibinfo{person}{Wojciech Jarosz}.}
  \bibinfo{year}{2014}\natexlab{}.
\newblock \showarticletitle{Residual ratio tracking for estimating attenuation
  in participating media}.
\newblock \bibinfo{journal}{\emph{ACM Transactions on Graphics}}
  \bibinfo{volume}{33}, \bibinfo{number}{6}, Article \bibinfo{articleno}{179}
  (\bibinfo{year}{2014}), \bibinfo{numpages}{11}~pages.
\newblock
\href{https://doi.org/10.1145/2661229.2661292}{doi:\nolinkurl{10.1145/2661229.2661292}}


\bibitem[Owen et~al\mbox{.}(2019)]%
        {owen2019}
\bibfield{author}{\bibinfo{person}{Art~B. Owen}, \bibinfo{person}{Yury
  Maximov}, {and} \bibinfo{person}{Michael Chertkov}.}
  \bibinfo{year}{2019}\natexlab{}.
\newblock \showarticletitle{Importance sampling the union of rare events with
  an application to power systems analysis}.
\newblock \bibinfo{journal}{\emph{Electronic Journal of Statistics}}
  \bibinfo{volume}{13}, \bibinfo{number}{1} (\bibinfo{year}{2019}),
  \bibinfo{pages}{231--254}.
\newblock
\href{https://doi.org/10.1214/18-EJS1527}{doi:\nolinkurl{10.1214/18-EJS1527}}


\bibitem[Pfaffelmoser et~al\mbox{.}(2011)]%
        {pfaffelmoser2011}
\bibfield{author}{\bibinfo{person}{Tobias Pfaffelmoser},
  \bibinfo{person}{Matthias Reitinger}, {and} \bibinfo{person}{Rüdiger
  Westermann}.} \bibinfo{year}{2011}\natexlab{}.
\newblock \showarticletitle{Visualizing the Positional and Geometrical
  Variability of Isosurfaces in Uncertain Scalar Fields}.
\newblock \bibinfo{journal}{\emph{Computer Graphics Forum}}
  \bibinfo{volume}{30}, \bibinfo{number}{3} (\bibinfo{year}{2011}),
  \bibinfo{pages}{951--960}.
\newblock
\href{https://doi.org/10.1111/j.1467-8659.2011.01944.x}{doi:\nolinkurl{10.1111/j.1467-8659.2011.01944.x}}


\bibitem[Pitt(1982)]%
        {pitt1982}
\bibfield{author}{\bibinfo{person}{Loren~D. Pitt}.}
  \bibinfo{year}{1982}\natexlab{}.
\newblock \showarticletitle{Positively Correlated Normal Variables are
  Associated}.
\newblock \bibinfo{journal}{\emph{The Annals of Probability}}
  \bibinfo{volume}{10}, \bibinfo{number}{2} (\bibinfo{year}{1982}),
  \bibinfo{pages}{496--499}.
\newblock
\href{https://doi.org/10.1214/aop/1176993872}{doi:\nolinkurl{10.1214/aop/1176993872}}


\bibitem[Plackett(1954)]%
        {plackett1954}
\bibfield{author}{\bibinfo{person}{R.~L. Plackett}.}
  \bibinfo{year}{1954}\natexlab{}.
\newblock \showarticletitle{A reduction formula for normal multivariate
  integrals}.
\newblock \bibinfo{journal}{\emph{Biometrika}} \bibinfo{volume}{41},
  \bibinfo{number}{3--4} (\bibinfo{year}{1954}), \bibinfo{pages}{351--360}.
\newblock
\href{https://doi.org/10.1093/biomet/41.3-4.351}{doi:\nolinkurl{10.1093/biomet/41.3-4.351}}


\bibitem[Poplavskyi and Schehr(2018)]%
        {poplavskyi2018}
\bibfield{author}{\bibinfo{person}{Mihail Poplavskyi} {and}
  \bibinfo{person}{Gr{\'e}gory Schehr}.} \bibinfo{year}{2018}\natexlab{}.
\newblock \showarticletitle{Exact Persistence Exponent for the $2d$-Diffusion
  Equation and Related {Kac} Polynomials}.
\newblock \bibinfo{journal}{\emph{Physical Review Letters}}
  \bibinfo{volume}{121}, \bibinfo{number}{15} (\bibinfo{year}{2018}),
  \bibinfo{pages}{150601}.
\newblock
\href{https://doi.org/10.1103/PhysRevLett.121.150601}{doi:\nolinkurl{10.1103/PhysRevLett.121.150601}}


\bibitem[Rasmussen and Williams(2006)]%
        {rasmussen2006}
\bibfield{author}{\bibinfo{person}{Carl~Edward Rasmussen} {and}
  \bibinfo{person}{Christopher K.~I. Williams}.}
  \bibinfo{year}{2006}\natexlab{}.
\newblock \bibinfo{booktitle}{\emph{Gaussian Processes for Machine Learning}}.
\newblock \bibinfo{publisher}{The MIT Press}, \bibinfo{address}{Cambridge, MA,
  USA}.
\newblock
\showISBNx{9780262182539}


\bibitem[Rhee and Glynn(2015)]%
        {rhee2015}
\bibfield{author}{\bibinfo{person}{Chang-Han Rhee} {and}
  \bibinfo{person}{Peter~W. Glynn}.} \bibinfo{year}{2015}\natexlab{}.
\newblock \showarticletitle{Unbiased Estimation with Square Root Convergence
  for {SDE} Models}.
\newblock \bibinfo{journal}{\emph{Operations Research}} \bibinfo{volume}{63},
  \bibinfo{number}{5} (\bibinfo{year}{2015}), \bibinfo{pages}{1026--1043}.
\newblock
\href{https://doi.org/10.1287/opre.2015.1404}{doi:\nolinkurl{10.1287/opre.2015.1404}}


\bibitem[Rice(1944)]%
        {rice1944}
\bibfield{author}{\bibinfo{person}{S.~O. Rice}.}
  \bibinfo{year}{1944}\natexlab{}.
\newblock \showarticletitle{Mathematical Analysis of Random Noise}.
\newblock \bibinfo{journal}{\emph{Bell System Technical Journal}}
  \bibinfo{volume}{23}, \bibinfo{number}{3} (\bibinfo{year}{1944}),
  \bibinfo{pages}{282--332}.
\newblock
\href{https://doi.org/10.1002/j.1538-7305.1944.tb00874.x}{doi:\nolinkurl{10.1002/j.1538-7305.1944.tb00874.x}}


\bibitem[Rubel(1989)]%
        {rubel1989}
\bibfield{author}{\bibinfo{person}{Lee~A. Rubel}.}
  \bibinfo{year}{1989}\natexlab{}.
\newblock \showarticletitle{A Survey of Transcendentally Transcendental
  Functions}.
\newblock \bibinfo{journal}{\emph{The American Mathematical Monthly}}
  \bibinfo{volume}{96}, \bibinfo{number}{9} (\bibinfo{year}{1989}),
  \bibinfo{pages}{777--788}.
\newblock
\href{https://doi.org/10.1080/00029890.1989.11972282}{doi:\nolinkurl{10.1080/00029890.1989.11972282}}


\bibitem[Sadeghi et~al\mbox{.}(2013)]%
        {sadeghi2013}
\bibfield{author}{\bibinfo{person}{Iman Sadeghi}, \bibinfo{person}{Oleg
  Bisker}, \bibinfo{person}{Joachim de Deken}, {and}
  \bibinfo{person}{Henrik~Wann Jensen}.} \bibinfo{year}{2013}\natexlab{}.
\newblock \showarticletitle{A Practical Microcylinder Appearance Model for
  Cloth Rendering}.
\newblock \bibinfo{journal}{\emph{ACM Transactions on Graphics}}
  \bibinfo{volume}{32}, \bibinfo{number}{2}, Article \bibinfo{articleno}{14}
  (\bibinfo{year}{2013}), \bibinfo{numpages}{12}~pages.
\newblock
\href{https://doi.org/10.1145/2451236.2451240}{doi:\nolinkurl{10.1145/2451236.2451240}}


\bibitem[Sell{\'{a}}n and Jacobson(2023)]%
        {sellan2023}
\bibfield{author}{\bibinfo{person}{Silvia Sell{\'{a}}n} {and}
  \bibinfo{person}{Alec Jacobson}.} \bibinfo{year}{2023}\natexlab{}.
\newblock \showarticletitle{Neural Stochastic {Poisson} Surface
  Reconstruction}. In \bibinfo{booktitle}{\emph{SIGGRAPH Asia 2023 Conference
  Papers}}. \bibinfo{publisher}{Association for Computing Machinery},
  \bibinfo{address}{New York, NY, USA}, \bibinfo{numpages}{9}~pages.
\newblock
\href{https://doi.org/10.1145/3610548.3618162}{doi:\nolinkurl{10.1145/3610548.3618162}}


\bibitem[Seyb et~al\mbox{.}(2024)]%
        {seyb2024}
\bibfield{author}{\bibinfo{person}{Dario Seyb}, \bibinfo{person}{Eugene d'Eon},
  \bibinfo{person}{Benedikt Bitterli}, {and} \bibinfo{person}{Wojciech
  Jarosz}.} \bibinfo{year}{2024}\natexlab{}.
\newblock \showarticletitle{From microfacets to participating media: A unified
  theory of light transport with stochastic geometry}.
\newblock \bibinfo{journal}{\emph{ACM Transactions on Graphics}}
  \bibinfo{volume}{43}, \bibinfo{number}{4}, Article \bibinfo{articleno}{112}
  (\bibinfo{year}{2024}), \bibinfo{numpages}{17}~pages.
\newblock
\href{https://doi.org/10.1145/3658121}{doi:\nolinkurl{10.1145/3658121}}


\bibitem[Shepp(1971)]%
        {shepp1971}
\bibfield{author}{\bibinfo{person}{L.~A. Shepp}.}
  \bibinfo{year}{1971}\natexlab{}.
\newblock \showarticletitle{First Passage Time for a Particular {Gaussian}
  Process}.
\newblock \bibinfo{journal}{\emph{The Annals of Mathematical Statistics}}
  \bibinfo{volume}{42}, \bibinfo{number}{3} (\bibinfo{year}{1971}),
  \bibinfo{pages}{946--951}.
\newblock
\href{https://doi.org/10.1214/aoms/1177693323}{doi:\nolinkurl{10.1214/aoms/1177693323}}


\bibitem[Sheppard(1899)]%
        {sheppard1899}
\bibfield{author}{\bibinfo{person}{W.~F. Sheppard}.}
  \bibinfo{year}{1899}\natexlab{}.
\newblock \showarticletitle{On the Application of the Theory of Error to Cases
  of Normal Distribution and Normal Correlation}.
\newblock \bibinfo{journal}{\emph{Philosophical Transactions of the Royal
  Society of London, Series A}}  \bibinfo{volume}{192} (\bibinfo{year}{1899}),
  \bibinfo{pages}{101--167}.
\newblock


\bibitem[Shi et~al\mbox{.}(2026)]%
        {shi2026}
\bibfield{author}{\bibinfo{person}{Song Shi}, \bibinfo{person}{Kehan Xu}, {and}
  \bibinfo{person}{Wojciech Jarosz}.} \bibinfo{year}{2026}\natexlab{}.
\newblock \showarticletitle{Conditional Product Next Event Estimation for
  {Gaussian} Process Implicit Surfaces}.
\newblock \bibinfo{journal}{\emph{Computer Graphics Forum}}
  \bibinfo{volume}{45}, \bibinfo{number}{4}, Article
  \bibinfo{articleno}{e70535} (\bibinfo{year}{2026}).
\newblock
\href{https://doi.org/10.1111/cgf.70535}{doi:\nolinkurl{10.1111/cgf.70535}}


\bibitem[Slepian(1962)]%
        {slepian1962}
\bibfield{author}{\bibinfo{person}{David Slepian}.}
  \bibinfo{year}{1962}\natexlab{}.
\newblock \showarticletitle{The One-Sided Barrier Problem for {Gaussian}
  Noise}.
\newblock \bibinfo{journal}{\emph{Bell System Technical Journal}}
  \bibinfo{volume}{41} (\bibinfo{year}{1962}), \bibinfo{pages}{463--501}.
\newblock
\href{https://doi.org/10.1002/j.1538-7305.1962.tb02419.x}{doi:\nolinkurl{10.1002/j.1538-7305.1962.tb02419.x}}


\bibitem[{The mathlib Community}(2020)]%
        {mathlib2020}
\bibfield{author}{\bibinfo{person}{{The mathlib Community}}.}
  \bibinfo{year}{2020}\natexlab{}.
\newblock \showarticletitle{The {Lean} Mathematical Library}. In
  \bibinfo{booktitle}{\emph{Proceedings of the 9th ACM SIGPLAN International
  Conference on Certified Programs and Proofs (CPP)}}.
  \bibinfo{pages}{367--381}.
\newblock
\href{https://doi.org/10.1145/3372885.3373824}{doi:\nolinkurl{10.1145/3372885.3373824}}


\bibitem[Williams and Fitzgibbon(2006)]%
        {williams2006}
\bibfield{author}{\bibinfo{person}{Oliver Williams} {and}
  \bibinfo{person}{Andrew Fitzgibbon}.} \bibinfo{year}{2006}\natexlab{}.
\newblock \showarticletitle{{Gaussian} Process Implicit Surfaces}. In
  \bibinfo{booktitle}{\emph{Gaussian Processes in Practice}}.
\newblock
\urldef\tempurl%
\url{https://www.microsoft.com/en-us/research/publication/gaussian-process-implicit-surfaces/}
\showURL{%
\tempurl}


\bibitem[Xu et~al\mbox{.}(2025)]%
        {xu2025}
\bibfield{author}{\bibinfo{person}{Kehan Xu}, \bibinfo{person}{Benedikt
  Bitterli}, \bibinfo{person}{Eugene d'Eon}, {and} \bibinfo{person}{Wojciech
  Jarosz}.} \bibinfo{year}{2025}\natexlab{}.
\newblock \showarticletitle{Practical {Gaussian} Process Implicit Surfaces with
  Sparse Convolutions}.
\newblock \bibinfo{journal}{\emph{ACM Transactions on Graphics}}
  \bibinfo{volume}{44}, \bibinfo{number}{6}, Article \bibinfo{articleno}{188}
  (\bibinfo{year}{2025}), \bibinfo{numpages}{18}~pages.
\newblock
\href{https://doi.org/10.1145/3763329}{doi:\nolinkurl{10.1145/3763329}}


\bibitem[Zhou et~al\mbox{.}(2026)]%
        {zhou2026}
\bibfield{author}{\bibinfo{person}{Zhiqian Zhou}, \bibinfo{person}{Dario Seyb},
  {and} \bibinfo{person}{Shuang Zhao}.} \bibinfo{year}{2026}\natexlab{}.
\newblock \showarticletitle{Adaptive Ray Marching for Rendering {Gaussian}
  Process Implicit Surfaces}. In \bibinfo{booktitle}{\emph{SIGGRAPH 2026
  Conference Papers}}. \bibinfo{publisher}{Association for Computing
  Machinery}, \bibinfo{address}{New York, NY, USA},
  \bibinfo{numpages}{9}~pages.
\newblock
\href{https://doi.org/10.1145/3799902.3811101}{doi:\nolinkurl{10.1145/3799902.3811101}}


\end{thebibliography}

\appendix
\renewcommand{\dbltopfraction}{0.85}
\setcounter{dbltopnumber}{3}
\setcounter{topnumber}{3}
\renewcommand{\topfraction}{0.85}
\renewcommand{\textfraction}{0.1}
\renewcommand{\dblfloatpagefraction}{0.7}
\renewcommand{\floatpagefraction}{0.7}
\FloatBarrier
\section*{Overview of the appendices}
The appendices follow the questions that our method raises. The first is whether sampling is needed at all: \cref{sec:supp-no-closed-form} explains why even a stationary GPIS has no known formula for transmittance, and \cref{app:persistence} states what we can prove about it. The next three complete the method. \Cref{app:proof} derives the estimator of \cref{sec:sampling} step by step, \cref{app:general} states which Gaussian processes it covers, and \cref{app:surface} treats rays that leave a surface. The remaining appendices document the experiments: \cref{sec:supp-images,sec:supp-prior-models} describe the measurements and compare with prior transmittance models, and \cref{sec:supp-models,sec:supp-twisted,sec:supp-dragon} specify the fields of the rendered scenes.

\section{Which formulas can express transmittance?}
\label{sec:supp-no-closed-form}
\begin{figure*}[t]
 \centering\includegraphics[width=\textwidth]{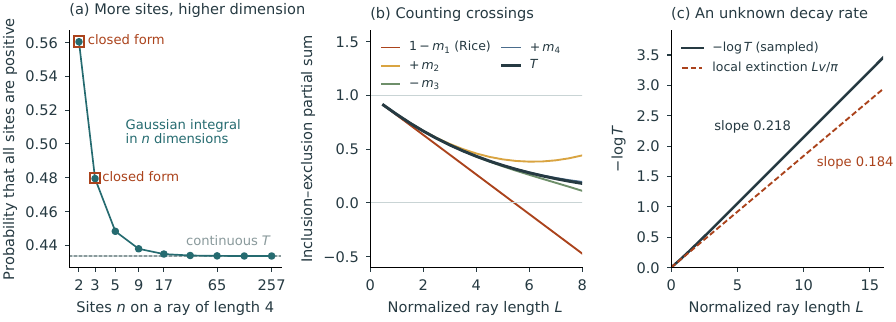}
 \caption{We show three ways in which transmittance on a stationary \matern{}~$5/2$ ray resists a closed form, using $2^{22}$ sampled paths on a grid of step $1/64$. (a)~Testing positivity at $n$ sites given positive entry takes an $n$-dimensional Gaussian integral. It has a closed form for two and three sites (squares), and it approaches continuous transmittance (shaded 99\% band) only as $n$ grows. (b)~Rice's formula gives the expected crossing count $m_1$ in closed form, but inclusion--exclusion for no crossing involves higher moments $m_k$. The partial sums alternate around $T$, and longer rays need more terms. (c)~On long rays, $T$ decays exponentially at a rate we bound in \cref{app:exponent}. Local extinction predicts the rate $v/\pi$ and decays too slowly.}
 \Description{Three plots. Left: the probability that all sites are positive given positive entry falls from 0.56 with two sites to the continuous value 0.434 with 257 sites. Middle: partial sums of the inclusion-exclusion series alternate around the transmittance curve; the first, one minus the expected crossing count, becomes negative. Right: minus log transmittance grows linearly with slope 0.218, steeper than the local-extinction line of slope 0.184.}
 \label{fig:supp-no-closed-form}
\end{figure*}

In classical volume rendering, a homogeneous medium needs no sampling: its transmittance is $e^{-\sigma_t L}$ with extinction coefficient $\sigma_t$, and Monte Carlo enters only when the medium varies along the ray \citep{novak2018volume}. A stationary GPIS is the counterpart of a homogeneous medium, since its statistics are the same at every point. It is therefore natural to ask why we sample even there, and whether a formula could take the place of our estimators. The exponential law holds because classical scatterers are independent. A GPIS is correlated along the ray: a ray that has stayed clear carries information about the field ahead. Keeping the exponential, with the rate of crossing into the solid as extinction \citep{cui2026}, is therefore only an approximation (\cref{fig:supp-no-closed-form}c). This appendix explains why we do not expect an exact formula.

On a centered ray with positive entry variance, transmittance is the probability that a Gaussian process stays positive on an interval given positive entry,
\[
 T(L)=\Prob\bigl[X(t)>0\ \text{for all}\ t\in[0,L]\bigm| X(0)>0\bigr].
\]
Probabilists call this a \emph{persistence probability}. It has been studied since the work of \citet{rice1944} and \citet{slepian1962}, yet closed forms are known only for a few special processes \citep{bray2013persistence}, and we know of none for the \matern{}~$5/2$ kernel used here.

For some smooth kernels, we can rule out a broad class of expressions. A function is called differentially algebraic if it satisfies a polynomial differential equation $P(L,T,T',\dots,T^{(n)})=0$ with $P\ne0$. Elementary functions, the error function, and Bessel and generalized hypergeometric functions with fixed parameters are all differentially algebraic, and so is every expression built from them by arithmetic, composition and antiderivatives \citep{rubel1989}. We prove that $T$ is not differentially algebraic on any interval $(0,r)$ for the squared-exponential kernel $e^{-h^2/2}$, or for the kernels $\cosh(h/2)^{-\alpha}$ with positive rational $\alpha\ne1$, which include diffusion in log time for every positive integer dimension $d\ne2$ ($\alpha=d/2$). The proof is machine-checked in Lean~4 \citep{demoura2021,mathlib2020} and its source accompanies this article. Transmittance for these kernels therefore has no expression of this kind valid on any $(0,r)$ (\cref{app:nonda} sketches the proof).

For the \matern{}~$5/2$ kernel used throughout this paper, we prove a weaker statement, also in Lean. Neither $T$ nor its derivative agrees near any positive length with a regular elementary expression built from arithmetic, exponentials, logarithms and algebraic roots, and $T$ satisfies no linear differential equation with polynomial coefficients and no first-order polynomial one (\cref{app:matern-elem}). Whether it satisfies a higher-order nonlinear equation is open.

This section gives four views of why the problem is hard. Each view also shows which parts of it \emph{do} have closed forms, and these parts are exactly the ingredients of our estimators. \Cref{fig:supp-no-closed-form} illustrates the views on a stationary \matern{}~$5/2$ ray.

\paragraph{Finitely many sites: counting disagreeing pairs.}
Two sites with correlation $\rho$ differ in sign with probability $\arccos(\rho)/\pi$, a result that goes back to \citet{sheppard1899}. This gives every two-site sign probability by symmetry. The difficulty is that transmittance is not a pairwise question. Let $D$ count the pairs of sites whose signs disagree. If $k$ of $n$ signs are positive, then $D=k(n-k)$. With three sites, every pattern that is not constant has exactly two disagreeing pairs, so $\Prob[\text{all agree}]=1-\E D/2$, which is how \cref{eq:base} obtains $U_0$. With four sites, however, one deviating sign gives three disagreeing pairs, while a two-two split gives four. The expected count $\E D$ then mixes these patterns, and recovering the probability that all four signs agree requires the probability of a two-two split, which depends jointly on all four sites.

Geometry tells the same story. For nonsingular covariance, whitening turns the positive orthant of $n$ correlated Gaussian values into a cone bounded by $n$ hyperplanes through the origin, and the orthant probability is the fraction of the unit sphere inside it. Conditioning on positive entry doubles this fraction. For two sites the region is a circular arc and for three it is a spherical triangle, whose area follows from its angles (\cref{fig:conditional-triple}). For four sites it is a spherical tetrahedron in the three-sphere, and we know of no elementary formula for its volume. Known formulas use dilogarithms of multivalued expressions and a careful choice of branches \citep{murakami2012}. Reduction formulas lower the dimension of these integrals \citep{plackett1954,childs1967}, but orthant probabilities in more than three dimensions are, in general, computed numerically \citep{genz2009}. On our \matern{} ray each site adds a dimension, and grid clearance tends to continuous transmittance as the mesh shrinks (\cref{fig:supp-no-closed-form}a). On a ray of length $4$, the grid clearance falls from $0.561$ with two sites and $0.480$ with three, both matching their closed forms within sampling error, to $0.4337$ with 257 sites, inside the continuous reference band $[0.4332,0.4341]$. No fixed uniform grid determines transmittance in general. With $n$ cells, raising the frequency of the slower harmonic process of \cref{app:harmonic-grid} by $2\pi n/L$ preserves every grid value but reduces transmittance from $1/2$ to zero.

\paragraph{Counting crossings: only the mean is easy.}
As the grid gets finer, sign changes between neighbors recover the simple crossings. By sign symmetry and continuity $T=\Prob[N=0]$. On a centered stationary ray as in \cref{sec:background}, Rice's formula gives the mean $m_1=\E N=Lv/\pi$ in closed form \citep{rice1944,azais2009}. By inclusion--exclusion, the probability of no zero is the alternating sum of factorial moments divided by the corresponding factorials,
\[
 \Prob[N=0]=\sum_{k\ge0}(-1)^k m_k,\qquad m_k=\E\binom{N}{k},
\]
when the series converges \citep{longuethiggins1962,lindgren2019}. Each $m_k$ with $k\ge2$ is a $k$-fold integral over crossing positions of an expectation that involves the values and slopes at all $k$ positions, and in general it must be evaluated numerically \citep{azais2009,lindgren2019}. Truncating the series gives alternating upper and lower bounds (\cref{fig:supp-no-closed-form}b). The first lower bound, $1-Lv/\pi$, is useful only on short rays and on our \matern{} ray becomes negative beyond $L=\pi\sqrt3\approx5.44$. At $L=4$, four terms bring the partial sum within $0.001$ of $T=0.434$, but at $L=8$ they still give $0.195$ against $T=0.181$. Longer rays thus need ever more moments, each a higher-dimensional integral. Our estimator uses only the closed-form part of this picture. Rice's formula sums the bounds of all cells (\cref{sec:sampling}), and a single sampled cell accounts for the rest.

\paragraph{Markov processes: the dimension of the state.}
Most exact persistence results come from processes that are Markov, where staying positive becomes a first-passage problem for a diffusion \citep{bray2013persistence}. For the exponential covariance $e^{-|s-t|}$, the Ornstein--Uhlenbeck process can be written as $X(t)=e^{-t}W(e^{2t})$ with $W$ a Brownian motion. It has no zero on $[0,L]$ exactly when $W$ has no zero in $[1,e^{2L}]$, and the arcsine law for Brownian zeros gives $T(L)=(2/\pi)\arcsin e^{-L}$ \citep{bray2013persistence}. Its paths, however, are rough. Every zero of such a path is a limit of other zeros, so the expected crossing count is infinite, and our sampler excludes this kernel (\cref{sec:limitations}). Some smooth processes admit a Markov representation after derivatives join the state. The \matern{}~$5/2$ process is Markov in $(X,X',X'')$, driven by white noise in its highest derivative \citep{hartikainen2010}, so its first passage is a boundary-value problem in three dimensions with noise in only one of them. Even for integrated Brownian motion, whose state is only $(X,X')$, the exact solution of \citet{mckean1963} is intricate. For processes whose third or higher derivative is white noise, no exact persistence exponents are known \citep[Sec.~3.3]{bray2013persistence}. Exact results for non-Markov processes are rare as well. The covariance $\max(1-|s-t|,0)$ has an exact solution \citep{slepian1962,shepp1971}, yet for $L=n$ it is itself an $n$-fold integral \citep{shepp1971}. The rank-two harmonic process of \cref{app:harmonic-grid} has an elementary formula. We expect transmittance to be piecewise differentially algebraic up to rank three under mild regularity assumptions (\cref{app:low-rank}), while at rank four it can already escape every polynomial differential equation.

\paragraph{Long rays: an unknown decay rate.}
For our stationary \matern{}~$5/2$ and squared-exponential rays, $T$ decays exponentially on long segments. Its rate, the persistence exponent, is known exactly for very few processes, and even good estimates of it were long available only for particular families \citep{feldheim2021}. The diffusion equation with random initial conditions is a classical example. In one dimension its exponent is known only approximately \citep{majumdar1996,bray2013persistence}, and in two dimensions the exact value $3/16$ (the secant rate $3/8$ in the time units of $1/\cosh t$) was found only recently \citep{poplavskyi2018,fitzgerald2022}. For the \matern{}~$5/2$ ray we measure $-\log T$ growing with slope $0.218$ on each of the intervals $[4,8]$, $[8,12]$ and $[12,16]$ (\cref{fig:supp-no-closed-form}c), inside the interval $[0.21,0.375]$ of \cref{app:exponent} (given the secant rate $3/8$). Local extinction \citep{cui2026} would predict $v/\pi\approx0.184$, below the lower bound $0.21$. It treats crossings as if they arrived independently at their mean rate, so it underestimates how quickly long rays become blocked, and at $L=16$ it predicts $0.053$ against the measured $0.032$. These bounds concern the long-ray decay rate. The proof for $T$ itself in \cref{app:matern-elem} is independent of them.

\paragraph{What does have a closed form.}
Across these views, the quantities with closed forms are the sign probabilities at three sites, the probability of each alternating triple, and the expected crossing count. Our forced-crossing estimator is built from exactly these. It uses the three-site probability as a control variate, Rice's formula to sum the bounds of all cells, and the triple probabilities to choose one cell. The prefix test for that cell accounts for the remaining dependence among sites.

\section{What we can prove about transmittance}
\label{app:persistence}
This appendix turns the picture of \cref{sec:supp-no-closed-form} into statements that we can prove. Our estimators do not rely on any result in it. The results instead explain why there is no shortcut to transmittance, and how accurate the deterministic approximations of \cref{sec:parity} and \cref{sec:supp-prior-models} can be. We state each result in plain terms, say what it means for rendering, and give the idea behind it. The proof sketches are in the separate supplemental proofs document (\path{anc/Supplemental-Proofs.pdf}), Sections~S1--S4. Results marked (Lean) are machine-checked in Lean~4 with Mathlib \citep{demoura2021,mathlib2020}; their sources accompany this article, and their audits list only the three standard axioms. Where a result of this appendix is not machine-checked, we say so. The mathematical statements about our estimators in the other sections (unbiasedness, variance, expected work and the launch laws) are machine-checked as well, in \path{anc/estimator-lean}; its README lists the theorem behind each statement, the remaining hypotheses and the exceptions. Throughout, $X$ is a centered, unit-variance stationary ray, $N$ counts its zeros on $[0,L]$, and $T(L)=\Prob[N=0]$ is transmittance from a positive start.

\subsection{No formula from the usual special functions}
\label{app:nonda}
Most functions that graphics code evaluates, such as $\exp$, the error function, and Bessel and hypergeometric functions, satisfy a polynomial differential equation $P(L,f,f',\dots,f^{(n)})=0$. So does every expression built from them by arithmetic, composition and integration \citep{rubel1989}. For the squared-exponential kernel $e^{-h^2/2}$, and for the kernels $\cosh(h/2)^{-\alpha}$ with rational $\alpha>0$, $\alpha\ne1$, which include diffusion from random initial conditions in every dimension except two, transmittance satisfies no such equation on any interval $(0,r)$ (Lean). No formula of this kind can therefore give $T$ even on short rays, where it matters most for rendering.

The idea is arithmetic. Each Taylor coefficient of $T$ at $L=0$ turns out to combine powers of $\pi$ with square roots of numbers fixed by the kernel. For these kernels, square roots of infinitely many different primes appear. A function that satisfies a differential equation, however, has all its Taylor coefficients in a field generated by finitely many numbers, and such a field contains square roots of only finitely many primes (Sec.~S1).

\subsection{No elementary formula for \matern{}~5/2}
\label{app:matern-elem}
For the \matern{}~$5/2$ kernel used throughout this paper, we prove a weaker result (Lean). Neither $T$ nor $T'$ equals an expression built from arithmetic, $\exp$, $\log$ and algebraic roots on any interval of lengths, with any regular choice of branches. In addition, $T$ satisfies no linear differential equation with polynomial coefficients, of any order, and no first-order polynomial equation $P(L,T,T')=0$. A formula involving the error function or a higher-order nonlinear equation is not excluded, and whether one exists remains open.

The proof splits transmittance by crossing count,
\[
 T=T_{\rm lo}+\tfrac12\E W+\tfrac12\E D-\E R_5,
\]
where $T_{\rm lo}$ is the parity bound of \cref{eq:parity}, $W$ counts pairs of crossings in the same direction, and the last two terms are corrections for odd counts and for rays with at least five zeros. The parity bound is elementary. The pair term has an explicit second derivative, and continued to complex lengths, it has a square-root branch point near $L\approx-2.81$ where the other terms stay smooth. An elementary formula for $T$ would turn this branch point into an elementary antiderivative of an explicit function. A classical theorem of Liouville, the same one that shows that $e^{-x^2}$ has no elementary antiderivative, rules this out (Sec.~S2). The difficulty thus comes from exactly the pairs of crossings that the parity bound misses.

\subsection{Low-rank rays}
\label{app:low-rank}
If a ray depends on only $d$ random coefficients, $X(t)=\mathbf v(t)\cdot\mathbf Z$, then transmittance is a solid angle: twice the fraction of the unit sphere whose directions $\mathbf u$ satisfy $\mathbf u\cdot\mathbf v(t)>0$ along the whole ray. That representation is machine-checked (Lean). The harmonic process of \cref{app:harmonic-grid} has rank two and an elementary formula. For $d\le3$ the region is bounded by a curve on the ordinary sphere, and we expect $T$ to be piecewise differentially algebraic under mild regularity assumptions, but we have no machine-checked proof of this. At $d=4$ no such statement can hold in general. We construct a continuous, nonstationary rank-four ray whose transmittance has derivative $-a^3\psi_1(1/2+a)/(4\pi)$ with $a=(1+(L-4)^2)^{-1/2}$ for $L>4$, where $\psi_1$ is the trigamma function, and which satisfies no polynomial differential equation on any open subset of $(4,\infty)$ (Lean). So even a few random coefficients suffice to escape every formula of this kind.

\subsection{How tight is the parity bound?}
\label{app:parity-order}
The parity bound $T_{\rm lo}=1-\E\lceil N/2\rceil$ differs from $T=1-\Prob[N>0]$ by
\begin{equation}
 R(L)=T-T_{\rm lo}=\E\bigl[\ind_{\{N>0\}}(\lceil N/2\rceil-1)\bigr]\ \ge0 .
 \label{eq:parity-remainder}
\end{equation}
The weight vanishes for $N\le2$, so only rays with three or more zeros contribute. Three zeros in a short window are rare, and how rare depends on how rough the field is. For the squared exponential $R(L)\sim\kappa L^6$ with $\kappa=1/(1080\sqrt3\pi^2)\approx5.42\times10^{-5}$. \matern{}~$5/2$ paths are only twice differentiable and rougher at small scales, so the error is larger, of exact order $L^{9/2}$ (Lean; proof sketch in Sec.~S3). The same argument sharpens the variance of forced crossing on short rays from the general $O(L^6)$ of \cref{eq:variance} to exact order $L^{15/2}$ for \matern{}~$5/2$ and $L^9$ for the squared exponential (Lean).

\subsection{The decay rate on long rays}
\label{app:exponent}
On long rays $T$ decays like $e^{-\theta L}$, where $\theta$ now denotes a rate and not the angle $\theta(h)$ of \cref{sec:visibility}. The rate exists and is positive for the \matern{}~$5/2$ ray, for the squared exponential and for the stationary process whose correlation is the hyperbolic secant $1/\cosh$ (Lean). Slepian's inequality \citep{slepian1962} says that a more strongly correlated field stays positive longer, so a kernel that lies above another, after rescaling, decays more slowly. The pointwise comparisons $r_{\rm Mat}(t)\le1/\cosh(0.56\,t)$, $1/\cosh t\le r_{\rm Mat}(t)$ and $e^{-t^2/2}\le1/\cosh t$ give, in normalized units,
\[
 0.56\,\theta_{\rm sech}\le\theta_{\rm Mat}\le\theta_{\rm sech}\le\theta_{\rm SE}\qquad\text{(Lean).}
\]
The secant process is the one case with a known rate, $\theta_{\rm sech}=3/8$ \citep{poplavskyi2018,fitzgerald2022}. We do not formalize that value; taking it as given,
\begin{align*}
 0.21&\le\theta_{\rm Mat}\le0.375, & \theta_{\rm SE}&\ge0.375 \qquad\text{(Lean, given $\theta_{\rm sech}=3/8$).}
\end{align*}

\paragraph{Consequences.} The \matern{} slope of $0.218$ measured over finite intervals (\cref{fig:supp-no-closed-form}c) lies inside the asymptotic bounds. Local extinction \citep{cui2026} decays at rate $v/\pi$, which is about $0.1838$ for \matern{}~$5/2$ and $1/\pi\approx0.3183$ for the squared exponential. Both lie below the lower bounds, so for sufficiently long rays local extinction overestimates transmittance by factors exceeding $e^{0.026L}$ and $e^{0.056L}$, respectively.

\subsection{An unbiased pair estimator for squared-exponential rays}
\label{app:se-pair}
The squared-exponential kernel lacks the finite Markov state that keeps our prefix test cheap (\cref{sec:limitations}), but its realization as a random power series admits a different unbiased estimator. Counting pairs of crossings in the same direction gives
\[
 T(L)=T_{\rm lo}(L)+\int_0^L(L-d)K(d)\,{\rm d}d-D(L),
\]
where the pair intensity $K$ has a closed form and $D(L)$ corrects for pairs with an earlier zero, which needs at least four zeros and is $O(L^{10})$. Sampling the pair separation and estimating $D$ from a finite random prefix of the power series gives an estimator that is unbiased at every length, with variance $O(L^{20})$ on short rays (Lean, Sec.~S4). Omitting $D$ instead gives a deterministic upper bound within $6.59\times10^{-8}\,L^{10}$ of $T$ for $L\le1$ (Lean), up to quadrature error.

\section{From the first missed crossing to an estimator}
\label{app:proof}
This section fills in the steps of \cref{sec:sampling}. We first show why no estimator can rely on three sites alone, then derive the assignment of each missed crossing to one cell, describe how we draw the field conditional on that cell, and finally show how a finer starting grid bounds the variance on long segments.

\paragraph{What can three sites determine?}\label{app:harmonic-grid}
Let $X_\omega(t)=A\cos(\omega t)+B\sin(\omega t)$ for independent standard normals $A,B$. This smooth stationary process has covariance $\cos(\omega(s-t))$. Writing $X_\omega=R\cos(\omega t-\phi)$, positive entry leaves $\phi$ uniform on $(-\pi/2,\pi/2)$. Its first zero is $(\phi+\pi/2)/\omega$, so $T_\omega(L)=\max(1-\omega L/\pi,0)$.

\begin{figure}[t]
 \centering\includegraphics[width=\columnwidth]{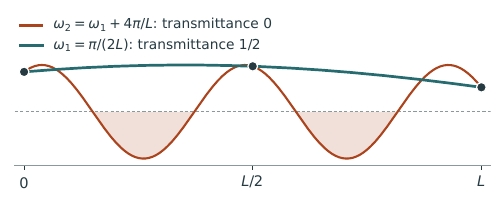}
 \caption{Three sites cannot determine transmittance. With the same coefficients $A,B$, the harmonic processes at frequencies $\omega_1$ and $\omega_2$ take identical values at $0$, $L/2$ and $L$ (dots), so any estimate that uses only these sites treats them alike. Yet the first clears the segment with probability $1/2$, while the second turns twice inside it and every realization with positive entry crosses. An unbiased estimator must therefore look between the sites.}
 \Description{Two cosine curves pass through the same three points; the slow one stays positive, the fast one dips below zero twice.}
 \label{fig:supp-three-sites}
\end{figure}

Take $\omega_1=\pi/(2L)$ and $\omega_2=\omega_1+4\pi/L$. With the same $A,B$ the two processes agree at $0,L/2,L$, where their phases differ by whole turns. Yet their continuous transmittances are $1/2$ and zero, respectively (\cref{fig:supp-three-sites}).

\paragraph{Assigning a missed crossing.}
A simple crossing missed by the starting grid leaves an open negative interval that bisection eventually samples. At the first negative midpoint both parents are positive. Writing $A_i$ for positive signs at all preceding sites, which \cref{sec:sampling} calls the prefix and which include the starting grid, $H_i$ for $+,-,+$ on the parent triple and $p$ for the probability of positive entry, the partition gives the difference between three-site and continuous clearance, both conditional on positive entry,
\begin{equation}
 p(U_0-T)=\sum_i \Pr(A_i\cap H_i).
 \label{eq:app-assign}
\end{equation}
The partition uses only signs and applies for any ray mean.

\begin{figure}[t]
 \centering\includegraphics[width=\columnwidth]{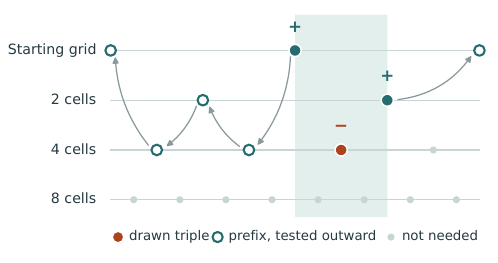}
 \caption{We show which sites a forced sample must test. Sites are ordered by level and from left to right within a level. Here the selected cell is the third of four (shaded), with its alternating triple (filled). It owns a missed crossing only if every earlier site, its prefix, is positive: the starting grid, the coarser midpoints and the earlier midpoints of its own level (open circles). We draw these by walking outward from the triple (arrows) and stop at the first negative site. Later sites (grey) never need to be drawn.}
 \Description{Rows of sites for the starting grid and three refinement levels; one cell is shaded, its three sites are colored, and arrows walk from it to the open prefix sites on both sides.}
 \label{fig:supp-prefix-order}
\end{figure}

\paragraph{Drawing the alternating triple.}
Once a cell of width $h$ has been chosen, its three values must have alternating signs. To sample them in bounded expected time, put $r_1=r(h/2)$, $r_2=r(h)$, $e^2=(1+r_2)/2-r_1^2$ and $o^2=(1-r_2)/2$. With independent standard normals $M,E,O$, set $X(m)=-M$ and $X(a),X(b)=-r_1 M+eE\mp oO$. For the Mat\'ern $5/2$ kernel, $e,o>0$ and $r_1\ge0$. Alternating signs require $M>0$ and $eE>r_1M+o|O|$.

In the $(M,|O|)$ plane, let $\phi\in[0,\pi/2]$ be the azimuth from the $M$ axis. Set $g=(r_1\cos\phi+o\sin\phi)/e$. The direction cosine along the $E$ axis must exceed $z_0=g/\sqrt{1+g^2}$. On the unit sphere the density of allowed directions in $\phi$ is proportional to $f=1-z_0$. Propose $\phi$ with density proportional to $(g+c)^{-2}$, $c=\cos\phi+\sin\phi$. An explicit draw for uniform $u\in(0,1)$ is
\[
 \tan\phi=\frac{e+r_1}{e+o}\frac{u}{1-u}.
\]
Accept with probability $f(g+c)^2/3$. Indeed, $f=[\sqrt{1+g^2}(\sqrt{1+g^2}+g)]^{-1}$ and $1+g^2\le(g+c)^2\le(1+g^2)(1+c^2)$. Since $c\le\sqrt2$, the acceptance probability is between $1/6$ and one at every width. Draw the axial cosine uniformly on $(z_0,1)$, restore the equiprobable sign of $O$, and multiply the direction by an independent $\chi_3$ radius. This gives the Gaussian triple conditional on $H_i$.

\paragraph{Drawing the earlier sites.}
The stationary Mat\'ern $5/2$ ray solves $(\partial_t+1)^3X=(4/\sqrt3)\dot W$ for white noise $\dot W$~\citep{hartikainen2010}. In coordinates $(X,(\partial_t+1)X,(\partial_t+1)^2X)$, the transition over $h$ is $\exp(hJ)$ for a $3\times3$ Jordan block $J$ with diagonal $-1$ and superdiagonal $1$. Its innovation covariance is
\[
 (16/3)\int_0^h k(u)k(u)^{\mathsf T}\,du,\qquad
 k(u)=e^{-u}(u^2/2,u,1)^{\mathsf T}.
\]
After jointly conditioning the two parent endpoint states on the sampled triple by Gaussian projection, we propagate outward (\cref{fig:supp-prefix-order}), using the reverse transition on the left and the forward transition on the right. The first negative earlier site ends the test, which takes at most $O(n)$ steps on an $n$-cell level. Our analysis assumes exact arithmetic, whereas the renderer uses floating point and finite-width indices. We reuse transitions at equal spacings and evaluate $vu-\theta(u)$ by a series for small $u$ in double precision.

\paragraph{Starting from a finer grid.}
While the three-site estimator has small variance on short rays, \cref{fig:ray-variance} shows that binary visibility has lower variance beyond $L\approx12$. A finer starting grid moves this crossover to longer segments. On a centered stationary Mat\'ern $5/2$ ray, let $U_n$ denote clearance on $n$ dyadic cells given positive entry, and $d_n=U_n-T$. For $n>2$, estimate $U_n$ by conditioning the path on its midpoint, drawing the residual in $n$ Markov transitions and integrating the midpoint over the two tails that make all sites positive or all negative. By sign symmetry their total mass $Q_n$ has mean $U_n$. An independent forced draw from the remaining cells tests the prefix including this base, giving
\[
 Z_n=Q_n-B_n\ind_{A_I},\qquad
 \Var Z_n=\Var Q_n+d_n(B_n-d_n).
\]
Here $B_n=[Lv-n\arccos r(L/n)]/(2\pi)$ is the remaining correction weight, where $r$ is the correlation and $v=\sqrt{-r''(0)}$. At $L=13.94$ we compared the analytic two-cell base to a 16-cell base using 393,216 independent draws at each setting. Relative to binary variance, variance fell from $2.562$ to $0.358$, while time rose from $0.449$ to $1.543\,\mu$s per draw with transitions reused. The fraction of negative samples fell from $26.35\%$ to $6.19\%$.

\paragraph{Guaranteeing at most binary variance.}
We can choose $n$ from the ray length before drawing any samples. Average two independent $Q_n$ values and apply one independent forced correction. Write $V_b=T(1-T)$. Since $0\le Q_n\le1$ and $d_n\le B_n$, $\Var Q_n\le U_n(1-U_n)\le V_b+B_n$. The combined variance is therefore at most $(V_b+B_n)/2+B_n^2/4$. To bound $V_b$ from below, split the length into $m$ equal intervals with $T_{\rm lo}(L/m)>0$. Nonnegative Mat\'ern correlations imply positive association of the all-positive events on any finite grids \citep{pitt1982}. Passing to dense grids gives $T(L)/2\ge[T(L/m)/2]^m$. Thus $\ell=2^{1-m}T_{\rm lo}(L/m)^m\le T(L)$. The three-site upper bound gives $\ell(1-U_0)\le V_b$. Double $n$ until
\[
 B_n+B_n^2/2\le\ell(1-U_0).
\]
\begin{figure}[t]
 \centering\includegraphics[width=\columnwidth]{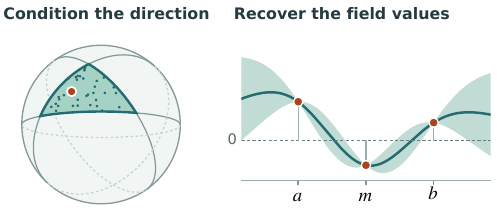}
 \caption{We draw the alternating triple of a cell without rejection from the field. Any direction inside the shaded spherical triangle has the desired signs, however rare they are. We scale the orange direction by an independent $\chi_3$ radius and apply a linear map to obtain the three field values (right), where the curve and band show the conditional mean and one standard deviation.}
 \Description{A highlighted direction in a spherical triangle maps to a positive left endpoint, negative midpoint, and positive right endpoint of a ray cell. The conditional uncertainty vanishes at the three marked sites.}
 \label{fig:conditional-triple}
\end{figure}
\begin{figure}[t]
 \centering\includegraphics[width=\columnwidth]{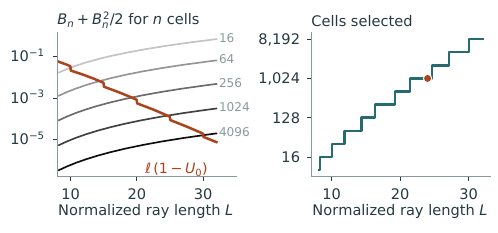}
 \caption{We show how the length-dependent rule chooses the starting grid on a stationary \matern{}~$5/2$ ray. Left: the variance term $B_n+B_n^2/2$ for several cell counts $n$ (grey) against the lower bound $\ell(1-U_0)$ on binary variance (orange), which steps where the number $m$ of subsegments changes. The rule doubles $n$ until its curve falls below the orange one. Right: the selected $n$, which is 1,024 at $L=24$ (dot). Below $L\approx8.2$ the parity bound is positive and the three-site start is used.}
 \Description{Left, decreasing orange staircase crossing a family of grey curves on a log scale; right, a staircase of selected cell counts growing with length.}
 \label{fig:supp-finer-grid}
\end{figure}

Since $B_n\to0$, the test terminates for every fixed $L>0$ in exact arithmetic. We use the three-site estimate when $T_{\rm lo}\ge0$ and otherwise take $m=\lceil L/5\rceil$ so the subsegment lower bound is positive. At $L=24$ this rule selects 1,024 cells (\cref{fig:supp-finer-grid}). Samples may still be negative and the work may exceed that of binary sampling.

\section{Which Gaussian processes are covered?}
\label{app:general}
\begin{figure*}[t]
 \centering\includegraphics[width=\textwidth]{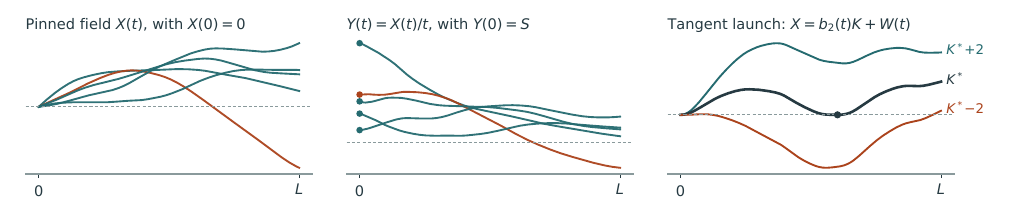}
 \caption{We show why rays leaving a surface need their own estimators. Left: \matern{}~$5/2$ paths pinned at a zero, $X(0)=0$, that leave outward; one (orange) returns below zero before $L$. Middle: dividing by $t$ keeps every sign for $t>0$ but starts the process at the launch slope $S$ instead of zero, so forced crossing applies to $Y$ with the slope sign as its entry sign. Right: at a tangent launch, $S=0$, the field is linear in the curvature $K$ given the residual $W$. Every $K$ above $K^*=\max(-W/b_2)$ clears the ray, so we integrate the Gaussian tail of $K$ above $K^*$ instead of testing a single draw.}
 \Description{Three panels: pinned paths starting at zero, the same paths divided by t starting at their slopes, and three curves for different curvatures, the middle one touching zero.}
 \label{fig:supp-surface-launch}
\end{figure*}
\Cref{sec:sampling} derives forced crossing for centered stationary \matern{}~$5/2$ rays. Here we state what the construction requires of other Gaussian processes. \Cref{eq:app-assign} also holds for varying means and covariances. We assume a field-independent ray with positive entry probability, continuous paths, almost surely simple interior zeros of finite expected count, and almost surely nonzero values at all grid sites.

\paragraph{Kernel regularity.}
The analytic three-site formula needs zero mean before entry conditioning and positive marginal variances, even for anisotropic or nonstationary fields. The $O(L^5)$ relative variance bound also needs the fourth-order stationary correlation expansion, satisfied by the squared-exponential kernel and Mat\'ern $\nu>2$ \citep[Sec.~4.2]{rasmussen2006}. Mat\'ern $1<\nu\le2$ gives finite expected crossing count but infinite fourth spectral moment. For $0<\nu\le1$, $(1-r(h))/h^2\to\infty$, so even the expected number $n\arccos r(L/n)/\pi$ of grid sign disagreements diverges.

\paragraph{Dense conditional sampling.}
For a centered field, let $b_j$ sum the cell masses $q_i=\Pr(H_i)$ on level $j$. Choose a level with probability $\pi_j>0$ wherever $b_j>0$, then sample cell $i$ proportionally to $q_i$ and test its prefix conditional on $H_i$. By \cref{eq:app-assign}, $U_0-b_j\ind_{A_i}/(p\pi_j)$ is unbiased and its correction has second moment at most $p^{-2}\sum_j b_j^2/\pi_j$. Under the stationary fourth-order expansion, $b_j=O(2^{-2j})$. If cell selection and conditioning cost $O(2^{\gamma j})$, taking $\pi_j\propto2^{-sj}$ gives finite variance and mean work for $0\le\gamma<s<4$. Dense Gaussian factorization permits $3<s<4$, with potentially unbounded weights.

\paragraph{A sampler for nonzero means.}
At a nonzero mean $\mu(t)$, the two alternating patterns can have different probabilities. We force $H_i$ directly and account for its mass with a density ratio. For covariance $k$ and nondegenerate entry, $p=\Phi(\mu(0)/\sqrt{k(0,0)})$ and $pU_0$ is the three-site orthant probability at these means.

For a cell $[a,b]$ of width $2h$ with midpoint $m$, let $C=X(m)$, $V=(C-X(a))/h$, and $K=(X(b)-2C+X(a))/h^2$. Assume uniformly bounded second moments of $(C,V,K)$, a uniform positive lower eigenvalue bound on the covariance of $(C,V)$ on sufficiently small cells, and nondegenerate triples on the finitely many remaining cells. Draw independent unit exponentials $u,w$ and set $C=-h^2u$, $X(a)=h^2w$. Draw $X(b)$ from its conditional Gaussian law truncated to positive values, then draw the earlier sites given the triple. If $X(b)$ is deterministic, use it when positive and return zero correction otherwise. The density ratio times the probability of satisfying the right endpoint is
\begin{equation}
 W=h^4e^{u+w}f_{C,X(a)}(-h^2u,h^2w)
             \Pr\big(X(b)>0\mid C,X(a)\big).
 \label{eq:app-noncentral}
\end{equation}
This proposal covers $H_i$ and $\E[W\ind_{A_i}]=\Pr(H_i\cap A_i)$.

\paragraph{Variance and cost.}
To bound the weight on a fine cell, regress $K$ on $(C,V)$ with conditional mean $\alpha+\beta C+\eta V$. Our assumptions bound the coefficients and conditional standard deviation uniformly, so $X(b)/h^2$ has bounded conditional standard deviation and mean
$\alpha-(2+h^2\beta+h\eta)u-(1+h\eta)w$.
For small $h$ and large $u+w$, its positive tail is at most $\exp[-c(u+w)^2]$ for some uniform $c>0$. Further, $\sup f_{C,X(a)}=O(h^{-1})$ by the Jacobian from $(C,V)$. Thus $W=O(h^3)$ uniformly on small cells. On each remaining cell the Gaussian density in \cref{eq:app-noncentral} ensures a finite second moment.

Choose level $j$ with probability $\pi_j\propto2^{-sj}$ and a uniform cell among its $n_j=O(2^j)$ parents. Return $U_0-n_jW\ind_{A_i}/(p\pi_j)$. The correction's second moment is finite for $s<4$ because $\sum_j2^{-4j}/\pi_j$ converges. With constant-cost scalar truncation, cubic dense conditioning gives finite expected work for $s>3$ \citep{rhee2015}. A fixed-dimensional Gaussian Markov residual permits $1<s<4$ under the same assumptions. Condition its states on the sampled triple, then add the known mean at each prefix site, at total cost $O(2^j)$. These bounds assume exact arithmetic and nondegenerate entry. A finite rational approximation to the squared-exponential spectrum would change the target \citep{hartikainen2010}.

\paragraph{A varying-mean test.}
To test this ratio against a known continuous answer, let $X(t)=D+A\cos g(t)+B\sin g(t)$ with $g(t)=t+0.45\sin t$ and independent $D\sim\mathcal N(1,0.5^2)$, $A\sim\mathcal N(0.4,1)$ and $B\sim\mathcal N(0,1)$. On $[0,2\pi]$ both the mean and the correlation vary. The phase spans one complete turn, so clearing the three sites requires $D>|A|$, whereas clearing the whole ray requires $D>\sqrt{A^2+B^2}$. Integrating the folded-normal and Rice radial densities, respectively, and dividing by $p=0.894751$ gives $U_0=0.672878$ and $T=0.424881$. Over $2^{21}$ weighted estimates from \cref{eq:app-noncentral} with $s=3.5$, the mean was $0.425100$ (95\% batch-$t$ interval $[0.424273,0.425927]$), in agreement with the continuous target. The variance on this rank-three example, however, was $0.373$ ($0.420$ in a second run), above the exact track-length variance $0.244$.

\paragraph{Integrating a field value for a noncentral ray.}
The field itself supplies a scalar we can integrate, even in a scene without a shared offset. At a pivot $c$ with $k(c,c)>0$, set $C=(X(c)-\mu(c))/\sqrt{k(c,c)}$, $a(t)=k(t,c)/\sqrt{k(c,c)}$ and $R=X-\mu-aC$. Gaussian conditioning makes the residual $R$ independent of the standard normal $C$. At each grid site, $\mu+R+aC>0$ imposes a lower bound on $C$ for $a>0$, an upper bound for $a<0$, and a direct sign test for $a=0$. Intersect these constraints, including the origin. Their Gaussian mass $P_j$ on grid $G_j$ has expectation $pU_{G_j}$. Here positive and negative signs need not be equally likely.

Draw $J\ge0$ independently of $R$ with mass $\pi_j$, then evaluate both grids on one residual drawn on $G_{J+1}$. The estimate $U_0-(P_J-P_{J+1})/(p\pi_J)$ has mean $T$. Replacing $U_0$ with $P_0/p$ on the same residual avoids an orthant integral at the base and preserves the mean by conditioning on $R$. Under the small-cell bounds above and a covariance continuous in each argument, the expected unconditional decrement is at most the sum of $O(n)$ triple masses of order $n^{-3}$. Since $0\le P_j-P_{j+1}\le1$, its second moment is also $O(n^{-2})$. With linear work per grid, $\pi_j\propto2^{-sj}$ gives finite variance and expected work for $1<s<2$. For a twice continuously differentiable threshold $-(\mu+R)/a$ with square-integrable curvature bound and $a$ bounded away from zero on the positive side, the interpolation proof for the stationary midpoint control gives $1<s<4$. These guarantees on a fixed segment leave efficiency free to vary with the mean, covariance, and probability of positive entry.

\section{Direct visibility at a surface vertex}
\label{app:surface}
This section supports \cref{sec:surface}. We first discuss which launch distribution a renderer implies, then prove finite variance and expected work for forced crossing, slope integration and curvature integration at a surface, and finally report the isolated-ray comparisons. At a known zero $X(0)=0$, exterior visibility requires $X(t)>0$ for $0<t\le L$. A zero-length segment is clear. For $L>0$ we must specify how the renderer selected the hit and which observations it retained \citep[Secs.~4.1 and 5.3]{seyb2024}.

\paragraph{Launch distribution.}
Let $S=X'(0)$ and $v^2=\Var S$ for a centered stationary isotropic field. Under \emph{Renewal}, pinning $X(0)=0$ leaves $S\sim\mathcal N(0,v^2)$. Conditioning on outward departure doubles exterior visibility, as does counting both departure signs for a two-sided sheet. Under \emph{Renewal+} with only the unit normal $\mathbf n$ retained, $S=v(\mathbf n\cdot\boldsymbol\omega)\chi_3$ at a prescribed zero. Retaining the sampled gradient, as the reference implementation of \citet{seyb2024} does, instead fixes $S$ at its projection onto $\boldsymbol\omega$ (see also the Renewal Half+ model of \citet{xu2025}, which retains the derivative along the incoming ray). A negative slope gives zero exterior visibility, while at tangency the curvature determines departure almost surely for the Mat\'ern ray.

Sampling a crossing changes these laws. A typical upcrossing weights the positive slopes by $S$, giving $S/v\sim\chi_2$ \citep[Sec.~4.3]{lindgren2019}. With a prescribed normal, selecting a non-grazing line crossing similarly weights the gradient by $|\nabla F\cdot\boldsymbol\omega_{\rm in}|$, giving radius $v\chi_4$. A \emph{first} crossing additionally requires a clear incoming segment \citep[Sec.~4.5, Eq.~20]{cui2026}. The location and normal alone generally cannot account for that observation.

\paragraph{Forced crossing at a prescribed zero.}
For a centered Mat\'ern $5/2$ ray of unit variance and inverse length one, write $r$ for its covariance, with $v^2=1/3$. Conditional on $X(0)=0$, the process $Y(t)=X(t)/t$ extends continuously to $Y(0)=S$ and preserves every interior sign. Its covariance for $s,t>0$ is $[r(t-s)-r(t)r(s)]/(st)$, with limits at zero. Applying \cref{eq:app-assign} to $Y$ with $p=1/2$ gives visibility conditioned on outward departure. Multiplication by $p$ gives exterior visibility.

To choose a level distribution for this nonstationary process, we bound the cell masses. A determinant expansion of the three-site covariance of $Y$ gives alternating-triple probability $q_i=O(h^2)$, uniformly over cells of width $h$ at fixed $L$.

Draw level $j$ with $\pi_j\propto2^{-sj}$, $1<s<2$, and choose uniformly among its $n=2^{j+1}$ cells. Condition the triple on signs $+,-,+$. If the prefix is clear, subtract $nq_i/(p\pi_j)$ from the analytic three-site probability. The correction has second moment bounded by $C\sum_j2^{-2j}/\pi_j$. Its conditional draw costs $O(2^j)$ Mat\'ern transitions, bridging back to the pinned value on the left and testing the launch slope as the entry sign. For the triple draw, split the spherical triangle by octant, choose a piece by solid angle, and sample its projected area with the spherical area Jacobian. Using the normalized sum of a subtriangle's vertices as the projection normal bounds distortion, since vertices in one octant have nonnegative mutual dot products. The chosen level distribution therefore gives both finite variance and finite expected work. The two samplers are not machine-checked; this section assumes exact conditional sampling.

\paragraph{Integrating the slope.}
Pinning the zero gives $\operatorname{Cov}(X(t),S)=-r'(t)$. With $a=-r'/v^2$ the residual $R=X-aS$ is independent of $S$ and, by isotropy, of the transverse gradient. Since $a(t)>0$ on $(0,L]$, visibility given $R$ is the slope tail above $\max(-R/a)$, including its limiting threshold at launch.

To bound the grid error in this maximum, write $a(t)=t b(t)$ with $b>0$, $b\in C^2[0,L]$, and let $M=\sup|R''|$ with $\E M^2<\infty$. Because $R(0)=R'(0)=0$, we have $R(t)=\int_0^t(t-z)R''(z)\,dz$ and $(R/t)'=t^{-2}\int_0^t zR''(z)\,dz$. Thus $|(R/t)'|\le M/2$ and $|(R/t)''|\le2M/t$. Under $t=L u^2$ the chain rule bounds the second derivative of $-R/a$ by $C_L M$, and its first derivative extends continuously to zero. Interpolating on $n$ uniform cells in $u$ therefore approximates the maximum to within $C_L M/n^2$.

Let $Q_j$ be the slope tail on $n=n_0 2^j$ cells. For a bounded slope density, $\E[(Q_j-Q_{j+1})^2]=O(2^{-4j})$. Draw $J$ independently with $\pi_j=(1-2^{-s})2^{-sj}$ and evaluate both nested grids on one residual. Return
\begin{equation}
 Q_0-(Q_J-Q_{J+1})/\pi_J .
 \label{eq:surface-debias}
\end{equation}
The grid tails decrease to continuous clearance since equality with the threshold has probability zero. Telescoping gives the continuous target, with finite second moment for $s<4$ and finite expected Markov work for $s>1$. We use $s=2.5$.

\begin{table}[t]
\caption{Visibility at length two depends on what the renderer retains. The direction cosine $c$ fixes the sign of the slope for a unit normal. A full gradient also fixes its magnitude, and tangency fixes it to zero. The means estimate exterior transmittance. The last column gives the variance of the 1,024-cell binary test divided by the variance of the endpoint-controlled direct estimator (95\% bootstrap intervals).}
\label{tab:surface}\centering\small
\begin{tabular}{@{}lrrl@{}}\toprule
Launch condition & Direct mean & Grid mean & Variance ratio \\\midrule
$c=0.6$, unit normal & 0.71991 & 0.71892 & $34.6$ [$33.8,35.4$] \\
$c=0$, tangent & 0.24603 & 0.24544 & $11.5$ [$11.1,11.9$] \\
$S=v/2$, full gradient & 0.59135 & 0.59215 & $9.60$ [$8.32,10.76$] \\\bottomrule
\end{tabular}
\end{table}
\paragraph{Integrating the curvature.}
If the gradient fixes $S\ge0$, regress also on $K=X''(0)$. Conditional on $X(0)=0$, $K$ has variance $8/9$ and is independent of the gradient. We obtain
\[
 X(t)=a(t)S+b_2(t)K+W(t),\qquad b_2(t)=t^2e^{-t}/2 ,
\]
where $W$ has zero initial value, slope, and curvature and can be sampled by propagating the state from zero. The threshold for $K$ is the maximum of $-W(t)/b_2(t)-2S(1+1/t)$, whose limit is $-\infty$ for $S>0$ and zero at tangency.

The Gaussian increments of $W''$ have variance $O(|t-t'|)$, so its $\alpha$-H\"older seminorm $M_\alpha$ has finite second moment for $\alpha<1/2$ by the Gaussian moment bound and continuity theorem. Since $W''(0)=0$, $|(W/t^2)^{(i)}|\le C M_\alpha t^{\alpha-i}$ for $i=0,1,2$. Set $t=L u^6$ and $1/3<\alpha<1/2$. Then $g(u)=-W(t)/b_2(t)$ has $g'(0)=0$ and Lipschitz derivative with constant $H\le C_L M_\alpha$.

At tangency we interpolate $g$ directly. For $S>0$ the threshold, up to a constant, is $g(u)-A u^{-6}$ with $A=2S/L$. At an interior maximum $u_*$, $6A u_*^{-7}=-g'(u_*)\le H u_*$. To its right the singular term's second derivative thus has magnitude at most $7H$, so Taylor's bound to the next grid site is at most $4H/n^2$. A maximum at $u=1$ is sampled exactly. The curvature density is bounded independently of $S$, so \cref{eq:surface-debias}, with $n_0$ a power of two, has finite variance and expected work for a fixed gradient, a sampled gradient radius with $\mathbf n\cdot\boldsymbol\omega>0$, and tangency.

These proofs require a regression coefficient of known sign on the segment. For a nonstationary ray, compute $a=\operatorname{Cov}(X,S\mid X(0)=0)/\Var(S\mid X(0)=0)$ and check the same positivity and regularity. The slope proof allows a deterministic residual mean that vanishes with its slope at launch and has bounded second derivative. For a Mat\'ern ray with trend $m$, the pinned curvature has mean $m''(0)+v^2m(0)$. The curvature proof allows a residual mean of class $C^{2,\alpha}$, $\alpha>1/3$, after subtracting the regressions through order two. For squared-exponential covariance $r(t)=e^{-t^2/2}$, the coefficients $a=t r(t)$ and $b_2=t^2 r(t)/2$ also meet the conditions. Dense Gaussian simulation takes finite mean work for $3<s<4$. Of these extensions, only the curvature proof with a trend at a fixed positive slope and the squared-exponential conditions are machine-checked. Rough fields without the launch derivative and general incoming clearance histories require separate treatment.

\paragraph{Fixed-launch comparisons.}
For the outward-conditioned law, we compared 524,288 forced samples per length with slope integration and a 128-cell sign sampler. At $L=1$ the variances for forcing, integrating the slope and an exact binary sample were $1.82\times10^{-5}$, $0.000890$ and approximately $0.1633$. By $L=6$ slope integration had $2.66$ times binary variance, while forcing had $0.01069$, an $18.7\times$ reduction. At $L=2$ the numerically evaluated bias bound for the 128-cell reference was $0.0000323$.

For \cref{tab:surface} we added $\E[P_{\rm end}]-P_{\rm end}$ on the same residual, where $P_{\rm end}$ enforces departure and tests only the endpoint. Its expectation is a normal probability at a positive fixed slope and a bivariate positive curvature/endpoint probability at tangency. For $S=vc\chi_d$, $c>0$, it is the Student CDF with $d$ degrees of freedom at $\sqrt d\,a(L)vc/\sigma$, where $\sigma^2=\Var[X(L)\mid X(0),S]$. Each query used 262,144 direct draws and 65,536 independent binary paths. To bound missed crossings in the sign reference, we subtract the expected grid sign disagreements from the Rice expected crossing count and divide by two, averaging over any unknown gradient radius. We used bivariate Gaussian sign probabilities conditional on the slope. The numerically evaluated absolute bias bounds were at most $1.81\times10^{-6}$ for the transverse cases and $0.000288$ at tangency.

\paragraph{Mat\'ern self-shadowing at a camera-selected hit.}
For the rendered heightfield, $F(x,y,z)=z-H(x,y)$ with $H=h+\sigma G$, where $h$ is a prescribed trend and $G$ a unit-variance isotropic Mat\'ern $5/2$ field in the horizontal plane. The vertical camera ray hits this graph once, so observing the height accounts for the entire incoming segment. The height and normal reveal $g=G(x,y)$ and both horizontal derivatives. Along a shadow ray in $+x$, the $y$ derivative is independent of all field values by isotropy. Write $d=\partial_x G(x,y)$ in units of inverse length scale one. At horizontal displacement $t$, signed height above the surface divided by $\sigma$ is
\[
 \frac{mt+h(x,y)-h(x+t,y)}{\sigma}
 +(1-r(t))g-a(t)d+b_2(t)K+W(t).
\]
Here $m$ is the rise per horizontal distance, $K$ is the negative residual curvature of $G$ after regression on $g$ (variance $8/9$), and $W$ is independent of $(g,d,K)$. The deterministic terms account for the observed height, slope and varying trend. At outward hits we integrate $K$ by \cref{eq:surface-debias}. Nonpositive incident cosines contribute no direct radiance.

A collimated emitter in the plane $x=0$ gives shadow lengths of about $0.6$ to $5.75$ with $m=0.32$ and $\sigma=0.78$. The mean is a tilted sinusoidal ridge with phase and amplitude varying across $y$. We start with uniform cells in physical distance and bisect each in $u=(t/L)^{1/6}$, preserving the $O(2^{-j})$ maximum spacing in $u$. Tuning and final seeds are independent.

The 128-cell binary comparator shares the camera hits and draws independent Mat\'ern innovations. We measure signed RGB including camera sampling and shading. The paired 95\% bootstrap intervals for binary relative to direct estimation are $[1.354,1.366]$ for variance and $[3.10,3.43]$ for variance times CPU cost. A 16-cell binary test has a smaller variance--time product ($0.816$ times ours) but passes $0.000309$ more mean radiance (paired standard error $0.0000785$). At 128 cells the mean difference, direct minus binary, was $-0.0000496$ with approximate 95\% half-width $0.000130$.

\begin{table}[t]
\caption{At comparable time, the midpoint control has $3.51\times$ the variance--time product of forced crossing on the knot (95\% interval $[3.10,4.03]$) and $3.42\times$ on the vessels ($[3.13,3.77]$). $V$ and RMSE cover 24 independent $448\times300$ frames. The last column normalizes $Vt$ by forced crossing within each scene. Timings include visibility and RGB assembly.}
\label{tab:main}
\centering
\begin{tabular}{lrrrr}
\toprule
Method & CPU (s) & $10^6 V$ & RMSE & $Vt$ ratio\\
\midrule
\multicolumn{5}{l}{\emph{Atelier} (knot shadow), 12,369 affected pixels}\\
Fixed march & 0.392 & 50.49 & 0.00776 & 123.2\\
Adaptive march & 0.366 & 32.18 & 0.00584 & 73.3\\
Midpoint control & 0.350 & 1.607 & 0.00139 & 3.51\\
Forced crossing & 0.348 & \textbf{0.461} & \textbf{0.00068} & 1.00\\
\midrule
\multicolumn{5}{l}{\emph{Filters} (vessels), 22,569 affected pixels}\\
Fixed march & 0.322 &151.38 & 0.01360 &161.9\\
Adaptive march & 0.356 &120.75 & 0.01112 &142.9\\
Midpoint control & 0.345 &2.991 & 0.00183 &3.42\\
Forced crossing & 0.352 &\textbf{0.856} & \textbf{0.00093} &1.00\\
\bottomrule
\end{tabular}
\end{table}
\begin{figure*}[t]
\centering\includegraphics[width=\textwidth]{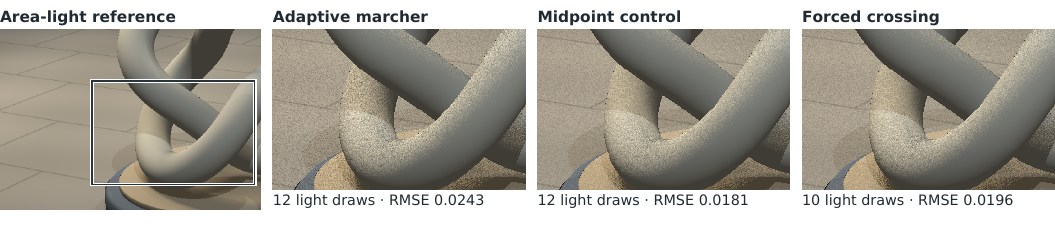}
\caption{Illuminating the knot with a rectangular source adds variation in the sampled light position. The reference detail locates three matching crops from the $1024\times688$ camera. The labels give full-image RMSE on the separate $128\times86$ benchmark. Each draw samples a new light position, so at comparable time the midpoint control's 12 draws per pixel give lower error than the 10 available to forced crossing.}
\Description{A lit knot with a penumbra and aligned crops under adaptive marching, midpoint control and forced crossing.}
\label{fig:supp-knot-area}
\end{figure*}
\paragraph{An exact first-hit check.}
For an independent binary comparator, we render a ribbed enamel surface that uses the graph $F(x,y,z)=z-H(x,y)$ with mean height $a(y)x+h_0(y)+A_0(y)\cos x+B_0(y)\sin x$ and random part $A(y)\cos x+B(y)\sin x+C(y)$. Along $y$, the three coefficients are independent centered processes with a squared-exponential covariance of length scale $5.5$ and standard deviations $0.54,0.54,1.35$. At the vertical camera's first hit, a phase rotation gives $H(x+s,y)-H(x,y)=as+U(\cos s-1)+V\sin s$. The normal fixes $V$ and the height fixes the sum of $U$ and the random offset, up to the known trend. The observed $y$ derivative adds no constraint, since the stationary coefficients' derivatives at that site are independent of their values. Testing the remaining coefficient gives an exact binary shadow, while integrating it gives the conditional shadow weight. Across 64 independent $384\times240$ frames per method, binary shadows have $2.06\times$ the full-image RGB variance of the integrated shadows, the same effect as in \cref{fig:surface-shadow}.

For a shadow ray rising at rate $m=0.23$, put $b=m-a>0$. At an outward hit $V<b$, visibility requires
\[
 U>\max_{0<s<2\pi}\frac{V\sin s-bs}{1-\cos s}.
\]
Later periods give smaller thresholds and the period endpoint is clear. The unique maximizer solves $s\cot(s/2)=1+V/b$, so we can integrate the conditional normal tail of $U$ exactly. For 200,000 sampled triples, comparing $U$ with this threshold gave the same binary decision as independently minimizing clearance along the ray. Over 64 one-sample frames with the same camera hits and shading, integration and binary sampling gave linear RGB variances $0.002802$ and $0.005762$, respectively.

\section{Measuring variance and missed crossings}
\label{sec:supp-images}
This section documents the measurements of \cref{sec:results}: the marching baselines, the matched-time protocol, the error bounds of each reference, and finally the unrounded values behind the main comparisons of \cref{sec:results}.
\paragraph{Marching baselines.}
The fixed loop of \citet{seyb2024} tests the origin and sites $u,u+h,\ldots<L$, with $u$ uniform on $[0,h)$. Our implementation of \citet[Alg.~1, Eq.~18]{zhou2026} begins at the origin and includes the far endpoint. For the unit-variance stationary field its step at $t$ is
\[
 \min\!\left\{L-t,\ \max\!\left(h,
 \frac{\sqrt3\,|X(t)|}{0.793135+\sqrt{-2\log\eta}}\right)\right\},
 \qquad \eta=10^{-3}.
\]
Both marchers draw exact Gaussian transitions and stop at the first detected hit. In the plumes the adaptive front-to-back traversal skips 19.2\% of occupied segments.

\paragraph{Matched-time comparisons.}
For the knot shadow and tinted vessels, the pilot minimizes predicted mean squared error within budget, selecting fixed step $0.5$, adaptive floor $1$ and eight cells for the midpoint control. At matched time the four methods in \cref{tab:main} use, in order, 50.51, 79.14, 75.14 and 46.96 samples per affected pixel on the knot, and 31.91, 42.74, 44.19 and 26.06 on the vessels. We allocate fractional sample counts by random permutation and randomize method order within replicates. For variance--time intervals we pair the 24 frames, use half each pair's mean squared difference to estimate variance, and resample pairs with their CPU times.

\paragraph{Sampling a rectangular light.}
For the area-light comparison in \cref{fig:supp-knot-area}, each light draw selects a point on the rectangle and traces a shadow ray through the clipped GPIS. Thus changing the light point changes both the direction and length of the segment.

\begin{figure*}[t]
 \centering\includegraphics[width=0.85\textwidth]{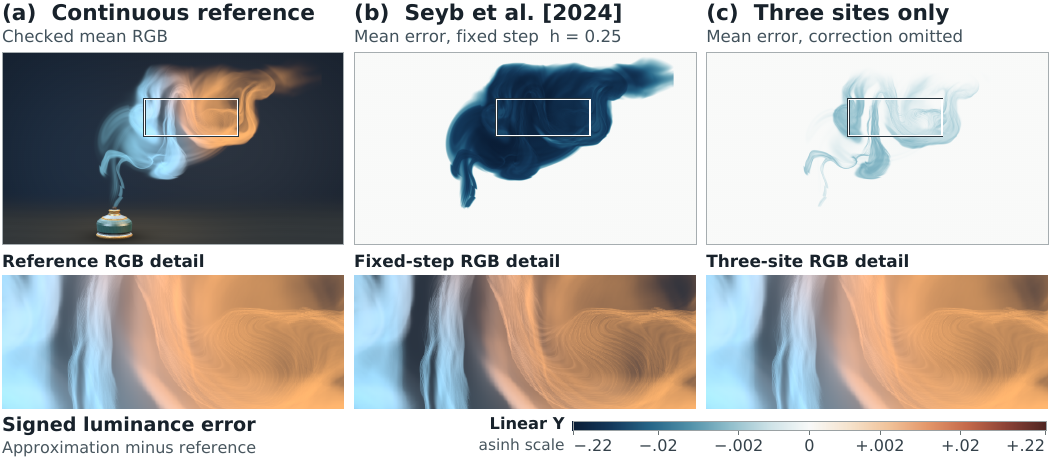}
 \caption{We show the bias of a fixed-step march, which lets the dark studio show through the plumes where it misses sheets. At step $0.25$, the released marcher of \citet{seyb2024} passes about 11 extra percentage points of background light on plume rays, and its full-frame RGB bias is about $100\times$ that of the three-site test. Almost all of this comes from the untested far endpoint: testing it as well leaves at most $0.171$ extra points (\cref{sec:supp-main-values}). Maps share one scale and crops one exposure; \cref{sec:supp-main-values} gives simultaneous confidence bounds.}
 \Description{The full reference locates the comparison in the plume. Signed luminance differences and aligned render details show where missed surfaces let the darker background through.}
 \label{fig:bias-counterflow}
\end{figure*}
\subsection{Uncertainty in the continuous reference}
\label{sec:supp-reference}
For the knot and vessels we draw $N=2^{24}$ independent stationary Mat\'ern paths with grid spacing $h=1/32$ out to length 8. Reflecting each initial Gaussian state by the sign at the origin ensures positive entry. The first negative site then gives one sample of the discrete free flight. Its empirical survival function $\widehat U_n$ has simultaneous 99\% error $\epsilon=\sqrt{\log(200)/(2N)}$ at all $L=nh$ \citep{massart1990}. With $r$ the normalized Mat\'ern $5/2$ correlation, the crossing-count bound gives
\[
 b_n=\frac{n}{2\pi}\,[h/\sqrt3-\arccos r(h)].
\]
The interval $[\widehat U_n-\epsilon-b_n,\widehat U_n+\epsilon]$ encloses continuous transmittance at every knot on that event. We intersect with $[0,1]$ and set $T(0)=1$.

\paragraph{Interpolation.}
Choosing a point uniformly in the positive phase samples excursions in proportion to their length. The remaining distance in such an excursion has a convex survival function $T$. Its curvature is bounded by twice the intensity of ordered zero pairs, which counts every pair that could delimit a positive excursion. Two-point Rice integration and Cauchy--Schwarz give
\[
 0\le T''(s)\le
 \frac{\operatorname{Var}[X'(0)\mid X(0)=X(s)=0]}
 {\pi\sqrt{1-r(s)^2}}
 \quad \text{a.e.}
\]
For $0<s\le1$, prediction by the secant bounds the numerator by $s^2/4$ since $\operatorname{Var}X''=1$. Integrating $-r'(s)\ge s/(3e)$ gives $\sqrt{1-r(s)^2}\ge s/\sqrt{6e}$. For $s\ge1$ the numerator is at most $1/3$ and $r(s)\le r(1)$. Hence $T''<0.322$. Convexity of $T$ is machine-checked; this curvature bound is not. At fractional position $u$ we interpolate the upper endpoints and subtract $0.322h^2u(1-u)/2$ from the interpolated lower endpoints. Propagating this band through each pixel's affine radiance response bounds full-image RMS reference error by $4.55\times10^{-5}$ on the knot and $6.78\times10^{-5}$ on the vessels.

\subsection{Reference and marcher bias for the plumes}
\label{sec:supp-prior-bias}
We estimate transmittance with $2^{17}$ independently seeded forced draws at each of 257 knots on $[0,2]$. The two-point samples are bounded, so Hoeffding intervals give simultaneous 99\% coverage at the knots. We interpolate as in \cref{sec:supp-reference}, then propagate the intervals from the studio to the camera. For a layer of color $E$, evaluating $E+t(c-E)$ at the four corners of the transmittance and incoming radiance intervals encloses the result channel by channel. The resulting RMS uncertainty is below $4.34\times10^{-6}$ at $320\times180$.

As an independent check, we generate $2^{19}$ ordinary paths with 1,024 Mat\'ern transitions on $[0,2]$ using a separate state update. We integrate the Gaussian value at the origin and use the known expected grid sign count as a control variate. Grid bias in transmittance is at most $7.8\times10^{-8}$ throughout this interval. Using 257 knots, the two reference images differ by $7.37\times10^{-7}$ RGB RMS. The ordinary-path reference has $3.29\times10^{-7}$ estimated RMS sampling error, with uncertainty evaluated over batches of whole paths since each path contributes at many lengths. At 1,025 knots the bound on interpolation and grid error is $5.55\times10^{-7}$ RMS, conditional on the estimated knot values.

\begin{figure}[t]
 \centering\includegraphics[width=\columnwidth]{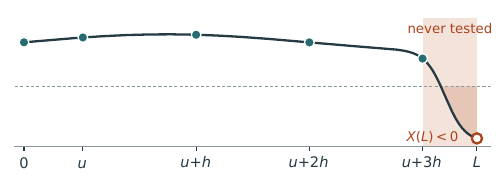}
 \caption{We sketch the terminal gap of the released fixed-step march \citep{seyb2024}. It tests the origin and the sites $u+kh<L$ for a random offset $u$, but never the endpoint. A sheet crossed in the last gap therefore goes unnoticed even though the field ends negative. With step $h=0.25$, most plume segments are shorter than one step, so this gap, rather than crossings missed between tested sites, causes most of the bias in \cref{fig:bias-counterflow}.}
 \Description{A smooth field curve with tested sites at regular steps; after the last tested site it drops below zero in a shaded, untested interval before the endpoint.}
 \label{fig:supp-terminal-gap}
\end{figure}

\paragraph{The terminal gap.}
For a fixed step $h$, let $s=u+kh$ be the last tested site. Conditional on the offset, the grid-clear probability through $s$ exceeds $T(s)$ by at most
\[
 [s/\sqrt3-\theta(u)-k\theta(h)]/(2\pi),
 \qquad \theta(d)=\arccos r(d).
\]
We use exact sign probabilities when at most three sites are tested. The last site has density $1/h$ on $[\max(0,L-h),L]$, with any remaining mass at the origin. Integrating over this law includes the untested terminal gap (\cref{fig:supp-terminal-gap}). For $h=0.25$ we use quadrature spacing $2^{-17}$. The sum of the changes in sign probabilities gives a Lipschitz bound $(\lfloor 2/h\rfloor+1)/(\pi\sqrt3)$ on $[0,2]$ between the offsets at which a site enters or leaves the ray, so we allow half a grid spacing times this bound and a $2\times10^{-8}$ numerical margin. On the half-unit ray the mean clearance is $0.931734$ versus $0.909091$ for the continuous ray. Including $L$ among the march sites reduces the excess to at most $0.000210$.

\begin{table*}[t]
\caption{Full-image linear RGB RMSE against the continuous reference on the stationary scenes. Only forced crossing is unbiased. The deterministic approximations, including the parity bound that our derivation yields as a byproduct, return the same image every frame, so their error is pure bias. Stochastic rows use comparable CPU time per frame within each scene: about $0.66$\,s on the plumes (\cref{tab:counterflow-cost}) and $0.35$\,s on the knot and vessels (\cref{tab:main}). Tables were built once at 65 lengths; their build costs ($0.1$ to $6$\,s) are not included. For the fixed-step march on the plumes we list its bias alone.}
\label{tab:supp-prior-scenes}
\centering\small
\begin{tabular}{@{}lcrrr@{}}
\toprule
Method & Unbiased & Plumes, $320\times180$ & Knot, $448\times300$ & Vessels, $448\times300$\\
\midrule
\multicolumn{5}{@{}l}{\emph{Deterministic approximations}}\\
Local extinction \citep{cui2026} & no & $4.0\times10^{-3}$ & $4.6\times10^{-3}$ & $5.3\times10^{-3}$\\
Joint sign, step $0.25$, table \citep{sellan2023} & no & $3.0\times10^{-4}$ & $1.2\times10^{-4}$ & $1.5\times10^{-4}$\\
First passage, table \citep{seyb2024} & no & $5.2\times10^{-5}$ & $1.3\times10^{-5}$ & $1.8\times10^{-5}$\\
Parity bound (\cref{sec:parity}) & no & $3.9\times10^{-5}$ & $3.8\times10^{-3}$ & $3.8\times10^{-3}$\\
\midrule
\multicolumn{5}{@{}l}{\emph{Stochastic estimators at comparable time}}\\
Fixed march \citep{seyb2024} & no & $5.8\times10^{-2}$ (bias) & $7.8\times10^{-3}$ & $1.4\times10^{-2}$\\
Adaptive march \citep{zhou2026} & no & $7.6\times10^{-2}$ & $5.8\times10^{-3}$ & $1.1\times10^{-2}$\\
Forced crossing (ours) & yes & $7.9\times10^{-5}$ & $6.8\times10^{-4}$ & $9.3\times10^{-4}$\\
\bottomrule
\end{tabular}
\end{table*}
\begin{figure*}[t]
 \centering\includegraphics[width=\textwidth]{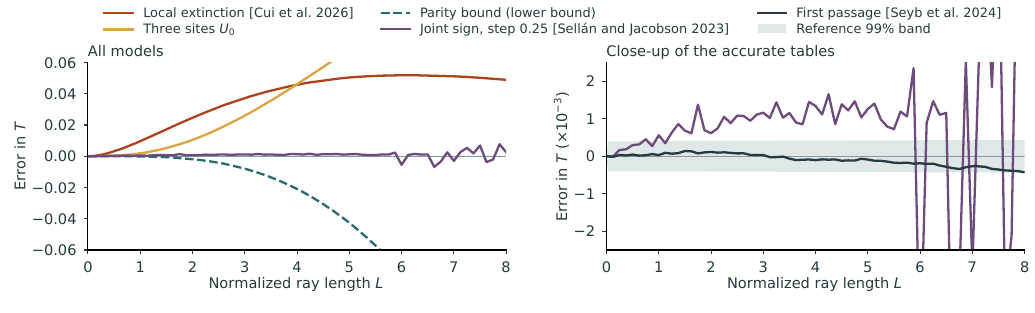}
 \caption{We show the error of each transmittance model on isolated stationary \matern{}~$5/2$ rays, relative to the midpoint of the continuous 99\% reference band of \cref{sec:supp-reference}. Local extinction overestimates transmittance by up to $0.052$, the three-site clearance $U_0$ overestimates it and the parity bound underestimates it on long segments. The close-up shows that joint-sign integration on a grid of step $0.25$ stays within $1.7\times10^{-3}$ up to $L\approx5.8$ and then becomes erratic as its integrator exhausts the evaluation budget, while first-passage integration stays within $4.3\times10^{-4}$.}
 \Description{Two plots of error against ray length. Left: local extinction and three-site curves rise above zero, the parity bound falls below, the joint-sign curve stays near zero. Right: a close-up where the joint-sign curve sits about one thousandth above zero and becomes erratic beyond length six, while the first-passage curve stays inside the reference band.}
 \label{fig:supp-prior-models}
\end{figure*}
\subsection{An unbiased midpoint control}
\label{sec:supp-midpoint}
The continuous comparator uses the same midpoint $m=L/2$ and residual $R(t)=X(t)-r(t-m)X(m)$ as the finite-grid control. For a stationary Mat\'ern $5/2$ ray the coefficient $r(t-m)$ is positive, so the residual gives a single threshold $M_j=\max_{t\in G_j}[-R(t)/r(t-m)]$. Let $Q_j=2\Phi(-M_j)$, where the factor two divides by the positive-entry probability before averaging over the unconditioned residual. Starting with the endpoints and midpoint, choose a refinement level with probability $\pi_j=(1-2^{-s})2^{-sj}$, $j\ge0$, and draw one residual on $G_{j+1}$. The estimate $U_0-(Q_j-Q_{j+1})/\pi_j$ has mean $T$ by monotone convergence and telescoping.

On a fixed segment $-R/r$ almost surely has a continuous second derivative whose supremum in absolute value, $H$, has finite second moment by Gaussian continuity and the positive minimum of $r$. Linear interpolation therefore bounds $M_{j+1}-M_j$ by $Hh_j^2/8$ at spacing $h_j$. Since $\Phi$ is Lipschitz, $\E[(Q_j-Q_{j+1})^2]=O(2^{-4j})$. Markov transitions cost $O(2^j)$ per level, giving finite variance and expected work for $1<s<4$. The plume comparison uses $s=2.5$ and 24 independent one-sample frames per method.

\subsection{Exact values for the comparisons}
\label{sec:supp-main-values}
\Cref{sec:results} rounds its measurements. We list here the unrounded values and the intervals that it omits.

\paragraph{Plume bias.} At step $0.25$, the fixed marcher of \citet{seyb2024} passes an extra $10.71$--$10.75$ percentage points of background light on plume rays. Its full-frame RGB bias is $0.05784$--$0.05797$ RMS, versus $0.000550$--$0.000559$ for three sites (simultaneous 99\% bounds). On a half-unit ray, testing the omitted far endpoint reduces the $0.022643$ transmittance bias to at most $0.000210$. Across the frame, $82\%$ of occupied segments are shorter than one step, and an endpoint-testing march at the same step passes at most $0.171$ extra percentage points, with full-frame RGB bias of at most $0.000816$ RMS. The two-site test at the endpoints alone gives $0.00188$--$0.00190$.

\paragraph{Plume cost.} Three-site clearance gives $0.000556$ RGB RMSE and one forced sample $0.0000795$. The full $1536\times864$ frames take $15.93$ CPU seconds with forced crossing and $2.57$ with adaptive marching. At matched time, the eight-cell midpoint control has $53.6\times$ the $Vt$ of forced crossing, and its randomly refined, unbiased variant $104\times$ (95\% interval $[96,112]$). The parity bound takes $0.0147$\,s per frame for $0.0000394$ RMSE; four forced samples give $0.0000394$ in $2.43$\,s and eight give $0.0000280$ in $4.84$\,s. The 65-knot table costs $0.006$\,s to build and $0.010$\,s per frame, with $0.00000497$ pooled RMSE across twelve tables.

\paragraph{Knot and vessels.} With one sample per affected pixel, adaptive marching has $118\times$ (knot) and $231\times$ (vessels) the variance of forced crossing over 32 frames. Under the area light, the matched-time RMSE is $0.01813$ for the midpoint control and $0.01960$ for forced crossing.

\paragraph{Equal crossing counts.} Both rays have $0.914425$ expected crossings, so local extinction predicts $\exp(-0.914425)=0.40075$. The 99\% intervals for continuous transmittance are $[0.4012,0.4047]$ and $[0.2242,0.2277]$. In the rendered comparison, joint-sign integration has $7.73\times$ the variance of forced crossing on 17 sites; the 17-site cutoff gives $0.00134$ RMSE versus $0.00147$ for continuous forced crossing at eleven samples, with $0.000150$ RMS bias; and 22 randomized midpoint samples have $5.31\times$ the $Vt$ of eleven forced samples (95\% interval $[5.12,5.65]$, 48 frames).

\paragraph{Dragon shadow.} In the forefoot crop, the binary march has $4.97\times$ the variance of the continuous estimator (24 frames). Over 40 one-sample $528\times162$ images, the $0.5$-step marcher has $3.86\times$ the variance (95\% interval $[3.82,3.90]$). At $264\times81$, its $Vt$ ratio is $1.79\times$, versus $0.635\times$ for integrating the offset on the same fixed grid and $0.972\times$ for a step-$1$ marcher. The $0.5$-step marcher passes an extra $0.000177$ of the direct light relative to a four-times-finer grid (99\% interval $[0.000140,0.000220]$). Glossy first-hit weighting raises full-image $Vt$ to $1.41\times$ that of ordinary first-hit sampling.

\paragraph{Surface rays.} A pinned, outward Mat\'ern ray of length one has $T\simeq 0.7945$. Slope integration reduces variance by $183\times$ and forced crossing on $Y=X/t$ by $8{,}960\times$; at length six, forced crossing retains an $18.7\times$ advantage. At length two, slope integration with an endpoint control reduces variance by $34.6\times$ relative to an independent fine-grid binary test for a retained normal with $\mathbf n\cdot\boldsymbol\omega=0.6$, and at tangency curvature integration gives an $11.5\times$ reduction. In the heightfield render, curvature integration gives mean RGB variance $0.00670$ versus $0.00911$ for a 128-cell sign test, with typical frame times of 22.5 and 54.9\,ms. A 16-cell test passes $0.00031$ more mean radiance.

\paragraph{Refinement and parallelism.} At $L=13.94$, a 16-cell (17-site) start reduces variance from $2.56$ to $0.36$ times binary variance and improves $Vt$ by $2.08\times$ (\cref{app:proof}). At normalized length $0.5$, the stationary prefix test averaged 3.1 state transitions per draw, while the longest walk in groups of 32 independent draws averaged 22.1.

\section{Comparison with prior transmittance models}
\label{sec:supp-prior-models}
\Cref{sec:results} compares forced crossing with the marchers of \citet{seyb2024} and \citet{zhou2026} on every scene, and with local extinction \citep{cui2026} and joint-sign integration \citep{sellan2023} on the mixed field. Here we apply the remaining combinations to the stationary scenes, where all prior models can be evaluated, and isolate their errors on single rays. \citet{xu2025} and \citet{shi2026} change how the field is represented and how light is sampled, rather than how visibility is estimated along a segment, so they do not appear as separate rows. We did not implement the stratified-impulse bounds of \citet{chen2026}, nor realization caching \citep{aguerre2026}, which shares one sparse-convolution realization among all paths of a sample on the GPU. Like the marchers, it tests visibility against a single realization, so each shadow ray returns zero or one.

\begin{figure*}[t]
 \centering\includegraphics[width=\textwidth]{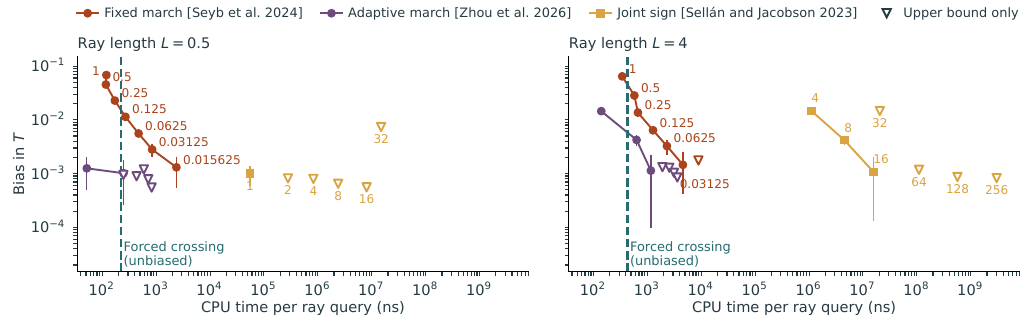}
 \caption{We show the bias of binary marchers and of joint-sign integration against CPU time per ray query on two isolated stationary \matern{}~$5/2$ rays. Labels give the fixed step of the fixed march, which the adaptive march uses as its step floor, and the number of grid cells for joint-sign integration, which uses the same steps. Each marcher point averages $2^{22}$ free flights, and each joint-sign point eight queries. Filled markers show biases resolved at 99\% confidence, including the reference band, and open triangles show upper bounds where the bias is below this resolution. The dashed line marks the time of one forced-crossing draw, whose bias is zero. All methods ran single-threaded on the same machine. Finer steps and grids lower the bias only at a proportional or greater cost.}
 \Description{Two log-log plots of bias against nanoseconds per ray. The fixed-march points fall along a line of slope minus one; adaptive-march points lie lower and turn into upper-bound triangles; a dashed vertical line marks forced crossing.}
 \label{fig:supp-bias-cost}
\end{figure*}

\paragraph{Models.}
Local extinction treats the GPIS as a participating medium whose extinction coefficient is the rate of crossing into solid at a point in free space \citep[Eqs.~18--19]{cui2026}. On a centered stationary \matern{}~$5/2$ ray this integrates to the expected crossing count, so the model predicts $\exp(-Lv/\pi)$ with $v=1/\sqrt3$. Any unbiased tracking estimator for this medium \citep{novak2018volume} converges to the same value, so its error is a property of the model rather than of the estimator. Joint-sign integration \citep[Sec.~5.1.1, Eq.~26]{sellan2023} evaluates the probability that all sites of a uniform grid are positive. We use the integrator they use, the Genz routine in \texttt{torch-mvnorm}, at its default budget and a grid step of $0.25$. First-passage integration in the style of \citet[Fig.~16]{seyb2024} integrates the first-downcrossing density computed by WAFO RIND2007. On stationary rays both the joint-sign and the first-passage probabilities depend only on length, so we tabulate them at 65 lengths and interpolate, as in \cref{sec:supp-reference}.

\paragraph{Single rays.}
\Cref{fig:supp-prior-models} isolates the model errors. Local extinction conditions only on the current sign. On the tested rays this underestimates the cumulative hazard of the first crossing and overestimates transmittance at every positive length we measured, by $0.046$ at $L=4$ where $T\approx0.434$. Joint-sign integration on a grid misses crossings between sites and therefore also overestimates transmittance, by about $10^{-3}$ at step $0.25$. At the default budget the integrator stopped before reaching its tolerance on every ray longer than $0.25$, and its run-to-run standard deviation, below $7\times10^{-4}$ with up to 23 cells, reached about $10^{-2}$ with 24 or more. First passage is the most accurate of the prior models but, like joint-sign integration, needs a numerical integral per distinct ray.

\paragraph{Bias against cost.}
\Cref{fig:supp-bias-cost} times both marchers, joint-sign integration and forced crossing on the same machine. The released fixed march misses sheets in its untested final step, so its bias is about proportional to the step: from $0.023$ at step $0.25$ on a ray of length $0.5$, each halving of the step halves the bias and nearly doubles the time per free flight. At the time of one forced draw, the fixed march still has a bias of about $0.02$ on this ray and $0.03$ to $0.06$ at length 4. The adaptive march tests the endpoint and is far less biased, with $1.5\times10^{-2}$ at its coarsest floor on the long ray, and below about $10^{-3}$ its bias is smaller than our 99\% resolution. Joint-sign integration trades bias for cost through its grid. At length 4, refining from 4 to 16 cells lowers its bias from $1.5\times10^{-2}$ to $1.1\times10^{-3}$ while the query time grows from $1.1$ to $16$\,ms, and a 256-cell query took $3.0$\,s. The integrator exhausted its default budget on every query with more than one cell, and even the two-site query on the short ray took $0.05$\,ms, about 200 forced draws. None of these methods becomes unbiased at finite cost, and both marchers still return a binary value per free flight, with variance $P(1-P)$ for their own clear probability $P$, which differs from $T$ by the bias.

\begin{figure*}[t]
 \centering\includegraphics[width=\textwidth]{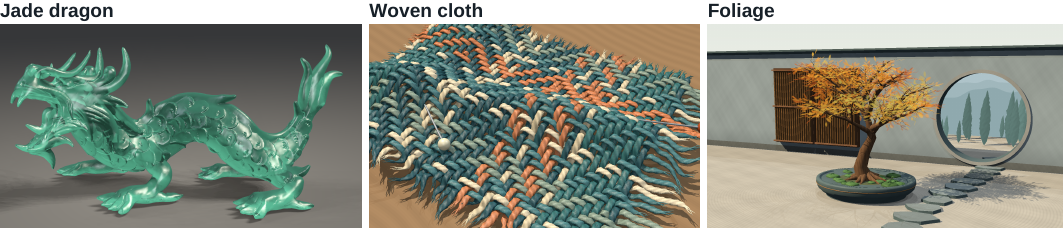}
 \caption{In these reference views, sheets attenuate the rear surface beneath the jade coating (left), tufts attenuate the view through the weave (middle), and leaflets color camera rays and shadow the path (right).}
 \Description{Three full views show a jade dragon, woven cloth, and an autumn tree casting a shadow across a garden path.}
 \label{fig:additional-materials}
\end{figure*}

\paragraph{Rendered scenes.}
\Cref{tab:supp-prior-scenes} collects all methods on the three stationary scenes. Local extinction has roughly the error of the parity bound on the knot and vessels, and a hundred times more on the short plume segments, where the parity bound is nearly exact. Both tables beat online forced crossing on the knot and vessels, as expected: a stationary transmittance curve depends only on length, so it can be computed once and reused (\cref{sec:limitations}). The joint-sign table retains its grid bias. Across twelve independent 65-knot tables, first-passage integration with WAFO RIND2007 took 3.56\,s to build a table, compared with 4.54\,s for forced crossing. Either table rendered a $448\times300$ knot shadow in 1.7\,ms, and their RGB RMS errors ($13.0\times10^{-6}$ and $12.4\times10^{-6}$, respectively) both lie within the reference uncertainty of \cref{sec:supp-reference}. On the plumes, one forced sample per pixel is more accurate than the joint-sign table and close to the first-passage table. Spatially varying fields break this reuse, since every ray then needs its own query (\cref{sec:supp-twisted}).

\section{Field coordinates for the material comparisons}
\label{sec:supp-models}
This section gives the fields behind the scenes of \cref{sec:results}. Let $G$ be a centered, unit-variance Mat\'ern $5/2$ field. In a clipped field $G(A\mathbf x)$, a world-space segment of length $s$ in direction $\boldsymbol\omega$ has field-space length $s\|A\boldsymbol\omega\|$. Although a ray can enter on either side of a sheet, sign symmetry equates the probability of missing every sheet with survival given positive entry. Transmittances multiply across independent fields.

Each of the 24 plume layers uses an independent $G_j(x,a_j(x,z)(y-y_j),z)$, with $y$ along the camera ray and $a_j$ constant in depth within the layer. For the knot shadow we clip $G(2.10\mathbf x)$ to an ellipsoid of radii $(2.05,1.70,1.22)$. The three tinted vessels instead contain independent fields $G_j(\beta_j\mathbf x)$ with $\beta_j=1.25,3.9,2.25$, respectively.

\begin{figure*}[t]
\centering\includegraphics[width=0.9\textwidth]{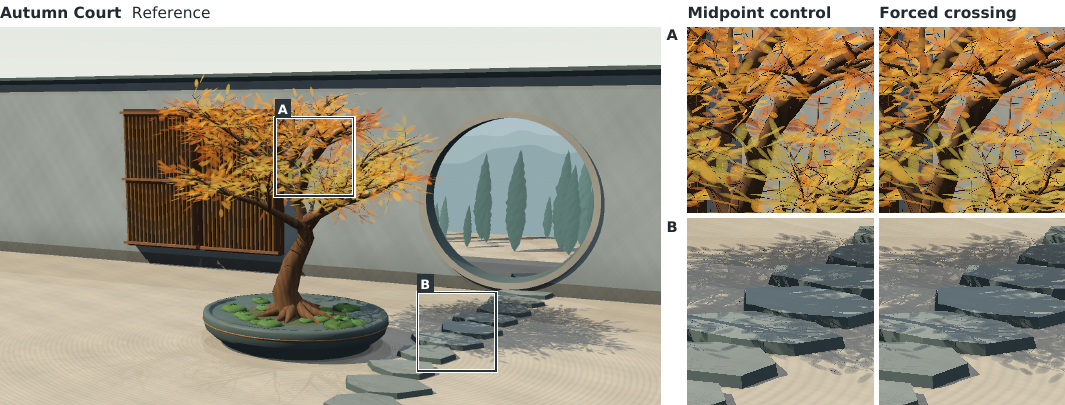}
\caption{In \emph{Autumn Court}, the same canopy colors camera rays through the crown (A) and attenuates sunlight on the garden path (B). Each leaflet contains the zero sheets of an independent Mat\'ern $5/2$ field scaled along its local axes. Beside the full reference are matching $200\times200$ native-pixel crops at one sample per pixel and the same exposure. Over 24 independent $1680\times960$ frames per method, the eight-cell midpoint control has $5.91\times$ the full-image RGB variance of forced crossing. Its stochastic queries and RGB assembly are cheaper, however, taking $0.28$ CPU seconds per frame versus $0.79$ for forcing.}
\Description{A tree with autumn foliage stands in a walled garden. The marked regions show sunlit leaves and a shadow across the stepping stones. Each pair of enlargements compares the midpoint control with forced crossing on the same region.}
\label{fig:supp-foliage}
\end{figure*}

The jade dragon encloses $G(0.070\mathbf x)$ inside its fixed surface. For the cloth, each of 3,898 independent tufts has a diagonal transform with entries $(16,5,27)$ or $(5,18,24)$ times a factor in $[0.87,1.15]$. The garden contains 3,352 independent leaflet fields, each scaled along its local axes. \Cref{fig:additional-materials} shows reference views of all three scenes, and \cref{fig:supp-foliage} shows the crown and cast shadow in detail.

\begin{table}[t]
\centering
\caption{One-sample full-image RGB variance $V$ for the eight-cell midpoint control and forced crossing. Each row uses the same camera and number of independent frames for both methods. The last column gives midpoint variance divided by forced variance.}
\label{tab:material-variance}
\begin{tabular}{@{}lrrrr@{}}
\toprule
Material & Frames & \multicolumn{2}{c}{$10^6 V$} & Ratio\\
\cmidrule(lr){3-4}
 & & Midpoint & Forced & \\
\midrule
Cloth & 12 & 0.514 & 0.0163 & $31.5\times$ \\
Foliage & 24 & 57.8 & 9.79 & $5.91\times$ \\
Jade & 20 & 2.51 & 0.148 & $17.0\times$ \\
\bottomrule
\end{tabular}
\end{table}

\Cref{tab:material-variance} compares variance at one sample per pixel. At matched time on jade, twelve samples of a four-cell midpoint control took 1.79 core seconds, versus 1.73 seconds for one forced sample. Excluding 16.1\,s of shared setup and shading, the midpoint control had $1.29$ times the variance--time product of forcing.

\section{The mixed field with equal crossing counts}
\label{sec:supp-twisted}
\begin{figure*}[t]
 \centering\includegraphics[width=\textwidth]{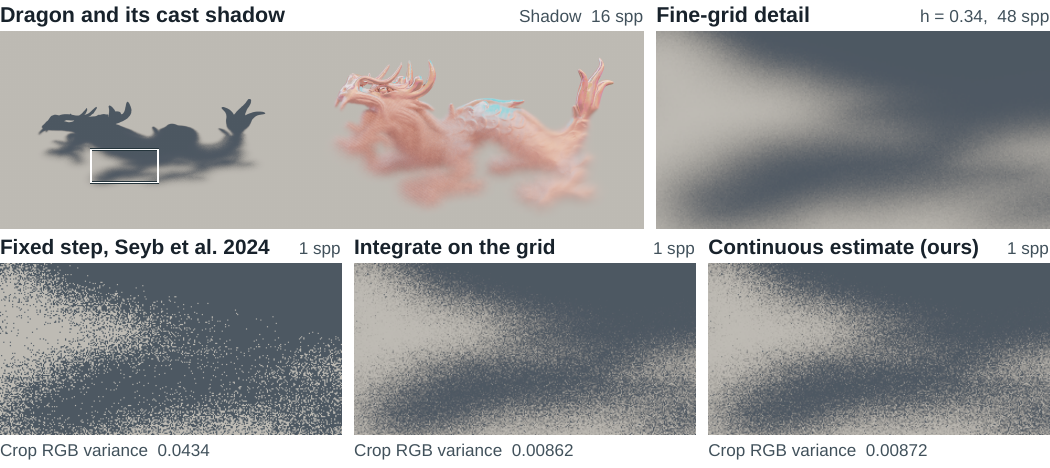}
 \caption{We perturb the Asian Dragon scan with a spatially varying field, whose larger displacements near the feet soften the shadow on the matte screen. The continuous shadow estimator integrates the shared Gaussian offset and removes grid bias by random refinement (\cref{sec:conditional}), not by forced crossing. In the forefoot crop, a binary march \citep{seyb2024} has $5.0\times$ the variance of this estimator (24 frames). Random refinement raises the per-sample variance of the fixed-grid offset estimate by only $1.2\%$, so their crops look alike; what it removes is the grid bias of \cref{fig:supp-dragon-bias}. The $2976\times910$ overview combines a 128-sample finite-grid glossy portrait with a 16-sample continuous shadow; the receiver is independent of the dragon, and the portrait and visible shadow occupy disjoint image regions.}
 \Description{A shiny dragon and its displaced shadow appear side by side. Aligned details of the shadow edge compare the mean with raw, one-sample estimates.}
 \label{fig:supp-spatial-dragon}
\end{figure*}
This section specifies the mixed field of \cref{sec:hetero}, which gives every shadow ray the same length and expected crossing count, and describes how we sample it and measure its references.

\paragraph{Constructing the field.} Use an orthonormal frame $(u,v,z)$ with $z$ along the directional source. The active support is an elliptical cylinder of transverse radii $2.25,1.7$ and axial depth $\pi$. Camera rays miss the cylinder. For a shadow ray from the knot to the directional light, set $t=z-z_{\rm entry}$ and let
\begin{align*}
 b&=0.14\sin(1.3v),\qquad \psi=0.9u+0.7v,\\
 \phi&=1.7u+0.6v+0.3\sin(1.2v),\qquad y=t+\phi,\\
 \alpha(t)&=s(u,v)\{\sin y+b\sin(3y+\psi)\}.
\end{align*}
Take two independent centered, unit-variance, isotropic Mat\'ern $5/2$ fields with covariance
$r(\beta\|\mathbf{x}-\mathbf{x}'\|)$ at inverse length scale $\beta=0.68$. Weighting the two fields by $(\cos\alpha,\sin\alpha)$ gives the ray covariance $r(\beta|t-t'|)\cos(\alpha(t)-\alpha(t'))$. Write $v_0^2=\beta^2/3$ and $a_0=1.25$. Choose the unique positive $s$ solving
\begin{multline*}
 \int_0^\pi\sqrt{v_0^2+s^2 [\cos y+3b\cos(3y+\psi)]^2}\,dy\\
 =\int_0^\pi \sqrt{v_0^2+a_0^2\cos^2 y}\,dy=:\Lambda.
\end{multline*}
The left side increases strictly from $\pi v_0$ to infinity, independently of the starting phase since its integrand is $\pi$-periodic. We use 160-point Gauss--Legendre quadrature and seven Newton updates from $s=a_0$. Each active ray therefore has physical length $\pi$ and the same expected zero count $\Lambda/\pi=0.914425$, up to quadrature and solver precision.

\paragraph{Continuous target on two rays.}
At $v=0$ the third harmonic vanishes and $s=a_0$. Of $2^{20}$ independent paths per phase on 65 uniform sites, the fractions with constant sign were $0.402992$ at phase zero and $0.225996$ at phase $\pi/2$. The two rays have the same expected count, but on the first, crossings more often come in pairs, so they are concentrated in fewer realizations. A two-sided Hoeffding bound with a union bound gives simultaneous 99\% half-width $\sqrt{\log(400)/(2\cdot2^{20})}$. Subtracting the bound on missed crossings ($<7.02\times10^{-5}$ for either ray) from each lower limit gives the continuous intervals in \cref{tab:equal-crossings}.

\paragraph{Finite-grid comparison.}
On each of 1,403 shadow rays we compare forced crossing on 17 sites with twice the joint Gaussian CDF at zero, following \citet[Eq.~26]{sellan2023}. The Genz backend in \texttt{torch-mvnorm} uses ray order and reaches its 17,000-evaluation budget at $10^{-6}$ absolute and relative tolerances. The reported variance ratio compares five CDF frames with eight forced frames at about 26\,s each. For the grid reference we integrate the origin value and use 16 scrambled Sobol nets of 8,192 points for the residual (estimated RMS sampling error $3.58\times10^{-5}$).

\paragraph{Sampling the continuous mixed field.}
The two fields remain Markov in their six latent state variables. Given the selected cell's alternating triple, we condition those states on the three observed field values, then propagate outward to test the prefix. This six-state sampler is not machine-checked; the mixed-field statements assume exact conditional sampling. The centered local sign formula still gives each triple probability $q_i$.

Let $B=(\E N-\E D_{G_0})/(4p)$ be the total correction weight and $C$ the sum of $q_i/p$ over the 14 cells on the first three levels. Select each of these cells with probability $q_i/(pB)$. With the remaining probability $(B-C)/B$, draw $j\ge0$ with mass $(3/4)4^{-j}$ and a uniform parent among $16\cdot2^j$ cells. If the prefix passes, subtract $q_i/(p w_i)$, where $w_i$ is the unconditional cell selection probability (\cref{eq:app-assign}). Since these weights vary by cell, the bound $\Var Z\le B^2/4$ of \cref{eq:variance}, which assumes selection in proportion to $q_i$, no longer applies. On this compact family the second derivative has uniformly bounded second moment and the value and slope are nondegenerate, so $q_i=O(h^3)$ by \cref{app:general}. The tail weights are therefore bounded and the linear prefix walk has finite mean work.

For the randomized midpoint comparison, correlations can change sign. Each site then supplies an upper or lower bound on the shared midpoint value. We intersect the bounds separately for all-positive and all-negative signs and add their Gaussian masses. Averaging over the residual gives two-sided clearance, equal by sign symmetry to transmittance given positive entry. On a level with $n$ cells the nested-grid decrement lies in $[0,1]$ and has mean $O(n^{-2})$ by the triple bound. Its second moment is thus $O(n^{-2})$ as well. With linear work per level, a continuation probability in $(1/4,1/2)$ gives finite variance and expected work. The pilot selected $0.26$ for independent measurement draws.

\paragraph{Measuring the price of grid truncation.}
Restricting the proposal to the 14 coarse cells gives the 17-site target $U_{16}$. Conversely, sampling from the tail alone and using the corresponding conditional selection probabilities estimates $U_{16}-T$. We multiply tail estimates from two independent frames before averaging over pixels and channels with squared direct-light weights. The resulting RMS bias is $0.00015046$ (paired-image bootstrap 95\% interval $[0.00014932,0.00015176]$). An independent upper bound, $0.00020389$, follows by weighting the per-ray crossing bound $(\Lambda-\sum_j\arccos K_{j,j+1})/(2\pi)$ by direct light, with $K_{j,j+1}$ the adjacent-site correlation.

\section{Reflections and shadows from the same dragon}
\label{sec:supp-dragon}
This section specifies the perturbed dragon of \cref{sec:results}: its field and glossy first hits, and then its shadow rays.
\subsection{The dragon field and glossy first hits}
\label{sec:supp-glossy}
\begin{figure*}[t]
 \centering\includegraphics[width=\textwidth]{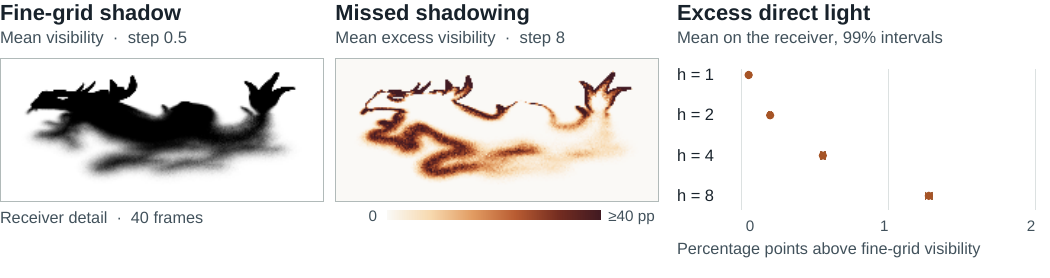}
 \caption{Finite marching admits extra light where a step skips over a narrow feature of the dragon. The left image shows mean visibility at step $0.5$. The orange map shows the increase at step 8 on the same rays, and the plot measures the increase over step $0.5$ across the receiver for each of the four coarser spacings. Even the $0.5$ grid can miss a sheet, so each difference is a lower bound on the coarser grid's bias.}
 \Description{The reference silhouette and positive differences on the receiver are accompanied by a plot of mean visibility error against step spacing.}
 \label{fig:supp-dragon-bias}
\end{figure*}

Let $d(\mathbf{x})$ be the signed distance to the Asian Dragon scan and take the zero set of $F=d+a(cA+bG)$, with $c=\sqrt{0.40}$, $b=\sqrt{0.60}$ and a common standard normal $A$. The independent field $G=\sum_n B_n(\mathbf{x})\xi_n$ uses independent standard normals $\xi_n$ on three rotated quadratic spline lattices of spacing 1.6, 4.2, and 10.2 model units. Normalization and blending give $\sum_n B_n(\mathbf{x})^2=1$. The nonstationary covariance is therefore
\[
 K(\mathbf x,\mathbf y)=a(\mathbf x)a(\mathbf y)
 \left[c^2+b^2\sum_n B_n(\mathbf x)B_n(\mathbf y)\right].
\]
Across the mean surface, amplitude rises from 0.08 at the horns to 4.6 at the feet, while lattice spacing increases toward the tail. The full derivative $\nabla F=\nabla d+(cA+bG)\nabla a+ab\nabla G$ supplies the first-hit normal.

Given $G$, a site with $a_i>0$ is negative when $A<\tau_i=-(d_i/a_i+bG_i)/c$. Sites with $a_i=0$ are deterministic. The first negative site $i$ corresponds to $A\in[\max_{j<i}\tau_j,\tau_i)$. We group hits in the first coarse bracket separately from those revealed earlier by finer sites. Within each nonempty group we draw $A$ conditionally, refine and shade its first bracket, weighting both the group and escape by their Gaussian probabilities.

\subsection{Transmittance through the dragon on a shadow ray}
\label{sec:supp-dragon-shadow}
\begin{figure}[t]
 \centering\includegraphics[width=\columnwidth]{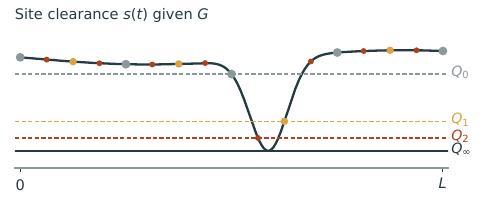}
 \caption{We show the nested-grid clearance probabilities for an illustrative site-clearance curve $s(t)$ along a shadow ray. All sites constrain the same Gaussian offset $A$, so the probability of clearing a grid is its smallest site value $Q_j$. Refining the grid (grey, yellow, orange sites) can only lower $Q_j$ toward the continuous $Q_\infty=\inf s$, and \cref{eq:supp-dragon-shadow} removes the remaining gap without bias by sampling a single refinement step.}
 \Description{A clearance curve with a narrow dip; dashed horizontal lines at the minimum over coarse, finer and finest grids approach the true minimum.}
 \label{fig:supp-random-refinement}
\end{figure}
A shadow ray enters the field's support from free space. Given $G$, the probability of clearing a site is $s(t)=\Phi[(d/a+bG)/c]$ for $a>0$. Where $a=0$, $d$ has a strict sign and determines clearance. All sites constrain the same $A$, so on a nested grid $D_j$ after $j$ bisections the clearance probability is $Q_j=\min_{t\in D_j}s(t)$ (\cref{fig:supp-random-refinement}). It decreases to $Q_\infty=\inf_{t\in[0,L]}s(t)$. A tangency at the limiting threshold has conditional probability zero, hence $\E_G Q_\infty$ is continuous transmittance.

Select $K\ge1$ independently with probability $p_k=(1-r)r^{k-1}$ and evaluate both grids on the same $G$. The single-term estimator \citep{rhee2015} is
\begin{equation}
 Z=Q_0-\frac{Q_{K-1}-Q_K}{p_K}.
 \label{eq:supp-dragon-shadow}
\end{equation}
The nonnegative decrements sum to $Q_0-Q_\infty\le1$, so $\E[Z\mid G]=Q_\infty$.

\paragraph{Cost and variance.}
With $n$ base cells of maximum spacing $h$, a level costs $O(n2^k)$ evaluations, giving finite expected work for $r<1/2$. For variance, let $H$ bound the Lipschitz constant of $s$ along the ray. Every point lies within $h2^{-j}$ of a site at level $j$, so $0\le Q_j-Q_\infty\le Hh2^{-j}$. In particular
\[
 \E\!\left[\left(\frac{Q_{K-1}-Q_K}{p_K}\right)^2\right]
 \le h^2\E[H^2]\sum_{k\ge1}\frac{4^{-(k-1)}}{p_k}.
\]
The series converges for $r>1/4$.

The trilinear distance and amplitude are continuous, piecewise smooth and Lipschitz on the finite ray. The finite spline $G$ has Gaussian coefficients and Lipschitz basis functions, so its supremum and Lipschitz constant have moments of every order. Where $a$ is bounded below, the formula for $s$ directly gives this property for its derivative bound. Where the amplitude tapers to zero, $|d|$ is bounded below by a positive constant. Writing $u=d/a$ there gives $|u'|\le C(|u|+u^2)$ for a deterministic $C$. In the derivative of $s$, this expression is multiplied by the Gaussian density at $(u+bG)/c$. The products of that density with $1,|u|,u^2$ are bounded by $C'(1+\|G\|_\infty^2)$, since a Gaussian density times a quadratic in its argument is bounded. Since the limits at $a=0$ agree with the deterministic site probabilities above, we obtain a global $H$ with finite second moment. These arguments concern the continuous field equations in exact arithmetic.

\paragraph{Measuring the cast shadow.}
The shadow uses all nonzero spline weights, while the reflection uses weights of at least $10^{-6}$. Primary hits and visible shadows are separated by at least 166 native pixels, allowing all comparisons to reuse the same 128-sample ensemble portrait. For continuous shadows we use $r=0.35$ and unit base spacing, retaining signed samples before the film curve. \Cref{sec:spatial} reports variance over 40 independent $528\times162$ frames and variance--time ratios over 24 interleaved $264\times81$ frames.

For the bias test, paired refinements retain all coarse sites and preserve the marginal random shift. Bounded-variable Chernoff inversion on 40 receiver frames gives the simultaneous 99\% intervals in \cref{fig:supp-dragon-bias}. A separate 16-frame refinement from $0.5$ to $0.125$ gives the excess fraction of direct light listed in \cref{sec:supp-main-values}.

\end{document}